\pdfoutput=1
\documentclass[a4paper,onecolumn,unpublished,nopdfoutputerror]{quantumarticle}
\usepackage[T1]{fontenc}
\usepackage{amsmath,amssymb}
\usepackage{graphicx}
\usepackage[numbers,sort&compress]{natbib}
\usepackage{booktabs}
\usepackage{multirow}
\usepackage{amsthm}
\usepackage{algorithm}
\usepackage{algpseudocode}
\usepackage{xcolor}
\usepackage{placeins}
\usepackage{float}
\usepackage{hyperref}
\usepackage{xurl}% lets long URLs break anywhere
\usepackage[export]{adjustbox}
\newtheorem{proposition}{Proposition}
\newtheorem{lemma}{Lemma}
\newtheorem{corollary}{Corollary}

\theoremstyle{remark}
\newtheorem{remark}{Remark}
\newcommand{\Tof}{\mathrm{Tof}}
\newcommand{\ulp}{\mathrm{ulp}}
\AtBeginDocument{}% after the class loads lmodern, which resets it
\makeatletter
\renewcommand*\section{\@startsection{section}{1}{\z@}{-3.5ex \@plus -1ex \@minus -.2ex}{2.3ex \@plus.2ex}{\normalfont\Large\bfseries}}
\renewcommand*\subsection{\@startsection{subsection}{2}{\z@}{-3.25ex\@plus -1ex \@minus -.2ex}{1.5ex \@plus .2ex}{\normalfont\large\bfseries}}
\renewcommand*\subsubsection{\@startsection{subsubsection}{3}{\z@}{-3.25ex\@plus -1ex \@minus -.2ex}{1.5ex \@plus .2ex}{\normalfont\normalsize\bfseries}}
\makeatother

\AtBeginDocument{\def\doi#1{\href{https://doi.org/#1}{doi:\,\nolinkurl{#1}}}}% clickable DOIs in the bibliography
\begin{document}
% Title block styled like the main (article) version: centred bold Latin Modern title,
% author with affiliation number and ORCID icon, affiliation and e-mail lines.
\title{The Cost of Nonlinearity in Fault-Tolerant Quantum Neural Networks}% metadata only; the visible title is below
\author{Mejbah Ahammad, Tashin Islam, Md. Saef Ullah Miah, M. Mostafizur Rahman}
\hypersetup{pdftitle={The Cost of Nonlinearity in Fault-Tolerant Quantum Neural Networks},pdfauthor={Mejbah Ahammad, Tashin Islam, Md. Saef Ullah Miah, M. Mostafizur Rahman}}
\begingroup
\fontfamily{lmr}\selectfont
\thispagestyle{plain}
\null\vskip 2em
\begin{center}
  {\LARGE\bfseries The Cost of Nonlinearity in Fault-Tolerant Quantum Neural Networks\par}
  \vskip 1.5em
  {\large
   \mbox{Mejbah Ahammad\,\textsuperscript{1}\href{https://orcid.org/0000-0002-8759-0589}{\raisebox{-0.15ex}{\includegraphics[height=1.2ex]{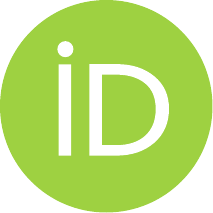}}}},
   \mbox{Tashin Islam\,\textsuperscript{1}\href{https://orcid.org/0009-0004-6930-3314}{\raisebox{-0.15ex}{\includegraphics[height=1.2ex]{orcid.pdf}}}},
   \mbox{Md. Saef Ullah Miah\,\textsuperscript{1}\href{https://orcid.org/0000-0003-4587-4636}{\raisebox{-0.15ex}{\includegraphics[height=1.2ex]{orcid.pdf}}}}, and
   \mbox{M. Mostafizur Rahman\,\textsuperscript{2,*}\href{https://orcid.org/0000-0002-3788-1118}{\raisebox{-0.15ex}{\includegraphics[height=1.2ex]{orcid.pdf}}}}\\[0.4em]
   {\footnotesize\textsuperscript{1}Department of Computer Science, American International University--Bangladesh, Dhaka-1229, Bangladesh}\\[0.1em]
   {\footnotesize\textsuperscript{2}Department of Mathematics, American International University--Bangladesh, Dhaka-1229, Bangladesh}\\[0.2em]
   {\footnotesize Email: \href{mailto:ahammadmejbah@aiub.edu}{\textcolor{black}{ahammadmejbah@aiub.edu}}, \href{mailto:24-58185-2@student.aiub.edu}{\textcolor{black}{24-58185-2@student.aiub.edu}},\\
    \href{mailto:saef@aiub.edu}{\textcolor{black}{saef@aiub.edu}}, \href{mailto:mostafiz.math@aiub.edu}{\textcolor{black}{mostafiz.math@aiub.edu}}}\\[0.1em]
   {\footnotesize\textsuperscript{*}Corresponding author: \href{mailto:mostafiz.math@aiub.edu}{\textcolor{black}{mostafiz.math@aiub.edu}}}\par}
\end{center}
\par\vskip 1.5em
\endgroup
\makeatletter\global\let\maketitle\relax\global\let\@maketitle\relax\makeatother% the class must not print its own title

\begin{abstract}
Running a neural network coherently, as the oracle of Grover search or amplitude estimation, requires every activation to be a reversible Clifford+$T$ circuit. We ask how much of the cost of coherent inference the nonlinearity takes, and answer with verified circuits. A precision-adaptive compiler chooses, for a target error, the cheapest circuit in its search space among hard activations, two dyadic piecewise-linear families (adder-free DPWL-0 and the new slope-multiplexed DPWL-SM), a table-plus-multiplier circuit and measurement-cleaned lookup tables; a symbolic simulator proves every circuit correct for all inputs and all mid-circuit measurement outcomes. At 16-bit input a sigmoid costs 19--27 Toffolis at loose tolerances and 47--113 at moderate ones, 4.5--14$\times$ fewer than a SELECT-SWAP table. On 20 benchmark datasets with cross-validation, every smooth-activation circuit is equivalent to floating point within $\pm0.25$ percentage points. Costed end to end, compiled activations take a median 1.5\% of all Toffolis in multilayer perceptrons (3.0\% once the linear layers are built with tight adders), about 1\% in convolutional networks, where tables take 16--75\%, 0.25\% in a sigmoid-attention transformer, 3\% as a full softmax, and 0.31\% in a CNN trained on CIFAR-10. Against the strongest table this saves 1.18--1.28$\times$ on the whole network. Once activations are compiled, the cost of coherent inference lies in the linear layers and in products of quantum registers, not in the nonlinearity. Building 19 networks gate by gate with an independent open builder, verified on their full test sets, shows how much of that cost can go: tight adders need $2.0\times$ fewer Toffolis and 26\% fewer qubits than our compiler's circuits, and sharing sub-sums across the neurons of a layer, with no change to any weight, saves a further $1.34\times$ for 43\% more qubits.
\end{abstract}

%%%%%%%%%%%%%%%%%%%%%%%%%%%%%%%%%%%%%%%%%%%%%%%%%%%%%%%%%%%%%%%%%%%%%%%%%%
\section{Introduction}

Neural networks owe much of their expressive power to the nonlinear activation applied after each linear layer, while quantum evolution is linear. How to realise activations on quantum hardware has been a central question in quantum machine learning~\cite{schuld2015simulating,biamonte2017quantum,cao2017quantum}. Near-term proposals obtain nonlinearity from measurement, variational encodings, repeat-until-success circuits or polynomial transformations of amplitudes~\cite{preskill2018quantum,cerezo2021variational,perezsalinas2020data,moreira2023realization,torrontegui2019unitary,maronese2022quantum,low2017optimal,gilyen2019quantum,ivashkov2024qkan}.

Fault-tolerant hardware opens a different regime. Here a value is a fixed-point number in a qubit register, and an activation is a reversible circuit $\lvert x\rangle\lvert0\rangle\mapsto\lvert x\rangle\lvert\phi(x)\rangle$ over Clifford+$T$ gates, whose cost is set by the non-Clifford gates~\cite{fowler2012surface,litinski2019game}. Recent work builds \emph{fully coherent} multilayer networks, either from quantum arithmetic on registers~\cite{xu2024towards} or from block-encoded linear algebra on amplitude-encoded vectors~\cite{rattew2026accelerating}. Zi \emph{et al.}~\cite{zi2024efficient} gave constant-$T$-depth ReLU circuits and implemented sigmoid-type activations with lookup tables, whose cost grows exponentially with the input precision. Rattew \emph{et al.} identify coherently enacting sequences of nonlinear transformations as a key open problem~\cite{rattew2026accelerating}.

\paragraph{Why run a network coherently?} A classically specified network evaluated on a single classical input gains nothing from a quantum computer. Coherent evaluation pays off when the network is a \emph{subroutine} acting on a superposition of inputs. Examples are the oracle of Grover search~\cite{grover1996fast} (finding an input with a given classification, for instance an adversarial perturbation in a set of $M$ candidates with $O(\sqrt M)$ calls), and the state-preparation map of amplitude estimation~\cite{brassard2002amplitude}. Amplitude estimation estimates an expected loss, accuracy or prediction over a data distribution with $O(1/\varepsilon)$ coherent calls instead of $O(1/\varepsilon^2)$ samples~\cite{montanaro2015quantum}. Other cases are networks whose inputs are produced by another quantum subroutine or by QRAM~\cite{rattew2026accelerating}. In all of these the total cost is the number of coherent calls times the cost of one call, and the cost of one call is what this paper reduces. We demonstrate the first case end to end (Sec.~\ref{sec:apps}). We do not claim a practical advantage over classical inference, and we do not cost the loading of data into superposition, which any such application must add.

\paragraph{Question and contributions.} How much of the cost of a coherent network does the nonlinearity take, once each activation is compiled as cheaply as the accuracy of inference allows and the baselines are themselves optimised? Several ingredients are known: hard activations, power-of-two piecewise-linear approximation (PLAN~\cite{amin1997piecewise}), lookup tables with measurement-based clean-up~\cite{berry2019qubitization}, and piecewise polynomials~\cite{haner2018optimizing}. Our contributions are:
\begin{enumerate}
\item \textbf{A verified compiler for activation circuits} (Secs.~\ref{sec:baselines}--\ref{sec:verify}). For a target error it returns the cheapest circuit in its search space among hard activations, DPWL-0, DPWL-SM, a built table-plus-multiplier circuit (PWL-QROM) and measurement-cleaned tables, with input truncation available to every family. A symbolic simulator proves each circuit correct for all inputs and all measurement outcomes; a Qiskit run with explicit gates and mid-circuit measurements, a check of the primitive costs against Qualtran and an independent open checker of the released circuits confirm it.
\item \textbf{Where the Toffolis of coherent inference go} (Secs.~\ref{sec:e2e}--\ref{sec:scale}). We cost complete coherent networks gate by gate, and build and run them on their test sets where feasible: 20 MLPs, two CNNs, sigmoid- and softmax-attention transformers, and a CNN trained on CIFAR-10. Compiled activations fall to 0.25--1.5\% of all Toffolis, against 16--75\% for tables in CNNs. The cost moves to the linear layers and, in attention, to products of two quantum registers, which take three quarters. We build 19 of these networks gate by gate with an independent open builder and verify them on their full test sets (Sec.~\ref{sec:cse}): tight adders halve their cost, sharing sub-sums across the neurons of a layer saves a further $1.34\times$ for 43\% more qubits, and in-place lifting steps, which reversible hardware allows without new registers, add little. A two-digit weight budget adds a further saving.
\item \textbf{Slope multiplexing, a new circuit family} (Secs.~\ref{sec:sm}--\ref{sec:theory}). The multiplexer of DPWL-SM needs a number of ANDs independent of the number of pieces, and an exact cost decomposition (Proposition~\ref{prop:smcost}) explains where it wins: it is the cheapest choice at moderate tolerances ($10^{-2}$ to $2.5\times10^{-3}$ for sigmoid, $2\times10^{-2}$ to $5\times10^{-3}$ for tanh). DPWL-0 adapts PLAN-type approximation to the fault-tolerant cost model (Sec.~\ref{sec:dpwl0}) and is the cheapest choice at loose tolerances.
\item \textbf{An accuracy study} (Sec.~\ref{sec:nnacc}, Appendix~\ref{app:acc}). On 20 datasets with cross-validation and Holm-corrected equivalence tests, every smooth circuit matches floating point; natively trained hard activations do too, while hard activations swapped into a trained recurrent model can fail (Sec.~\ref{sec:gru}).
\end{enumerate}
All circuits were generated and verified with our implementation (\texttt{ftqact}). The data behind every table and figure, and open tools that check the released circuits independently, are openly available (see Code and Data availability).

%%%%%%%%%%%%%%%%%%%%%%%%%%%%%%%%%%%%%%%%%%%%%%%%%%%%%%%%%%%%%%%%%%%%%%%%%%
\section{Background and related work}\label{sec:background}

\paragraph{Quantum neurons.} Phase-estimation perceptrons imitate a step activation~\cite{schuld2015simulating}. Repeat-until-success circuits~\cite{cao2017quantum,moreira2023realization}, adiabatic perceptrons~\cite{torrontegui2019unitary}, power series~\cite{maronese2022quantum}, Boolean oracles~\cite{yan2020nonlinear} and QSP/QSVT~\cite{low2017optimal,gilyen2019quantum,ivashkov2024qkan} all encode values in amplitudes or angles; their practical value has been questioned~\cite{wilkinson2022evaluating}. Our setting stores values in registers.

\paragraph{Amplitude-encoded networks.} Rattew \emph{et al.}~\cite{rattew2026accelerating} give fully coherent residual networks in which each layer acts on a vector encoding, a special case of block encodings. The nonlinearity is a polynomial transformation (erf) of the encoded vector, and normalisation uses QSVT. Their complexity results assume QRAM access to weights and, in the strongest regime, to inputs. That approach and ours make different trade-offs. In the amplitude picture a single circuit acts on a whole layer, but outputs are amplitudes, which carry normalisation and sampling cost. In the register picture, used here and in~\cite{xu2024towards,zi2024efficient}, every neuron is computed exactly in fixed point for every branch of a superposition of inputs, which is what an oracle for search or amplitude estimation needs. Earlier quantum algorithms for feed-forward~\cite{allcock2020quantum} and convolutional networks~\cite{kerenidis2020quantum} estimate inner products with QRAM access and store intermediate values there; the convolutional one applies its nonlinearity after a tomography step, so it is not coherent end to end. Guo \emph{et al.}~\cite{guo2024quantum} build transformer inference from block encodings, including a row-wise softmax of the attention matrix; our softmax circuit (Sec.~\ref{sec:softmax}) is its counterpart in the register picture. The activation cost studied here is specific to the register picture.

\paragraph{Function evaluation on fault-tolerant hardware.} For register-encoded networks~\cite{xu2024towards}, Zi \emph{et al.}~\cite{zi2024efficient} gave constant-$T$-depth ReLU and leaky ReLU, and table-based smooth activations. Häner \emph{et al.}~\cite{haner2018optimizing} evaluate smooth functions (tanh among them) by piecewise polynomials (PPE): a label register, coefficient loading and a Horner scheme whose multiplications cost $\Theta(n^2)$ Toffolis. Sanders \emph{et al.}~\cite{sanders2020compilation} evaluate functions by piecewise-linear interpolation: a QROM addressed by the leading bits of the input, so that the regions grow by powers of two, loads a slope and an intercept, and one multiplication and one addition complete the value. Our PWL-QROM baseline follows this construction. Poirier~\cite{poirier2021efficient} reduces the number of multiplications needed for exponential and Gaussian functions. Tables are implemented by unary iteration~\cite{babbush2018encoding} or SELECT-SWAP~\cite{low2018trading}, which Zhu \emph{et al.} place in a common architecture that trades qubits, non-Clifford gates and error resilience~\cite{zhu2025unified}, and windowed arithmetic~\cite{gidney2019windowed} uses small tables inside arithmetic. Two recent constructions lower the leading Toffoli cost of a SELECT-SWAP lookup by about $2\times$, and by up to about $4\times$ when combined~\cite{motlagh2026halving,motlagh2026dense}. Berry \emph{et al.} showed that a table's output and garbage can be erased by measurement, at the cost of a phase lookup of about $2\sqrt N$ Toffolis instead of a full reversal~\cite{berry2019qubitization}. We use this for every table baseline. That choice is essential for a fair comparison, because our own circuits rely on measurement-based uncomputation throughout.

\paragraph{Relation to classical hardware.} Power-of-two piecewise-linear sigmoids (PLAN~\cite{amin1997piecewise}) and hard activations~\cite{gulcehre2016noisy,howard2019searching} are classical hardware tools, optimised for area and delay, where adders are cheap and wires are free. The fault-tolerant cost model differs. CNOTs, $X$ gates and relabellings are free; every logical AND costs a magic state; and every intermediate value must be uncomputed. DPWL-0 is, in effect, PLAN-type approximation re-derived for this model. The design choices that differ are these: symmetry by one's complement is CNOT-only, at the price of a characterised accuracy floor; constants are wired in by CNOTs only when they are bit-disjoint; and scratch registers are cleaned by measurement. The slope multiplexer of DPWL-SM, which makes the number of ANDs independent of the number of pieces, has no classical counterpart we know of.

\paragraph{Cost primitives.} A Toffoli onto a qubit known to be $\lvert0\rangle$ is a temporary logical AND (4 $T$ gates). Its uncomputation is an $X$-basis measurement and a classically controlled $CZ$ (0 $T$)~\cite{gidney2018halving}; Fig.~\ref{fig:prims}a shows both. An in-place $w$-bit adder costs $w-1$ Toffolis~\cite{gidney2018halving}. A $|CCZ\rangle$ factory of footprint $12d\times6d$ produces one Toffoli state every $5.5d$ surface-code cycles~\cite{gidney2019efficient}.

%%%%%%%%%%%%%%%%%%%%%%%%%%%%%%%%%%%%%%%%%%%%%%%%%%%%%%%%%%%%%%%%%%%%%%%%%%
\section{Problem setting and cost model}\label{sec:model}

\paragraph{Number format.} The input is an $n$-qubit two's-complement register with $f$ fractional bits ($\ulp_{\text{in}}=2^{-f}$). The output magnitude has $P$ fractional bits. By default $f=n-6$ (range $[-32,32)$) and $P=n-2$, and the reference precision is $n=14$.

\paragraph{Circuit contract.} Every circuit is out-of-place, $\lvert x\rangle\lvert0\rangle\lvert0\rangle_{\text{anc}}\mapsto\lvert x\rangle\lvert\hat\phi(x)\rangle\lvert0\rangle_{\text{anc}}$, where $\hat\phi$ is an exactly specified integer function. Ancillas may be cleaned by reversal or by measurement with Clifford fix-ups. Either way the map must hold coherently on superpositions, which is what we verify.

\paragraph{Metrics.} All non-Clifford gates are temporary ANDs, so the $T$-count is $4\times$ the Toffoli count. We also report:
\begin{itemize}
\item the Toffoli depth (ASAP schedule; the $T$-depth is at most twice it~\cite{gidney2018halving});
\item the \emph{peak} number of logical qubits after lifetime-based reuse;
\item a space-time proxy, peak qubits $\times$ Toffoli depth;
\item the maximum and mean absolute error over \emph{all} $2^n$ inputs.
\end{itemize}

\paragraph{Input truncation.} At a target error $\varepsilon$, low input bits whose weight is below $\varepsilon/\max\lvert\phi'\rvert$ hardly matter. Any method can act on the top $n-d$ qubits of the register, $x\gg d$, at no cost. We allow this for \emph{every} family, baselines included, and measure the error on the full-precision grid.

\paragraph{Surface-code estimate.} Physical error rate $p=10^{-3}$ and threshold $10^{-2}$, with $p_L(d)=0.1(p/p_{\text{th}})^{(d+1)/2}$ per logical qubit and $d$ cycles. One $|CCZ\rangle$ factory~\cite{gidney2019efficient} serves Toffolis sequentially at $5.5d$ cycles each, with a 1\,$\mu$s cycle. Each logical qubit uses $2d^2$ physical qubits, doubled for routing, plus the factory. The distance is the smallest that keeps $Q\cdot5.5\,N_{\Tof}\,p_L(d)\le10^{-2}$. These are order-of-magnitude figures.

%%%%%%%%%%%%%%%%%%%%%%%%%%%%%%%%%%%%%%%%%%%%%%%%%%%%%%%%%%%%%%%%%%%%%%%%%%
\section{Methods}\label{sec:methods}

\begin{figure}[tbp]
\centering
\includegraphics[width=\linewidth,max width=\linewidth]{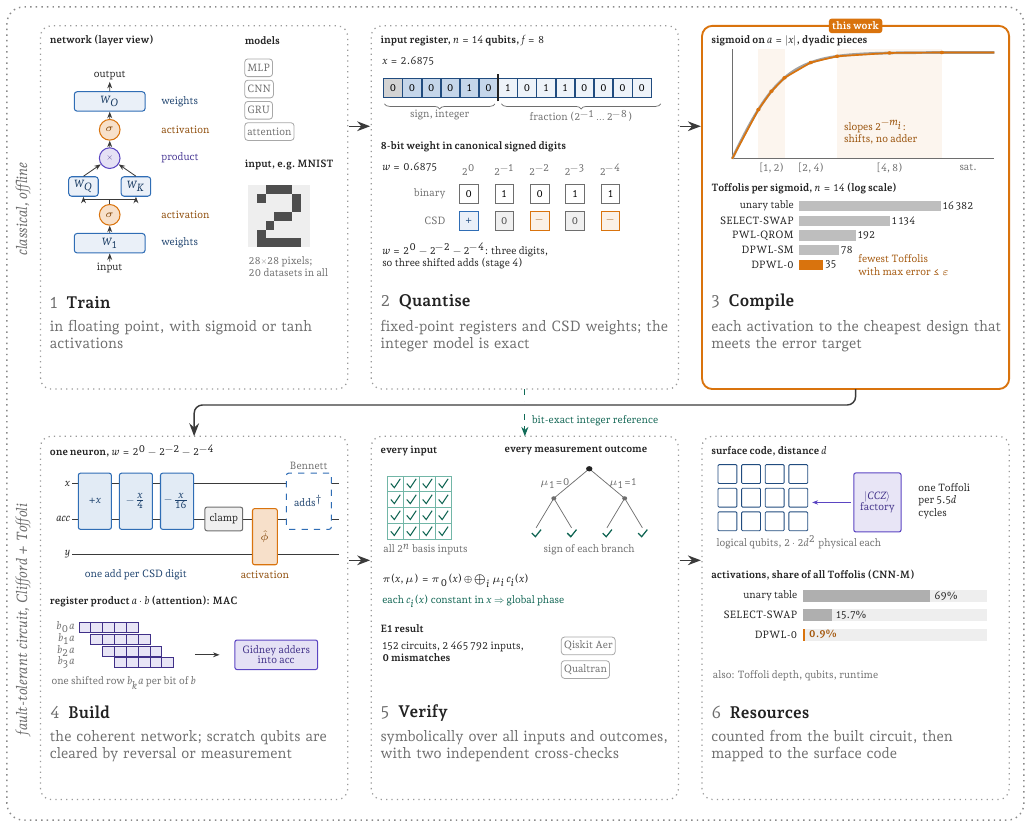}
\caption{The method from start to finish. \textbf{Top row (1--3), classical and offline:} a network is trained in floating point, its registers are fixed to $n=14$ bits ($f=8$) and its weights to 8-bit canonical signed digits (CSD), and the compiler picks, for each activation, the design with the fewest Toffolis whose maximum error over all $2^n$ inputs is at most $\varepsilon$. \textbf{Bottom row (4--6), fault-tolerant circuit:} every neuron adds its CSD digits into an accumulator, clamps it and applies $\hat\phi$, and the linear part is then uncomputed (Bennett). A product of two registers, as in attention, is a multiply--accumulate (MAC) of schoolbook rows added by Gidney adders (purple). The circuit is verified for all inputs and all measurement outcomes, and its Toffoli count, logical qubits, code distance $d$, runtime and physical qubits are estimated. An integer reference reproduces every step bit for bit, and the circuit outputs are checked against it (dashed arrow). Stage~3, outlined, is the contribution of this work. In stage~6, activations take 69\% of the Toffolis of the convolutional network CNN-M with unary tables and 0.9\% with DPWL-0 (Table~\ref{tab:cnn}). The worked numbers are the paper's running examples: $x=2.6875$, $w=0.6875$, the Toffoli counts per sigmoid of Table~\ref{tab:single}, and the exhaustive checks of E1 (Sec.~\ref{sec:results}).}
\label{fig:method}
\end{figure}

Figure~\ref{fig:method} shows the whole method. A trained floating-point network is quantised, each activation is compiled to the cheapest circuit within the error target (Secs.~\ref{sec:dpwl0}--\ref{sec:compiler}), and the network is built as one coherent circuit (Sec.~\ref{sec:network}). The circuit is then verified (Sec.~\ref{sec:verify}) and costed under the model of Sec.~\ref{sec:model}.

\subsection{Free operations}\label{sec:free}

\begin{lemma}[Free scaling]\label{lem:shift}
Multiplying a fixed-point register by $2^{k}$ requires no gates. It only changes the weight attached to each qubit, and bits shifted below the output resolution are dropped.
\end{lemma}
\begin{figure}[t]
\centering
\includegraphics[max width=\linewidth,width=0.8\linewidth]{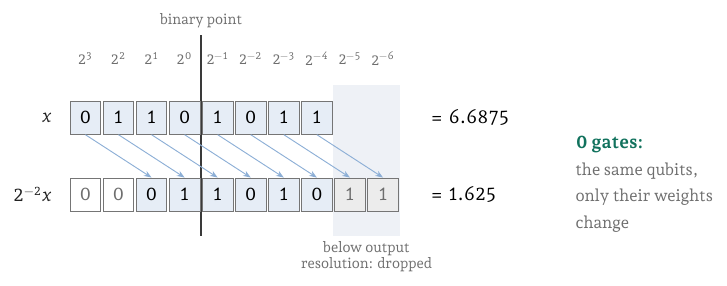}
\caption{Lemma~\ref{lem:shift} (free scaling), for $x=6.6875$ with $n=8$ and $f=4$. Multiplying by $2^{-2}$ moves no qubit: the same qubits are read with weights two places lower, and the two that fall below the output resolution are dropped, which gives $1.625$. No gate is applied.}
\label{fig:lem1}
\end{figure}

\begin{lemma}[Bit-disjoint constants]\label{lem:disjoint}
Let $r\in[0,2^w)$ occupy weights $2^0,\dots,2^{w-1}$, and let the constant $c$ have no set bits below $2^w$. Then $c+r=c\oplus r$, obtained with $X$ gates, or with CNOTs from a selector, on the set bits of $c$.
\end{lemma}
\begin{proof}No position holds a 1 in both operands, so no carry occurs.\end{proof}
\begin{figure}[t]
\centering
\includegraphics[max width=\linewidth,width=0.82\linewidth]{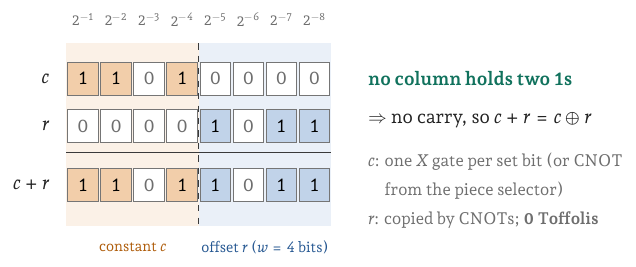}
\caption{Lemma~\ref{lem:disjoint} (bit-disjoint constants). The constant $c=0.8125$ has set bits only above the offset $r=0.04296875$, which occupies the low $w=4$ bits. No column holds two 1s, so $c+r=c\oplus r=0.85546875$ produces no carry and needs no Toffoli gate.}
\label{fig:lem2}
\end{figure}

\begin{lemma}[Symmetry by one's complement]\label{lem:sym}
Let $s=x_{n-1}$ and $a=x\oplus s^{\otimes(n-1)}$. Then $a=\lvert x\rvert$ for $x\ge0$ and $a=\lvert x\rvert-\ulp_{\text{in}}$ for $x<0$. For a magnitude $y$ with $P$ fractional bits, $y\oplus s^{\otimes P}=1-\ulp_{\text{out}}-y$ when $s=1$, which gives sigmoid-type symmetry. Appending $s$ as a sign bit gives $-y-\ulp_{\text{out}}$, which gives odd symmetry. All of these operations are CNOTs.
\end{lemma}
\begin{figure}[t]
\centering
\includegraphics[max width=\linewidth,width=0.98\linewidth]{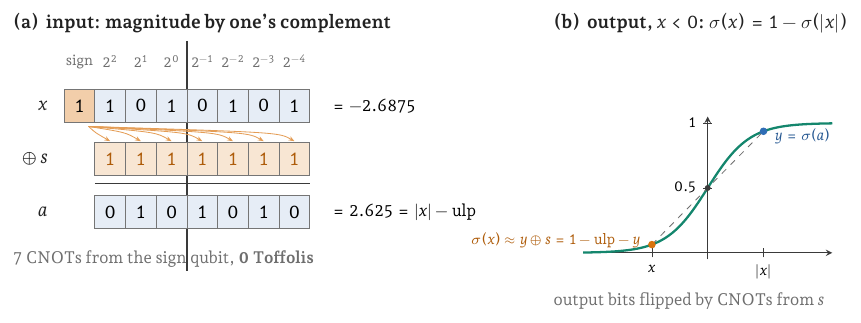}
\caption{Lemma~\ref{lem:sym} (symmetry by one's complement), for $n=8$ and $f=4$. (a) For $x=-2.6875$, CNOTs from the sign qubit give $a=2.625=\lvert x\rvert-\mathrm{ulp}$. (b) The circuit evaluates $y=\sigma(a)$; for $x<0$, CNOTs from the sign flip its bits to $1-\mathrm{ulp}-y$, which uses $\sigma(x)=1-\sigma(\lvert x\rvert)$.}
\label{fig:lem3}
\end{figure}

\begin{remark}[Accuracy floor and exact magnitude]\label{rem:floor}
Negative inputs are evaluated at $\lvert x\rvert-\ulp_{\text{in}}$, so one magnitude function cannot fit both signs better than about $\tfrac12\ulp_{\text{in}}\max\lvert\phi'\rvert$. At $f=8$ this is $4.9\times10^{-4}$ for sigmoid and $1.95\times10^{-3}$ for tanh. Computing $(x\oplus s)+s=\lvert x\rvert$ with one $n$-bit adder, at $2(n-1)$ Toffolis including uncomputation, removes the floor.
\end{remark}

HardSigmoid, $\mathrm{clamp}(x/4+\tfrac12,0,1)$, and HardTanh are saturations followed by free relabelling. We use slope $1/4$, which matches $\sigma'(0)$ and costs nothing, instead of the common $x/6+\tfrac12$, whose slope is not a power of two. Their cost is $(h-1)+L$ Toffolis for $h$ high and $L$ low bits (Fig.~\ref{fig:gates}a).

\subsection{DPWL-0: adder-free dyadic piecewise-linear activations}\label{sec:dpwl0}

\begin{figure}[t]
\centering
\includegraphics[max width=\linewidth,width=\linewidth]{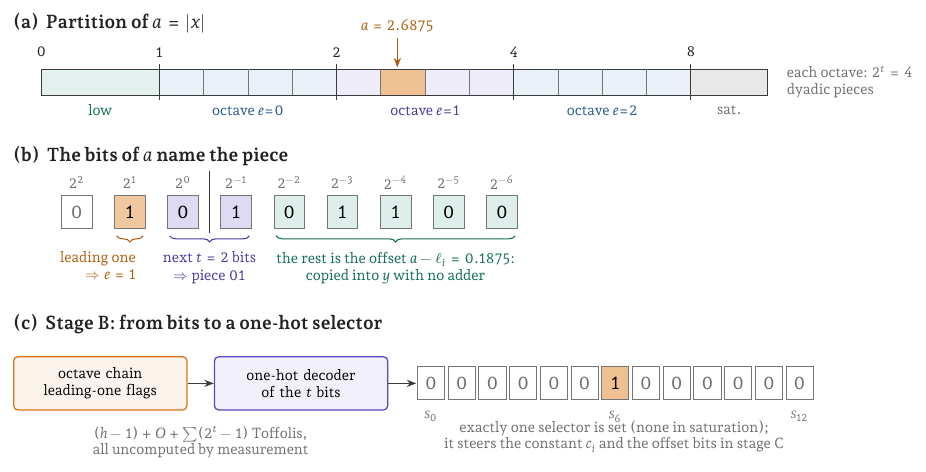}
\caption{Piece selection in DPWL-0 (stage B), with each octave split into $2^t=4$ dyadic pieces. \textbf{(a)}~The partition of $a=\lvert x\rvert$; $a=2.6875$ lies in the piece $[2.5,3)$. \textbf{(b)}~The leading one of $a$ gives the octave, the next $t$ bits give the piece, and the remaining bits are the offset $a-\ell_i=0.1875$. \textbf{(c)}~An octave chain and a one-hot decoder set exactly one selector $S_i$, which steers the constant and the offset bits in stage C; the selection qubits are later cleared by measurement.}
\label{fig:select}
\end{figure}

\begin{figure}[t]
\centering
\includegraphics[max width=\linewidth,width=\linewidth]{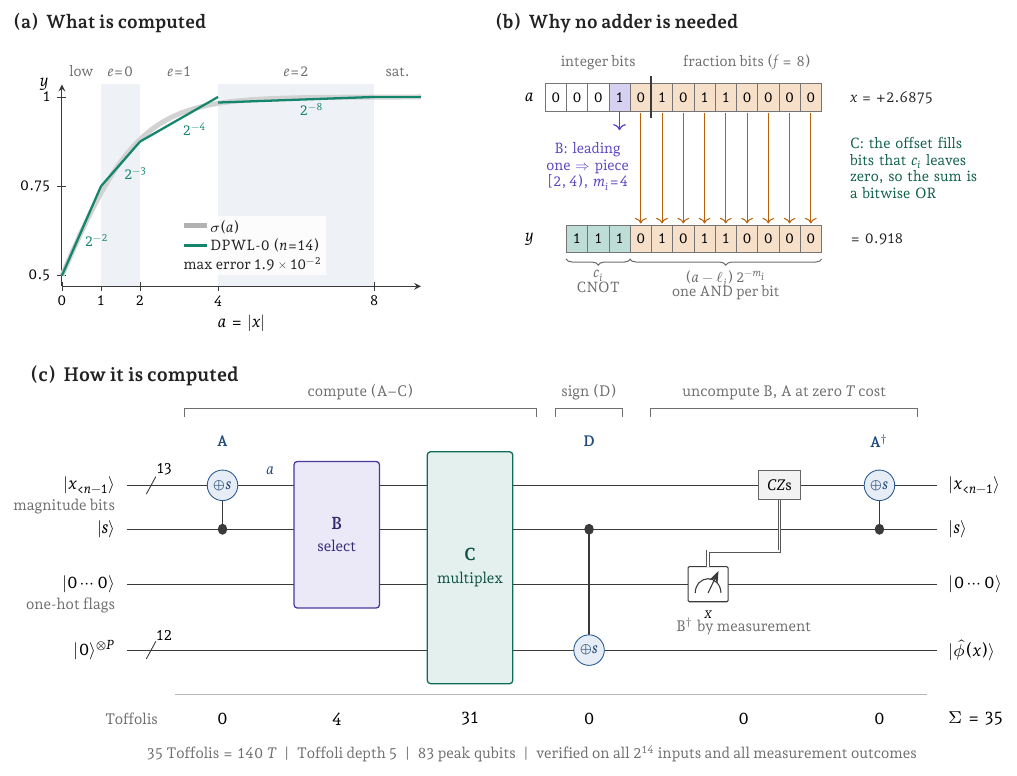}
\caption{The DPWL pipeline, shown for the verified DPWL-0 sigmoid at $n=14$ ($f=8$, $P=12$). \textbf{(a)}~The function: $\lvert x\rvert$ is split into a low interval, octaves $[2^e,2^{e+1})$ and saturation, and each piece is linear with a power-of-two slope $2^{-m_i}$. \textbf{(b)}~Why no adder is needed, for $x=2.6875$: stage B finds the piece from the leading one of $a$; the bits below it are the offset $a-\ell_i$, which lands in bits of $y$ that the constant $c_i$ leaves zero (Lemmas~\ref{lem:shift}--\ref{lem:disjoint}), so the sum is written by CNOTs (constant) and one AND per offset bit. \textbf{(c)}~The circuit: A folds the input onto its magnitude, B computes one-hot piece flags, C writes $y$, and D applies the symmetry controlled by the sign. The flags are then cleared by $X$-basis measurement with classically controlled $CZ$ fix-ups, and A is undone by CNOTs. All 35 Toffolis are in B and C.}
\label{fig:pipeline}
\end{figure}

\begin{figure}[t]
\centering
\includegraphics[max width=\linewidth]{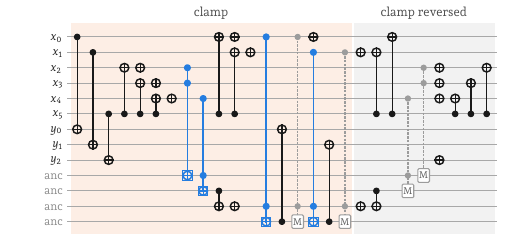}\\[-0.5mm]
{\small (a) HardSigmoid, $n=6$, $f=1$: 4 Toffolis, 13 peak qubits}\\[3mm]
\includegraphics[max width=\linewidth,width=\linewidth]{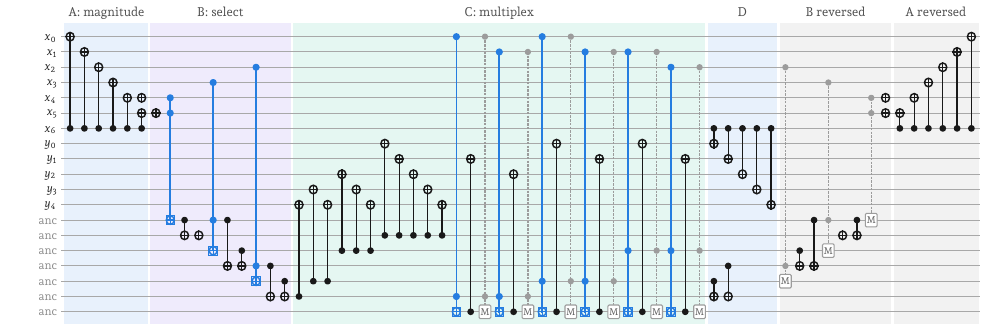}\\[-0.5mm]
{\small (b) DPWL-0 sigmoid, $n=7$, $f=2$, $P=5$: 9 Toffolis, 19 peak qubits}
\caption{Gate-level circuits generated by \texttt{ftqact}, drawn after verified wire reuse (one wire per peak qubit) and verified on all inputs and all measurement outcomes. Bands name the stage of every gate. Blue: temporary AND ($4T$). Grey ``M'': measurement-based uncomputation ($0T$). Further circuits are in Appendix~\ref{app:gallery}.}
\label{fig:gates}
\end{figure}

Write $a=\lvert x\rvert$ and partition $a\ge0$ into a low interval $[0,2^{e_0})$, octaves $[2^e,2^{e+1})$ for $e_0\le e<e_{\text{top}}$, and saturation $a\ge2^{e_{\text{top}}}$. Each interval is split into $2^t$ dyadic pieces by the $t$ bits after its leading one. On piece $i$, starting at $\ell_i$,
\begin{equation}
y=c_i+(a-\ell_i)\,2^{-m_i},\qquad c_i\equiv0 \pmod{2^{\,e_i-t+P-m_i}}\ \text{(units }2^{-P}).\label{eq:dpwl0}
\end{equation}
The offset $a-\ell_i$ is just the bits of $a$ below position $f+e_i-t$, so by Lemmas~\ref{lem:shift}--\ref{lem:disjoint} Eq.~\eqref{eq:dpwl0} needs \emph{no adder}. The circuit (Figs.~\ref{fig:pipeline} and~\ref{fig:gates}b) has four stages:
\begin{itemize}
\item \textbf{A} computes $a$;
\item \textbf{B} selects the piece with an AND tree, an octave chain and one-hot decoding;
\item \textbf{C} multiplexes constants by CNOT and offset bits by AND;
\item \textbf{D} applies the symmetry.
\end{itemize}
Stages B and A are then uncomputed at zero $T$ cost. Fig.~\ref{fig:select} shows how stage B finds the piece from the bits of $a$.

\subsection{DPWL-SM: slope multiplexing}\label{sec:sm}
\begin{figure}[t]
\centering
\includegraphics[max width=\linewidth,width=\linewidth]{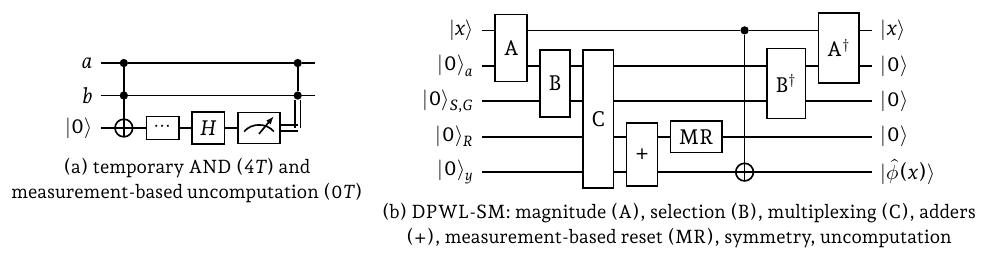}
\caption{Circuit primitives. The CNOT on $y$ controlled by $x$ denotes the sign-controlled layer of stage D.}
\label{fig:prims}
\end{figure}

Fig.~\ref{fig:prims}b shows the block structure of the circuit.

The congruence in Eq.~\eqref{eq:dpwl0} forces $c_i$ onto a coarse grid. We remove the restriction by writing
\begin{equation}
y=\Big(c'_i+\sum_{k=1}^{K}\sigma_{ik}\,\big\lfloor a\,2^{-m_{ik}}\big\rfloor\Big)\bmod 2^{P},\qquad \sigma_{ik}\in\{\pm1\},\ K\in\{1,2\},\label{eq:sm}
\end{equation}
with a free constant $c'_i$. Each term depends only on its slope group $g=(m,\sigma)$.

\begin{figure}[t]
\centering
\includegraphics[max width=\linewidth,width=\linewidth]{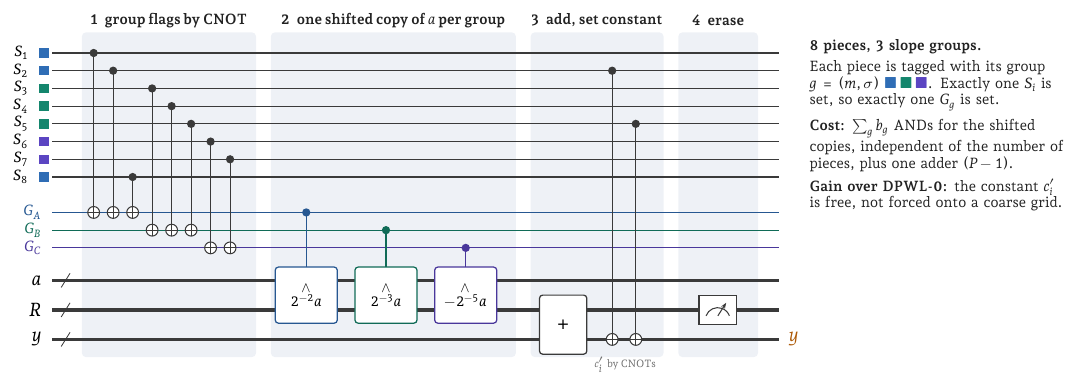}
\caption{Slope multiplexing (Proposition~\ref{prop:sm}), drawn for eight pieces in three slope groups $g=(m,\sigma)$ and $K=1$. \textbf{(1)}~CNOTs from the one-hot selectors form one flag $G_g$ per group. \textbf{(2)}~Each flag gates one shifted copy of $a$ into $R$; $\sigma=-1$ is a bitwise negation. \textbf{(3)}~A Gidney adder adds $R$ into $y$, and CNOTs from the selectors set the free constant $c'_i$. \textbf{(4)}~$R$ is erased by measurement. The number of ANDs depends on the groups, not on the number of pieces.}
\label{fig:sm}
\end{figure}

\begin{proposition}[Slope multiplexing]\label{prop:sm}
Let $G_g=\bigoplus_{i\,\text{uses}\,g}S_i$ be formed from the one-hot selectors with CNOTs. Then $R_k=\bigoplus_{g\in\mathcal{G}_k}G_g\wedge\mathrm{shift}_g(a)$, bitwise negated for $\sigma=-1$ (with the $+1$ folded into $c'_i$), equals $\sigma_{ik}\lfloor a2^{-m_{ik}}\rfloor$ for the selected piece. It needs at most $\sum_{g\in\mathcal{G}_k}b_g$ ANDs with $b_g\le\min(P,f+e_{\text{top}})$, independent of the number of pieces.
\end{proposition}
\begin{proof}Exactly one selector is set inside a non-saturated piece and none in saturation, so the XOR reduces to the selected group.\end{proof}
Fig.~\ref{fig:sm} shows the construction.

$K$ Gidney adders compute $y\leftarrow y+R_k$. Each bit of $R_k$ is an XOR of products of live qubits, so it is reset by an $X$ measurement with $CZ$ fix-ups. The total cost is
\begin{equation}
\Tof_{\text{SM}}=\underbrace{(h-1)+O+\textstyle\sum(2^{t}-1)}_{\text{selection}}+\underbrace{\textstyle\sum_k\sum_{g\in\mathcal{G}_k}b_g}_{\text{multiplexer}}+\underbrace{K(P-1)}_{\text{adders}}\;\big[+\,2(n-1)\ \text{exact}\ \lvert x\rvert\big].\label{eq:cost}
\end{equation}
Capping $\lvert\mathcal{G}_k\rvert\le G$ by greedy palette reduction bounds the multiplexer cost. On small instances, exhaustive palette search finds the same palette as the greedy search in 10 of 12 cases. In the other two the greedy palette is up to 5\% worse in error and differs by at most 2 Toffolis.

\subsection{Error and cost bounds}\label{sec:theory}

\begin{proposition}[Error decomposition]\label{prop:err}
Let piece $i$ cover an interval of width $h_i$ on which the target magnitude $g$ has $\lvert g''\rvert\le M_2$. Let $s^\ast_i$ be its chord slope and $s_i$ the realised slope (a sum of $K$ signed powers of two). With the midrange constant, the maximum error on the piece is at most
\begin{equation}
\frac{h_i^2M_2}{16}+\frac{h_i\,\lvert s_i-s_i^\ast\rvert}{2}+\frac{K+1}{2}\,2^{-P}\;\Big[+\tfrac12\,2^{-f}\max\lvert g'\rvert\ \text{without exact }\lvert x\rvert\Big].
\end{equation}
\end{proposition}
\begin{proof}The chord interpolant has error at most $h^2M_2/8$, which the midrange constant halves. Replacing the chord slope by $s_i$ changes the residual by at most $h\lvert s_i-s^\ast_i\rvert$ across the piece, and the midrange halves this too. Each of the $K$ floor operations and the shared symmetry offset of Lemma~\ref{lem:sym} moves the output by less than one $\ulp_{\text{out}}$ in a fixed direction, which the midrange halves. The bracketed term is Remark~\ref{rem:floor}.\end{proof}

\begin{corollary}[Scaling with the target error]\label{cor:scaling}
To reach $\varepsilon$, pieces need width $O(\sqrt{\varepsilon/M_2})$, so DPWL-SM uses $O(\varepsilon^{-1/2})$ selection ANDs plus $O(KGP+n)$. A correctly rounded table at $P\approx\log_2(1/\varepsilon)$ costs $O(\sqrt{2^{n}w})$ with SELECT-SWAP, which is also $O(\varepsilon^{-1/2})$ once the input resolution tracks $\varepsilon$. PWL-QROM loads $O(\varepsilon^{-1/2})$ coefficient pairs with SELECT-SWAP at $O(\varepsilon^{-1/4}\sqrt w)$ and adds one $O(\log^2(1/\varepsilon))$ multiplier. Degree-$d$ PPE needs $O(\varepsilon^{-1/(2d+2)})$ pieces and $d$ multiplications.
\end{corollary}

\begin{proposition}[Cost of slope multiplexing]\label{prop:smcost}
A DPWL-SM circuit with $K$ slope digits, palettes $G_1,\dots,G_K$, offset width $J=f+e_{\text{sat}}$ and output width $P$ uses
\begin{equation}
T_{\text{SM}} = T_A + T_B + T_{\text{mux}} + K(P-1),\qquad T_{\text{mux}}\le \sum_{k=1}^{K}\lvert G_k\rvert\,\min(P,J)
\end{equation}
Toffolis, where $T_A\in\{0,2(n-1)\}$ is the magnitude and $T_B$ the piece selection. A PWL-QROM with $w_k$-bit slopes and $u_b$-bit multiplier operand pays $4w_ku_b$ Toffolis for its multiplier (forward and reverse) in place of $T_{\text{mux}}+K(P-1)$.
\end{proposition}
\begin{proof}Term register $R_k$ receives, for each palette entry of digit $k$ and each output bit, one temporary AND of the group selector with an offset bit, and only output bits whose shifted offset bit lies inside the $J$ live bits of $a$ need one; the $K$ in-place additions of $R_k$ into $y$ are $P$-bit Gidney adders ($P-1$ Toffolis each); constants, group selectors and resets are Clifford or measurement-based. The PWL-QROM count is the schoolbook multiplier of Sec.~\ref{sec:baselines}, run forward and in reverse.\end{proof}

With one digit and a two-value palette the slope part of DPWL-SM is at most $3P-1$ Toffolis, linear in the precision, while the multiplier of PWL-QROM is bilinear in its operand widths. What is left is piece selection, which grows with the number of pieces $M$ ($T_B=\Theta(M)$), against a coefficient load that grows only as $\Theta(\sqrt{Mw})$ with SELECT-SWAP. Slope multiplexing therefore wins while few pieces and small palettes suffice and loses once the pieces multiply. In the 16-bit sweep every DPWL-SM design meets the bound, its adder count equals $K(P-1)$ exactly, and DPWL-SM wins precisely in the designs with one digit and a two-value palette, or with a selection cost below 30 Toffolis (Appendix~\ref{app:supp}).

DPWL is therefore a \emph{low- and moderate-precision} method. Its advantage is that it needs no multiplier and has small constants, and it should lose to multiplier-based methods at high precision. Section~\ref{sec:sweep} measures where.

\subsection{Strong baselines}\label{sec:baselines}

\paragraph{Tables with measurement-based uncomputation.} A unary-iteration table~\cite{babbush2018encoding} costs $2^n-2$ Toffolis. Its output can be erased later by measuring it in the $X$ basis and cancelling the phase $(-1)^{\mu\cdot T(x)}$ with a \emph{phase lookup}~\cite{berry2019qubitization}:
\begin{itemize}
\item the low $\ell$ address bits are decoded one-hot, with $2^\ell-2$ ANDs;
\item unary iteration over the high bits uses $2^{n-\ell}-2$ ANDs;
\item each leaf applies classically controlled $CZ$s to the one-hot lines whose entries have odd parity with $\mu$.
\end{itemize}
This costs about $2\sqrt{2^n}$ Toffolis, 252 at $n=14$, instead of a second $2^n-2$. The SELECT-SWAP table~\cite{low2018trading} loads $\lambda$ words per iteration and swaps the addressed one into place. Its $\lambda-1$ garbage registers are \emph{measured} and cleaned with one phase lookup, not reversed. At $n=14$ this gives 1\,134 Toffolis for sigmoid, against 1\,764 when the garbage registers are uncomputed by reversal.

\paragraph{PWL-QROM.} This is the multiplier-based alternative to DPWL: a built degree-1 PPE, following the QROM-based interpolation of Sanders \emph{et al.}~\cite{sanders2020compilation}. The stages are:
\begin{enumerate}
\item magnitude, exact or one's complement;
\item saturation flag;
\item a SELECT-SWAP load of a slope $K$ ($w_k$ bits) and an intercept $C$ ($P$ bits), addressed by the top $s$ bits of $\lvert x\rvert$ below $2^{E}$;
\item a schoolbook multiplier $K\cdot U$ on the top $u$ bits of the in-segment offset, at $2w_ku$ Toffolis, then one adder $Y=C+\lfloor KU/2^{\text{sh}}\rfloor$;
\item a masked copy to the output (or a constant when saturated) and the symmetry;
\item reversal of the multiplier and adder, and measurement-based clean-up of the coefficients.
\end{enumerate}
A closed form for its Toffoli count matches 60 randomly drawn built instances exactly.

\subsection{Precision-adaptive compiler}\label{sec:compiler}

A design is a family (Hard, DPWL-0, DPWL-SM, PWL-QROM, table) with its parameters and an input truncation $d$. For each candidate the compiler fits the parameters (closed-form midrange constants; slope terms or coefficients by local search). It evaluates the exact integer model on every input of the full-precision register and keeps the designs with maximum error $\le\varepsilon$. It then builds and exhaustively verifies the one with the fewest Toffolis (Algorithm~\ref{alg:compile}). PWL-QROM candidates are ranked by their validated closed form and only the winner is built. The parameters are fitted by local search over a fixed grid of family parameters (every evaluated 14-bit design is listed in the deposited data, E3), so the compiler returns the cheapest design in this search space, not a proven optimum.

\begin{algorithm}[t]
\caption{Precision-adaptive activation compiler}\label{alg:compile}
\small
\begin{algorithmic}[1]
\Require activation $\phi$, input format $(n,f)$, target error $\varepsilon$
\ForAll{$d\in\{0,\dots,d_{\max}\}$} \Comment{input truncation, all families}
  \ForAll{family $F$ and parameters $\theta$} fit $\hat\phi_{F,\theta}$ on $(n-d,f-d)$
     \State $\mathrm{err}\gets\max_x\lvert\hat\phi_{F,\theta}(x\gg d)-\phi(x)\rvert$ over all $2^n$ inputs
  \EndFor
\EndFor
\State $D\gets\arg\min_{\mathrm{err}\le\varepsilon}\Tof$; build $D$; \textsc{VerifyExhaustive}$(D)$; \Return $D$
\end{algorithmic}
\end{algorithm}

\subsection{Coherent neurons and networks}\label{sec:network}

\begin{figure}[t]
\centering
\includegraphics[max width=\linewidth,width=0.9\linewidth]{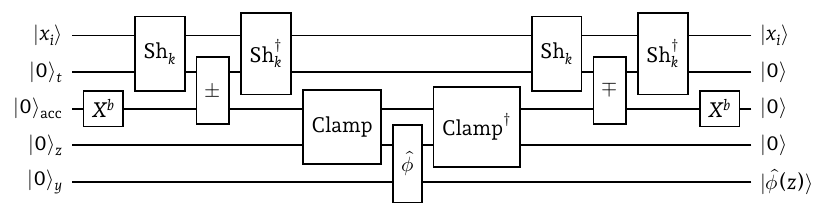}
\caption{Coherent neuron. For every CSD digit, $\mathrm{Sh}_k$ copies a shifted $x_i$ (CNOTs), a Gidney adder adds or subtracts it, and the copy is cleared. The clamp feeds $\hat\phi$, after which the linear part and the clamp are reversed. The gate-level circuit of a complete neuron is drawn in Fig.~\ref{fig:gallery3}.}
\label{fig:neuron}
\end{figure}

Weights are 8-bit integers with a power-of-two scale. Each product $x\cdot w$ is a sum over the canonical-signed-digit (CSD) digits of $w$. Each digit is one in-place Gidney adder of a shifted, sign-extended copy of $x$ into an accumulator of provably sufficient width. The bias is loaded with $X$ gates. The accumulator is re-quantised by a saturating clamp, fed to the activation, and uncomputed (Bennett~\cite{bennett1973logical}). Hidden layers are reversed after the output layer, so that only inputs and logits remain (Fig.~\ref{fig:neuron}).
\begin{itemize}
\item Table activations are uncomputed by measurement (a phase lookup).
\item DPWL activations are uncomputed by reversal.
\item PWL-QROM activations are uncomputed by recomputation, which is conservative.
\end{itemize}
An integer reference (\texttt{int\_forward}, with a vectorised exactness-checked version) mirrors every step bit for bit.

\subsection{Verification}\label{sec:verify}

\begin{proposition}\label{prop:verify}
Let $C$ consist of $X$, CNOT, $Z$, $CZ$ and AND gates; measurement-based uncomputations and resets with Clifford fix-ups; and $X$-basis measurements followed by fix-ups ($Z$/$CZ$ conditioned on XORs of outcomes). Suppose that for every basis input $\lvert x\rangle$ and every outcome sequence: (i) each AND targets $\lvert0\rangle$; (ii) each measurement-based uncompute or reset acts on a qubit holding the claimed Boolean function; (iii) the accumulated sign $(-1)^{\pi(x)}$ is independent of $x$; and (iv) the final state is $\lvert x\rangle\lvert\hat\phi(x)\rangle\lvert0\rangle$. Then $C$ implements $\sum_x\alpha_x\lvert x\rangle\lvert0\rangle\mapsto e^{i\theta}\sum_x\alpha_x\lvert x\rangle\lvert\hat\phi(x)\rangle$ for every outcome sequence.
\end{proposition}
\begin{proof}Every gate maps basis states to basis states up to a sign. An $X$-basis measurement of a qubit holding $v(x)$ multiplies branch $x$ by $(-1)^{\mu v(x)}$ and resets it, and fix-ups multiply by further $x$-dependent signs. By (iii) the product is a global phase.\end{proof}

Our simulator runs all $2^n$ inputs at once as bit vectors. It asserts (i), (ii) and (iv) at every gate. For (iii) it runs in a \emph{symbolic} mode. Every fix-up is conditioned on an XOR of outcomes, so each branch sign is an affine function $\pi(x,\mu)=\pi_0(x)\oplus\bigoplus_i\mu_i c_i(x)$ of the outcome bits $\mu$. The simulator tracks the coefficient vector $c_i(x)$ of every outcome bit for every branch and requires each to be constant in $x$. This proves (iii) for all $2^M$ outcome sequences in one pass, for example $2^{372}$ for the 14-bit SELECT-SWAP table. A single wrong fix-up condition is detected (negative test). Qubits with disjoint lifetimes then share wires, and the remapped circuit is re-verified.

\paragraph{Cross-check in Qiskit.} The verifier above shares code with the builder. As a cross-check that does not rely on our simulator, we also export every circuit to Qiskit with \emph{explicit} Clifford+$T$ gates:
\begin{itemize}
\item Gidney's 4-$T$ AND, checked exactly;
\item real mid-circuit $X$-basis measurements;
\item classically controlled fix-ups (OpenQASM 3).
\end{itemize}
The test circuit is: $H^{\otimes n}$ on the input; the circuit under test; a lookup table built by a different construction (plain unary iteration from the integer specification) that XORs the specified $\hat\phi(x)$ into the output; and $H^{\otimes n}$ again. It returns $\lvert0\cdots0\rangle$ with probability 1 if and only if the circuit maps $\sum_x\lvert x\rangle\lvert0\rangle$ to $\sum_x\lvert x\rangle\lvert\hat\phi(x)\rangle\lvert0\rangle$ coherently, phases included. Every intermediate state has Schmidt rank at most $2^n$, so Aer's matrix-product-state simulator runs it exactly. The exporter and the reference table come from our code base, so this is a cross-check of the simulator and the gate-level semantics, not a fully independent implementation.

\paragraph{Cross-check of the cost model against Qualtran.} All Toffoli counts come from circuits we build. To check the counting against an independent library, we compared the primitives with the corresponding bloqs of Qualtran~\cite{harrigan2024qualtran}. The in-place adder ($n-1$ temporary ANDs for $n=4$--16) and the unary-iteration table ($2^n-2$ ANDs for $n=4$--10) agree exactly. For SELECT-SWAP ($n=10,14$; $\lambda=8$--32), Qualtran's bloq copies the addressed word out and then reverses the load and the swaps, so it has exactly twice our load ANDs and swaps; our circuit keeps the word in place and clears the garbage by measurement (Table~\ref{tab:qualtran}, Appendix~\ref{app:supp}).

%%%%%%%%%%%%%%%%%%%%%%%%%%%%%%%%%%%%%%%%%%%%%%%%%%%%%%%%%%%%%%%%%%%%%%%%%%
\section{Experiments and results}\label{sec:results}

\subsection{Verification}\label{sec:verres}
\paragraph{Exhaustive checks.} All 152 activation variants of E1 pass: $n=6$ to 16, both ancilla modes, every activation family, 2\,465\,792 basis inputs, zero mismatches. Every circuit of Table~\ref{tab:single} is verified on all $2^{14}$ inputs. This includes the SELECT-SWAP tables with measurement-based clean-up and the three PWL-QROM circuits, proved for all measurement outcomes by the symbolic mode (403 outcome bits for the tanh table). Every circuit chosen by the compiler in the sweep (Sec.~\ref{sec:sweep}), 45 in all, is rebuilt from its stored parameters, its Toffoli count is re-checked, and it is proved on all $2^{16-d}$ inputs and all outcome sequences (up to 1\,179 outcome bits), before and after qubit reuse. The 19 complete networks are proved for all outcome sequences on their fold-0 test inputs (up to 1\,000 inputs and $10^7$ gates per network), and so are the MNIST parts of Sec.~\ref{sec:e2e}. A deliberately corrupted fix-up (one outcome dropped from one condition) is detected. Every circuit is also re-verified after qubit reuse, and 38 unit tests cover all constructions.

\paragraph{Cross-check in Qiskit.} 27 circuits were exported with explicit Clifford+$T$ gates and mid-circuit measurements and run in Qiskit Aer on the uniform superposition of all inputs, three random outcome sequences each. They cover every family:
\begin{itemize}
\item at $n=4$--6: ReLU, hard, DPWL-0, DPWL-SM with and without exact magnitude, the unary and SELECT-SWAP tables, and PWL-QROM;
\item at $n=8$: every reference design of the paper, sigmoid and tanh, with up to 147 qubits.
\end{itemize}
All reached fidelity $\ge1-4\times10^{-13}$ in the erasure test. For every exported circuit the number of $T$ gates counted in Qiskit equals $4\times$ the Toffoli count. A complete coherent 2-2-1 network (DPWL-0 hidden layer, two 4-bit inputs, 128 Toffolis, 62 qubits after reuse) passes the same test with fidelity 1. In negative controls the test detects every corruption: a single wrong output entry gives fidelity 0.88--0.97, and one missing measurement fix-up gives fidelity 0.004--0.77, both over 8 shots.

\paragraph{Independent check of the released circuits.} The checks above share code with the builder or the exporter. As a check that shares none, an open reader and bit-vector simulator, written separately from \texttt{ftqact} (see Code availability), runs each of the 29 released OpenQASM~2 circuits on all $2^n$ inputs. Every circuit restores its input and returns every ancilla to $\lvert0\rangle$. Its Toffoli count equals the count stated in the file, and the explicit Clifford+$T$ version has exactly $4\times$ as many $T$ gates. For the 12 circuits at $n=14$ that appear in Table~\ref{tab:single}, the Toffoli count and the maximum error over all inputs equal the values in the table. The same tools recompute 23 headline numbers of this paper from the deposited raw results, and all agree.

\subsection{Cost of a single activation}

\begin{table}[t]
\centering
\caption{Single-activation cost at $n=14$ ($f=8$). Errors over all $2^{14}$ inputs; ``ulp'' is $2^{-12}$. Toffoli depth and peak qubits are given for the depth-optimised / ancilla-optimised variants. Space-time is peak qubits $\times$ Toffoli depth (ancilla-optimised). Every row except PPE is built and verified. $^\dagger$Measurement-based clean-up of the swap garbage. $^\ddagger$Estimate from published formulas at the same error.}
\label{tab:single}
\scriptsize
\setlength{\tabcolsep}{2.6pt}
\begin{tabular}{llrrrrrrr}
\toprule
& Design & max err & mean err & ulp & Toffoli & Tof.\ depth & peak qubits & space-time\\
\midrule
& ReLU (reference) & exact & -- & 0 & 13 & 1 / 13 & 39 / 27 & 351\\
\midrule
\multirow{13}{*}{\rotatebox{90}{sigmoid}}
& HardSigmoid & $1.19\times10^{-1}$ & $6.3\times10^{-3}$ & 488 & 12 & 3 / 11 & 37 / 29 & 319\\
& DPWL-0 & $1.89\times10^{-2}$ & $1.6\times10^{-3}$ & 77.6 & 35 & 5 / 17 & 83 / 35 & 595\\
& DPWL-SM ($K{=}1,t{=}2$) & $7.71\times10^{-3}$ & $4.2\times10^{-4}$ & 31.6 & 78 & 20 / 26 & 172 / 100 & 2\,600\\
& DPWL-SM ($K{=}2,t{=}2$) & $2.21\times10^{-3}$ & $2.7\times10^{-4}$ & 9.06 & 131 & 31 / 37 & 268 / 128 & 4\,736\\
& DPWL-SM ($K{=}2,t{=}3$) & $1.02\times10^{-3}$ & $1.4\times10^{-4}$ & 4.18 & 258 & 37 / 53 & 522 / 189 & 10\,017\\
& DPWL-SM ($K{=}2,t{=}5$, exact $\lvert x\rvert$) & $2.59\times10^{-4}$ & $1.2\times10^{-4}$ & 1.06 & 424 & 94 / 106 & 829 / 451 & 47\,806\\
& PWL-QROM ($s{=}6,w_k{=}7,u{=}3$) & $1.99\times10^{-3}$ & $1.7\times10^{-4}$ & 8.17 & 192 & 86 & 132 & 11\,352\\
& PWL-QROM ($s{=}5,w_k{=}6,u{=}6$) & $8.32\times10^{-4}$ & $1.4\times10^{-4}$ & 3.41 & 217 & 109 & 165 & 17\,985\\
& PWL-QROM ($s{=}6,w_k{=}6,u{=}5$, exact) & $2.75\times10^{-4}$ & $1.2\times10^{-4}$ & 1.13 & 262 & 140 & 187 & 26\,180\\
& LUT, unary QROM & $2.44\times10^{-4}$ & $1.0\times10^{-4}$ & 1.00 & 16\,382 & 16\,382 & 40 & 655\,280\\
& LUT, SELECT-SWAP$^\dagger$ ($\lambda{=}32$) & $2.44\times10^{-4}$ & $1.0\times10^{-4}$ & 1.00 & 1\,134 & 890 & 542 & 482\,380\\
& PPE$^\ddagger$ at $2.6\times10^{-4}$ / $10^{-3}$ / $2\times10^{-3}$ & -- & -- & -- & \multicolumn{4}{l}{1\,172 / 788 / 692}\\
\midrule
\multirow{11}{*}{\rotatebox{90}{tanh}}
& HardTanh & $2.38\times10^{-1}$ & $7.6\times10^{-3}$ & 977 & 12 & 4 / 11 & 36 / 29 & 319\\
& DPWL-0 & $3.79\times10^{-2}$ & $1.7\times10^{-3}$ & 155 & 35 & 6 / 17 & 83 / 38 & 646\\
& DPWL-SM ($K{=}2,t{=}2$) & $4.91\times10^{-3}$ & $3.2\times10^{-4}$ & 20.1 & 116 & 32 / 37 & 239 / 128 & 4\,736\\
& DPWL-SM ($K{=}2,t{=}3$) & $2.53\times10^{-3}$ & $1.7\times10^{-4}$ & 10.4 & 292 & 38 / 52 & 591 / 194 & 10\,088\\
& DPWL-SM ($K{=}2,t{=}5$, exact $\lvert x\rvert$) & $4.14\times10^{-4}$ & $3.3\times10^{-5}$ & 1.69 & 509 & 95 / 109 & 1000 / 521 & 56\,789\\
& PWL-QROM ($s{=}5,w_k{=}6,u{=}5$, exact) & $1.11\times10^{-3}$ & $3.5\times10^{-4}$ & 4.53 & 221 & 111 & 181 & 20\,091\\
& PWL-QROM ($s{=}6,w_k{=}6,u{=}4$, exact) & $4.82\times10^{-4}$ & $3.0\times10^{-4}$ & 1.98 & 239 & 129 & 174 & 22\,446\\
& PWL-QROM ($s{=}7,w_k{=}7,u{=}4$, exact) & $2.54\times10^{-4}$ & $3.5\times10^{-5}$ & 1.04 & 303 & 127 & 183 & 23\,241\\
& LUT, unary QROM & $2.44\times10^{-4}$ & $1.1\times10^{-4}$ & 1.00 & 16\,382 & 16\,382 & 41 & 671\,662\\
& LUT, SELECT-SWAP$^\dagger$ ($\lambda{=}32$) & $2.44\times10^{-4}$ & $1.1\times10^{-4}$ & 1.00 & 1\,165 & 906 & 574 & 520\,044\\
& PPE$^\ddagger$ at $2.6\times10^{-4}$ / $10^{-3}$ / $2\times10^{-3}$ & -- & -- & -- & \multicolumn{4}{l}{1\,274 / 948 / 788}\\
\bottomrule
\end{tabular}
\end{table}

Table~\ref{tab:single} lists all designs at the reference precision. The adder-free DPWL-0 sigmoid uses 35 Toffolis at a maximum error of $1.9\times10^{-2}$. Its mean error is $1.6\times10^{-3}$, and its Toffoli depth is 5. DPWL-SM covers $7.7\times10^{-3}$ to $2.6\times10^{-4}$ at 78--424 Toffolis.

\begin{figure}[t]
\centering
\includegraphics[max width=\linewidth,width=\linewidth]{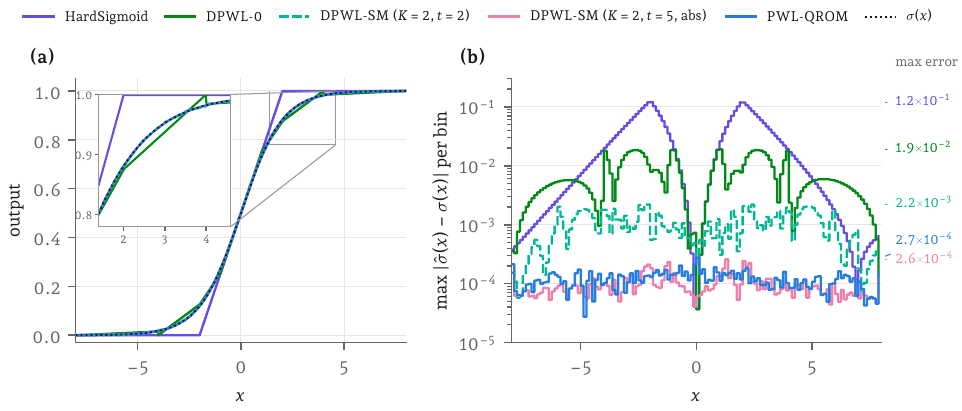}
\caption{Verified sigmoid circuits at $n=14$. \textbf{(a)}~Outputs, with a zoom on the region where the circuits differ. \textbf{(b)}~Absolute error, evaluated on all $2^{14}$ inputs and shown as the largest error in each bin of width $1/8$; the labels give each circuit's maximum error over all inputs. PWL-QROM and exact-magnitude DPWL-SM reach the accuracy of a correctly rounded table.}
\label{fig:curves}
\end{figure}

The multiplier-based PWL-QROM reaches the accuracy of a correctly rounded table ($2.75\times10^{-4}$) with 262 Toffolis and 187 qubits. That is fewer Toffolis than DPWL-SM with exact magnitude (424) and less than half its qubits, at a larger Toffoli depth (140 vs.\ 106). Against the unary table it uses 62$\times$ fewer Toffolis and 25$\times$ less space-time; against SELECT-SWAP with measurement-based clean-up, 4.3$\times$ fewer Toffolis and 18$\times$ less space-time. The unary table has the fewest qubits (40) but a Toffoli depth of 16\,382. Fig.~\ref{fig:curves} shows outputs and errors, and Fig.~\ref{fig:breakdown} (Appendix~\ref{app:details}) attributes the DPWL costs to their stages.

\paragraph{Head-to-head with Zi et al.} Zi \emph{et al.}~\cite{zi2024efficient} give the only other register-level activation circuits we know of, and report $T$-depth and qubits. Their ReLU has $T$-depth 4 with $2n-1$ qubits and no ancillas; their smooth activations use a quantum look-up table (QLUT) built from a SELECT-SWAP network, whose $T$-depth falls as swap qubits are added. Table~\ref{tab:zi} sets their published figures beside our circuits built at the same input widths (E28). For ReLU the two are comparable: ours has $T$-depth 2 with about $3n$ qubits, or $2(n-1)$ with their $2n-1$, so their ancilla-free constant-depth circuit remains the better choice when depth matters. For sigmoid the gap is large. At $n=16$ the QLUT needs 262\,144 swap qubits to reach $T$-depth 72; DPWL-SM ($K{=}2,t{=}2$) reaches $T$-depth 70 with 298 qubits, about 880$\times$ fewer, at a maximum error of $2.2\times10^{-3}$. With $\le1\,024$ swap qubits the QLUT needs $T$-depth $1.3\times10^5$, against 204--232 for exact-magnitude DPWL-SM at $2.4\times10^{-4}$ (472--1\,005 qubits). The QLUT is exact to its output word in its own floating-point format, so the comparison is one of resources at equal input width; the errors of our circuits are listed beside them.

\begin{table}[t]
\centering
\caption{Head-to-head with Zi \emph{et al.}~\cite{zi2024efficient} at equal input width $n$ (E28). Their values are as published (ReLU: Theorem~1; QLUT: Table~II, $T$-depth for a given number of swap qubits, which excludes input and output qubits). Ours are built and verified circuits, depth-optimised / ancilla-optimised; $T$-depth counts 2 per layer of temporary ANDs. Number formats differ (see text).}
\label{tab:zi}
\scriptsize
\setlength{\tabcolsep}{3pt}
\begin{adjustbox}{max width=\linewidth}\begin{tabular}{llrrrr}
\toprule
$n$ & Circuit & max err & Toffoli & $T$-depth & qubits\\
\midrule
8 & ReLU, Zi \emph{et al.} & exact & 7 & 4 & 15\\
  & ReLU, ours & exact & 7 & 2 / 14 & 21 / 15\\
  & sigmoid QLUT, Zi \emph{et al.} & table & -- & 28 / 148 / 1\,548 & $\ge$1\,024 / 256 / 64\\
  & DPWL-0, ours & $4.7\times10^{-2}$ & 11 & 10 / 18 & 31 / 23\\
  & DPWL-SM ($K{=}2,t{=}5$, abs), ours & $5.9\times10^{-3}$ & 77 & 72 / 80 & 147 / 89\\
\midrule
16 & ReLU, Zi \emph{et al.} & exact & 15 & 4 & 31\\
   & ReLU, ours & exact & 15 & 2 / 30 & 45 / 31\\
   & sigmoid QLUT, Zi \emph{et al.} & table & -- & 72 / 560 / 4\,136 / 24\,608 & $\ge$262\,144 / 65\,536 / 16\,384 / 4\,096\\
   & DPWL-0, ours & $1.9\times10^{-2}$ & 43 & 10 / 38 & 101 / 39\\
   & DPWL-SM ($K{=}2,t{=}2$), ours & $2.2\times10^{-3}$ & 146 & 70 / 82 & 298 / 140\\
   & DPWL-SM ($K{=}2,t{=}5$, abs), ours & $2.4\times10^{-4}$ & 514 & 204 / 232 & 1\,005 / 472\\
\bottomrule
\end{tabular}\end{adjustbox}
\end{table}

\subsection{Accuracy--cost sweep and scaling}\label{sec:sweep}

\begin{figure}[t]
\centering
\includegraphics[max width=\linewidth,width=\linewidth]{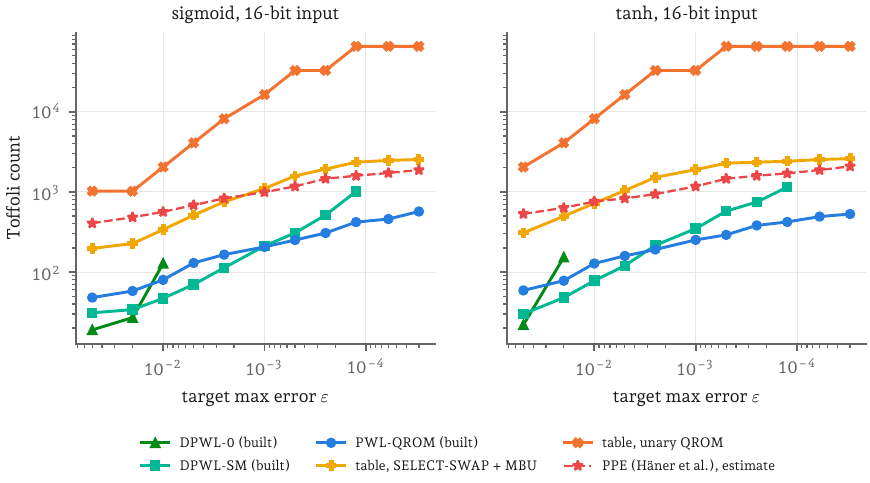}
\caption{Cheapest verified circuit of each family against the target error at 16-bit input (sigmoid and tanh). Every family, baselines included, may truncate the input (Sec.~\ref{sec:model}), and the error is measured on all $2^{16}$ inputs. Tables use measurement-based clean-up. PPE is an estimate.}
\label{fig:sweep}
\end{figure}

Fig.~\ref{fig:sweep} gives the cheapest verified circuit of each family for every target error at 16-bit input. Every family is allowed input truncation. DPWL-SM candidates include palette-capped slope sets ($G=2$--4 distinct slopes), the setting used for the designs of Table~\ref{tab:single}. Without them, DPWL-SM would cost up to 2.0$\times$ more at moderate tolerances. The circuit winners drop $d=5$--6 bits at $\varepsilon=5\times10^{-2}$ and none at $\varepsilon\le10^{-3}$, and the tables use 5--17 address bits.

\begin{itemize}
\item \textbf{Loose tolerances.} DPWL-0 is cheapest for sigmoid at $\varepsilon\ge2\times10^{-2}$ (19--27 Toffolis) and for tanh at $5\times10^{-2}$ (22).
\item \textbf{Moderate tolerances.} DPWL-SM is cheapest for sigmoid from $10^{-2}$ to $2.5\times10^{-3}$ (47--113 Toffolis, 1.5--1.9$\times$ below PWL-QROM) and for tanh from $2\times10^{-2}$ to $5\times10^{-3}$ (48--120 Toffolis, 1.3--1.6$\times$ below PWL-QROM). At $10^{-3}$ (sigmoid) it is within 3\% of PWL-QROM (212 vs.\ 206).
\item \textbf{Tight tolerances.} At $\varepsilon\le10^{-3}$ (sigmoid) and $\le2.5\times10^{-3}$ (tanh), PWL-QROM is cheapest, as Corollary~\ref{cor:scaling} predicts. It reaches $3\times10^{-5}$ with 569 (sigmoid) and 530 (tanh) Toffolis.
\end{itemize}

Across the whole range the compiler's choice is 4.5--10$\times$ (sigmoid) and 4.9--14$\times$ (tanh) cheaper than a correctly rounded SELECT-SWAP table with measurement-based clean-up. It is 3.3--21$\times$ and 3.8--24$\times$ cheaper than the PPE estimate. The comparison with PPE is favourable to PPE: we grant it free symmetry and no uncomputation, and we build our own degree-1 alternative (PWL-QROM) rather than estimating it.

\paragraph{Scaling at matched error.} When the target error tracks the correctly rounded table, every method grows exponentially in the precision, as Corollary~\ref{cor:scaling} predicts; PWL-QROM grows slowest (7.6$\times$ from $n=8$ to 16, against 24$\times$ for SELECT-SWAP and 27$\times$ for DPWL-SM). For sigmoid, DPWL-SM is cheapest at $n=8$ and $n=10$; at $n\ge12$, and for tanh at every $n$, PWL-QROM is cheapest (Fig.~\ref{fig:matched} and the table in Appendix~\ref{app:supp}).

\subsection{Validation on 20 benchmark datasets}\label{sec:nnacc}

\paragraph{Protocol.} We use 20 classic benchmarks from the PMLB collection~\cite{olson2017pmlb,romano2022pmlb} (18 from the UCI repository~\cite{kelly2023uci}, phoneme from the ELENA project, and MNIST~\cite{lecun1998gradient}), listed in Table~\ref{tab:bench}. They span 150--70\,000 samples, 4--784 features and 2--26 classes. The procedure has five steps.
\begin{enumerate}
\item \textbf{Splits.} We use stratified 5-fold cross-validation, so every sample is a test sample exactly once. Missing values (73 cells) are imputed inside each fold with training-fold medians.
\item \textbf{Model selection.} In each fold, a two-hidden-layer MLP is selected on an inner 15\% validation split. The grid is widths $\{32\text{-}16,64\text{-}32\}$ $\times$ learning rates $\{10^{-3},3\times10^{-3}\}$, trained with minibatch Adam and early stopping on validation accuracy.
\item \textbf{Activation families.} We train sigmoid, tanh and ReLU networks, and also \emph{natively} trained HardSigmoid and HardTanh networks.
\item \textbf{Evaluation.} Each selected network is evaluated in floating point and end to end in the bit-exact fixed-point arithmetic of the coherent circuits: 14-bit inputs, 8-bit CSD weights, exact accumulators, saturation and the verified activation, with no retraining.
\item \textbf{Statistics.} For every dataset we compute $\Delta_d$, the pooled out-of-fold accuracy difference, and the agreement of predictions with the floating-point network, which is much finer than accuracy on small sets. Over the 20 datasets we apply a two-sided Wilcoxon signed-rank test~\cite{demsar2006statistical} and TOST equivalence tests~\cite{schuirmann1987comparison} at margins of 0.5 and 0.25 percentage points (pp). All $p$-values are Holm-corrected within each table~\cite{holm1979simple}.
\end{enumerate}
The 0.5 pp margin is well below the median fold-to-fold standard deviation of the floating-point accuracy (1.29 pp; range 0.12--9.25 pp).

\begin{table}[t]
\centering
\caption{Statistics over the 20 datasets: mean, range and number of datasets with $\lvert\Delta\rvert\le0.5$ pp, minimum prediction agreement with floating point (\%), and Holm-corrected $p$-values of the Wilcoxon signed-rank test and of TOST equivalence at margins 0.5 and 0.25 pp. Bold: equivalent at $\alpha=0.05$. ``Drop-in'' hard activations replace sigmoid/tanh in smoothly trained networks; ``trained'' networks use them during training.}
\label{tab:stats}
\scriptsize
\setlength{\tabcolsep}{3pt}
\begin{tabular}{ll rrrrrrr}
\toprule
& Circuit & mean $\Delta$ & range & $\lvert\Delta\rvert\le0.5$ & agree & Wilcoxon & TOST 0.5 & TOST 0.25\\
\midrule
sig & HardSigmoid (drop-in) & $-0.48$ & $[-1.43,+0.28]$ & 13/20 & 93.0 & $1.3\times10^{-3}$ & $0.43$ & $0.98$\\
sig & DPWL-0 & $-0.06$ & $[-0.67,+0.41]$ & 18/20 & 97.8 & $1.00$ & $\mathbf{1.9\times10^{-7}}$ & $\mathbf{2.9\times10^{-3}}$\\
sig & SM(K{=}1,t{=}2) & $-0.02$ & $[-0.67,+0.34]$ & 19/20 & 98.7 & $1.00$ & $\mathbf{3.0\times10^{-9}}$ & $\mathbf{1.0\times10^{-4}}$\\
sig & SM(K{=}2,t{=}2) & $-0.02$ & $[-0.67,+0.20]$ & 19/20 & 98.7 & $1.00$ & $\mathbf{1.6\times10^{-9}}$ & $\mathbf{8.5\times10^{-5}}$\\
sig & SM(K{=}2,t{=}3) & $-0.02$ & $[-0.67,+0.20]$ & 19/20 & 98.4 & $1.00$ & $\mathbf{1.6\times10^{-9}}$ & $\mathbf{8.5\times10^{-5}}$\\
sig & SM(K{=}2,t{=}5,abs) & $-0.02$ & $[-0.67,+0.27]$ & 19/20 & 98.3 & $1.00$ & $\mathbf{2.1\times10^{-9}}$ & $\mathbf{9.9\times10^{-5}}$\\
sig & LUT & $-0.03$ & $[-0.67,+0.27]$ & 19/20 & 98.3 & $1.00$ & $\mathbf{2.1\times10^{-9}}$ & $\mathbf{9.9\times10^{-5}}$\\
sig & PWL-QROM & $-0.02$ & $[-0.67,+0.20]$ & 19/20 & 98.4 & $1.00$ & $\mathbf{1.2\times10^{-9}}$ & $\mathbf{7.4\times10^{-5}}$\\
\midrule
tanh & HardTanh (drop-in) & $-0.44$ & $[-1.70,+0.48]$ & 12/20 & 93.0 & $0.02$ & $0.30$ & $0.94$\\
tanh & DPWL-0 & $-0.06$ & $[-0.59,+0.58]$ & 18/20 & 98.0 & $1.00$ & $\mathbf{7.6\times10^{-8}}$ & $\mathbf{1.9\times10^{-3}}$\\
tanh & SM(K{=}1,t{=}2) & $-0.03$ & $[-0.35,+0.14]$ & 20/20 & 98.2 & $1.00$ & $\mathbf{1.3\times10^{-12}}$ & $\mathbf{4.4\times10^{-7}}$\\
tanh & SM(K{=}2,t{=}2) & $+0.01$ & $[-0.33,+0.29]$ & 20/20 & 98.6 & $1.00$ & $\mathbf{4.3\times10^{-12}}$ & $\mathbf{5.0\times10^{-7}}$\\
tanh & SM(K{=}2,t{=}3) & $-0.02$ & $[-0.33,+0.14]$ & 20/20 & 98.7 & $1.00$ & $\mathbf{3.9\times10^{-14}}$ & $\mathbf{1.6\times10^{-8}}$\\
tanh & SM(K{=}2,t{=}5,abs) & $+0.00$ & $[-0.33,+0.43]$ & 20/20 & 98.7 & $1.00$ & $\mathbf{1.0\times10^{-11}}$ & $\mathbf{9.1\times10^{-7}}$\\
tanh & LUT & $-0.01$ & $[-0.33,+0.29]$ & 20/20 & 98.8 & $1.00$ & $\mathbf{6.9\times10^{-12}}$ & $\mathbf{9.1\times10^{-7}}$\\
tanh & PWL-QROM & $+0.01$ & $[-0.33,+0.29]$ & 20/20 & 98.8 & $1.00$ & $\mathbf{1.2\times10^{-12}}$ & $\mathbf{1.7\times10^{-7}}$\\
tanh & SM(K{=}2,t{=}2)@$[-8,8)$ & $-0.03$ & $[-0.41,+0.14]$ & 20/20 & 99.0 & $1.00$ & $\mathbf{3.6\times10^{-13}}$ & $\mathbf{1.4\times10^{-7}}$\\
tanh & LUT@$[-8,8)$ & $-0.02$ & $[-0.27,+0.14]$ & 20/20 & 98.9 & $1.00$ & $\mathbf{1.4\times10^{-16}}$ & $\mathbf{2.1\times10^{-10}}$\\
\midrule
ReLU & ReLU & $-0.01$ & $[-0.59,+0.66]$ & 17/20 & 98.2 & $0.59$ & $\mathbf{8.4\times10^{-8}}$ & $\mathbf{4.5\times10^{-4}}$\\
\midrule
sig & HardSigmoid (trained) & $+0.05$ & $[-0.30,+0.48]$ & 20/20 & 98.6 & $0.08$ & $\mathbf{8.8\times10^{-11}}$ & $\mathbf{1.3\times10^{-5}}$\\
\midrule
tanh & HardTanh (trained) & $-0.03$ & $[-0.59,+0.96]$ & 16/20 & 98.2 & $0.42$ & $\mathbf{3.0\times10^{-6}}$ & $\mathbf{4.3\times10^{-3}}$\\
\bottomrule
\end{tabular}
\end{table}

\begin{figure}[t]
\centering
\includegraphics[max width=\linewidth,width=\linewidth]{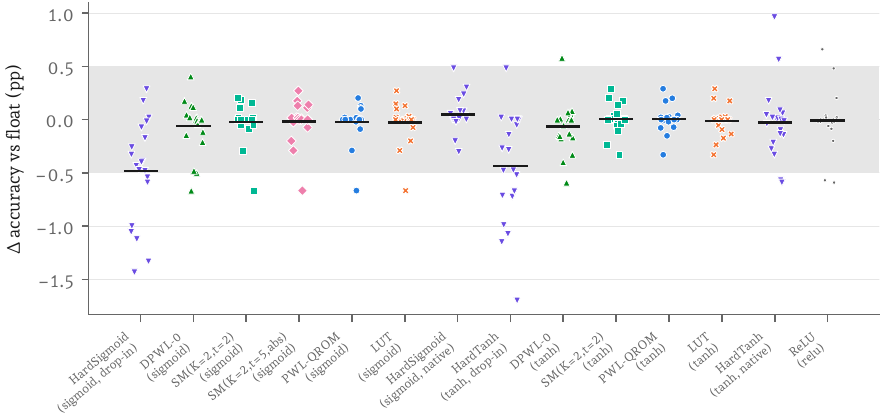}
\caption{Accuracy change from running each network end to end in the arithmetic of the coherent circuits (markers: datasets; bars: means). The grey band is the $\pm0.5$ pp margin.}
\label{fig:delta}
\end{figure}

\paragraph{Results.} Tables~\ref{tab:bench}--\ref{tab:stats} and Fig.~\ref{fig:delta} give the results.
\begin{itemize}
\item \textbf{DPWL and PWL-QROM.} Every DPWL and PWL-QROM circuit is equivalent to floating point at both margins after Holm correction. At $\pm0.5$ pp the largest $p$ is $1.9\times10^{-7}$ (DPWL-0, sigmoid); at $\pm0.25$ pp it is $2.9\times10^{-3}$. Mean effects lie between $-0.06$ and $+0.01$ pp, and at least 97.8\% of predictions agree with floating point on every dataset. That is the behaviour of the correctly rounded table and of the exact ReLU circuit.
\item \textbf{Hard activations swapped into smoothly trained networks} are not equivalent. HardSigmoid loses 0.48 pp on average and up to 1.43 pp (Wilcoxon $p=1.3\times10^{-3}$, Holm), and HardTanh loses up to 1.70 pp.
\item \textbf{Hard activations trained natively} are equivalent, and they reach the same floating-point accuracy. The means over the 20 datasets are 88.4\% for HardSigmoid and 88.3\% for HardTanh, against 88.2\% (sigmoid), 88.4\% (tanh) and 88.3\% (ReLU).
\end{itemize}
Equivalence also holds under rank-based tests and against the correctly rounded table with identical weights, and bootstrap intervals separate the DPWL circuits from swapped hard activations (Appendix~\ref{app:acc}). A precision ablation shows that $n=12$ suffices and that at $n=10$ the format itself, not the approximation, is the limit; input saturation of the format has a negligible effect (Appendix~\ref{app:acc}).

For these feed-forward classifiers trained from scratch, a natively trained hard activation (12 Toffolis) is therefore as good a choice as any. DPWL is the cheapest choice when the model was trained with smooth activations, and Sec.~\ref{sec:gru} shows a case where this matters much more.

\subsection{Gated recurrent network and calibration}\label{sec:gru}

Sigmoid and tanh remain necessary where a gate or a probability is part of the model. In a GRU with 32 hidden units on sequential MNIST (three seeds), every DPWL design and PWL-QROM stays within 0.12 pp of floating point, while swapping in hard gates loses 2.6--8.4 pp; a GRU trained natively with hard gates is as accurate. This is one task with three seeds: it shows that swapped hard gates \emph{can} fail in a recurrent model, not a typical loss. Class probabilities computed with the sigmoid circuits keep their calibration on the nine binary datasets. Details, the GRU cost estimate and the calibration caveats are in Appendix~\ref{app:supp}.

\subsection{End-to-end cost of coherent inference}\label{sec:e2e}

For each of the 20 selected sigmoid networks (fold 0) we count the Toffolis of the complete coherent circuit, with full Bennett uncomputation of the hidden layers. Activations are uncomputed as described in Sec.~\ref{sec:network}: tables by a 252-Toffoli phase lookup, DPWL by reversal, PWL-QROM by recomputation. Per-neuron costs come from closed forms.

The circuits were also \emph{built and run}. For the 19 networks with fan-in $\le64$, the complete circuit with DPWL-SM ($K{=}2,t{=}2$), up to $10^7$ gates and $9.6\times10^5$ Toffolis, was simulated on its fold-0 test inputs (all of them, or the first 1\,000; 9\,541 in total), with every measurement-outcome sequence covered by the symbolic mode. In every case the logits equal the integer reference exactly, the inputs are restored and every ancilla is clean. We repeated this with DPWL-0 activations in the same 19 networks, with the same result. For MNIST we built four first-layer neurons (fan-in 784, about $6\times10^4$ Toffolis each) and the complete second and third layers; all are exact on 500 test images.

\begin{figure}[t]
\centering
\includegraphics[max width=\linewidth,width=\linewidth]{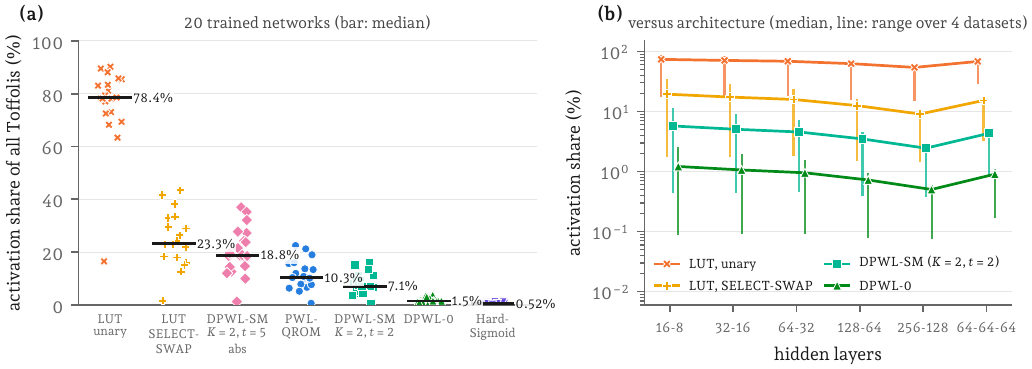}
\caption{Share of activations in the total Toffoli count. \textbf{(a)}~The 20 trained networks (markers; bar and label: median); tables are uncomputed by measurement, and the low outlier in most columns is MNIST. \textbf{(b)}~Versus architecture: median over satimage, letter, optdigits and MNIST, with vertical lines spanning their range.}
\label{fig:share20}
\end{figure}

\paragraph{Share of the activations.} Fig.~\ref{fig:share20}a shows the share of activations in the total Toffoli count:
\begin{center}
\small
\begin{tabular}{lrr}
\toprule
Activation & median share & range\\
\midrule
unary table & 78.4\% & 16.5--90.2\%\\
SELECT-SWAP table (MBU) & 23.3\% & 1.6--43.4\%\\
PWL-QROM & 10.3\% & --\\
DPWL-SM ($K{=}2,t{=}2$) & 7.1\% & --\\
DPWL-0 & 1.5\% & 0.1--3.7\%\\
\bottomrule
\end{tabular}
\end{center}
Total inference cost falls by a median $4.6\times$ (up to $9.8\times$) against unary tables. Against the strongest table it falls by $1.28\times$ (up to $1.70\times$), because measurement-based uncomputation already makes that table cheap (1\,134 Toffolis at $n=14$, against 1\,764 when uncomputed by reversal).

The architecture sweep (Fig.~\ref{fig:share20}b) trained networks with hidden layers 16-8 to 256-128 and a three-layer 64-64-64 on four datasets. The activation share falls as fan-in grows, since linear cost grows with fan-in and activation cost does not. With DPWL-0 the share stays at 0.5--1.2\% (median) for every architecture, while with SELECT-SWAP tables it is 9--20\%.

\paragraph{The linear layers.} The linear layers now set the cost, so we took a first step at them. Every weight costs one adder per non-zero CSD digit. Projecting each trained 8-bit weight onto the nearest value with at most $k$ non-zero digits, without retraining (E22, fold 0, DPWL-0):
\begin{itemize}
\item $k=2$ cuts total Toffolis by a median $1.21\times$ (1.14--1.27$\times$) at a median accuracy change of 0.0 pp (18 of 20 networks lose at most 0.5 pp; worst $-0.88$ pp);
\item $k=1$ (power-of-two weights) cuts them by $2.15\times$, but costs a median 0.94 pp and up to 10 pp, so it would need retraining.
\end{itemize}
The two-digit budget alone saves about as much as replacing the strongest table by DPWL-0 ($1.28\times$), which confirms where further savings must come from. Sec.~\ref{sec:cse} removes about half of the remaining adders without changing any weight.

\paragraph{Resources.} After verified qubit reuse the built networks (DPWL-SM, $K{=}2,t{=}2$) need 3\,074--7\,356 logical qubits. For the other activations we estimate the count by substituting each activation's ancilla and output footprint. These are dominated by the 14-qubit input registers and the kept hidden activations, and the Toffoli depth is 86\% of the Toffoli count because neurons are evaluated sequentially. Under the assumptions of Sec.~\ref{sec:model} (distance 21--23) one inference takes 10--118\,s.

Table~\ref{tab:mnist} gives a trained 784-128-64-10 MNIST network. Its first layer dominates under every activation. Unary tables still spend 15.9\% of all Toffolis on activations (3.2 million). The SELECT-SWAP table spends 1.6\%, DPWL-SM 0.39\% and DPWL-0 0.08\%, at the same accuracy. The network needs about $1.7\times10^7$ Toffolis and $1.75\times10^4$ logical qubits. With one $|CCZ\rangle$ factory at distance 27 this means about 42 minutes and $5\times10^7$ physical qubits per inference. Six factories supply one Toffoli state per $d$ cycles, enough to make the sequential Toffoli chain the limit. They cut this to about 8 minutes (458\,s for DPWL-0, 543\,s for unary tables) for 1\% more physical qubits. If the neurons of a layer run in parallel, the Toffoli depth of the network ($7.8\times10^4$) allows far more: with 24 or 96 factories the runtime falls to 105\,s or 26\,s, and at a physical error rate of $10^{-4}$ ($d=13$) to 51\,s or 13\,s on $1.2$--$1.3\times10^7$ physical qubits (E25, Appendix~\ref{app:supp}). Either way, coherent inference is only sensible as a subroutine (Sec.~\ref{sec:apps}).

\begin{table}[t]
\centering
\caption{Trained MNIST network 784-128-64-10 ($n=14$, full Bennett uncomputation; floating-point accuracy 96.52\%, test set of 14\,000 images). Accuracy and agreement with floating-point predictions in the fixed-point pipeline; activation Toffolis and their share; total Toffolis; peak logical qubits (estimated from the built networks of the other datasets, since the full MNIST circuit was not built); surface-code distance $d$; runtime with one $|CCZ\rangle$ factory; physical qubits.}
\label{tab:mnist}
\scriptsize
\setlength{\tabcolsep}{3pt}
\begin{tabular}{lrrrrrrrrr}
\toprule
Activation & acc.\,\% & agree\,\% & act.\ Toffoli & share & total Toffoli & qubits & $d$ & runtime & phys.\ qubits\\
\midrule
LUT, unary (MBU uncompute) & 96.56 & 99.69 & 3\,193\,728 & 15.87\% & 20\,125\,244 & $\approx$17\,500 & 27 & 50\,min & $5.1\times10^7$\\
LUT, SELECT-SWAP (MBU) & 96.56 & 99.69 & 266\,112 & 1.55\% & 17\,197\,628 & $\approx$18\,000 & 27 & 43\,min & $5.3\times10^7$\\
PWL-QROM & 96.58 & 99.69 & 100\,608 & 0.59\% & 17\,032\,124 & $\approx$18\,000 & 27 & 42\,min & $5.3\times10^7$\\
DPWL-SM ($K{=}2,t{=}5$, abs) & 96.57 & 99.71 & 203\,328 & 1.19\% & 17\,134\,844 & $\approx$18\,700 & 27 & 42\,min & $5.5\times10^7$\\
DPWL-SM ($K{=}2,t{=}2$) & 96.59 & 99.71 & 66\,816 & 0.39\% & 16\,998\,332 & $\approx$17\,700 & 27 & 42\,min & $5.2\times10^7$\\
DPWL-0 & 96.60 & 99.69 & 13\,440 & 0.08\% & 16\,944\,956 & $\approx$17\,600 & 27 & 42\,min & $5.1\times10^7$\\
HardSigmoid (drop-in) & 96.44 & 99.48 & 4\,608 & 0.03\% & 16\,936\,124 & $\approx$17\,100 & 27 & 42\,min & $5.0\times10^7$\\
\bottomrule
\end{tabular}
\end{table}

\subsection{Shared sub-sums in the linear layers}\label{sec:cse}

The linear layers set the cost once activations are compiled, so we ask how many of their adders are redundant, and build the answer. Neuron $j$ of a layer adds one term $g\,2^{s}x_i$ ($g=\pm1$) per non-zero CSD digit of its weights. When two terms occur in several neurons of a layer with the same relative shift and sign, as $\pm2^{s}(x_a\pm2^{d}x_b)$, the bracket can be computed once into a register of its own, with one adder, and added to each of those neurons as a single term. Each use beyond the first saves one adder, and brackets may contain brackets. This is common-subexpression sharing for constant multiplication, standard in classical hardware~\cite{hartley1996subexpression,voronenko2007multiplierless}. In a coherent network a hidden layer's shared registers, like its accumulators, are held until the layer is reversed.

\paragraph{In-place lifting steps.} Reversible hardware offers a form of sharing that needs no new register. The step $x_a\leftarrow x_a+s\,2^{d}x_b$ ($s=\pm1$) is a bijection on the registers and is undone by the opposite step. Applied to two input registers before a layer, it replaces row $b$ of the weight matrix by $W_{b\cdot}-s\,2^{d}W_{a\cdot}$; applied to two accumulators after the layer, $y_q\leftarrow y_q+s\,2^{d}y_p$, it replaces column $q$ by $W_{\cdot q}-s\,2^{d}W_{\cdot p}$. A weight matrix is thus factorised into integer lifting steps, the construction behind integer-to-integer wavelet transforms and multiplierless DCTs~\cite{daubechies1998factoring,calderbank1998wavelet,liang2001fast}, and the integer analogue of synthesising CNOT circuits for linear maps over GF(2)~\cite{patel2008optimal}. There the factorisation is designed for a fixed transform; here a greedy search finds it in trained weights, charging an input step two adders (it is undone after the layer) and an output step one.

\paragraph{Adder counts.} On the 8-bit weights of the 20 fold-0 networks of Sec.~\ref{sec:e2e}, whose CSD digit counts equal those of E22, the sub-sum search removes 44--58\% of the adders: a median $1.99\times$ (1.78--2.11$\times$) in the 19 smaller networks, and from 98\,191 to 41\,043 ($2.39\times$) in MNIST, whose first layer then needs 17\,086 shared registers. Expanding every shared register reproduces every integer weight exactly. In the first layer of MNIST the search commits 256 pairs per round instead of one, which shared less on the smaller networks.

\paragraph{Built circuits.} Adder counts ignore how wide each adder is, how much wider registers become, and how long shared registers are held, so we built the 19 smaller networks gate by gate with an open builder that shares no code with \texttt{ftqact} (\texttt{ftqnn\_tools.build}). It follows Sec.~\ref{sec:network}: one Gidney adder per digit over the accumulator bits that the term can change, accumulator widths from worst-case bounds, the clamp, the released DPWL-0 circuit and the Bennett reversal of the hidden layers; lifting steps and shared registers are built from the same adders. Each network was built in five variants (original; lifting; shared sub-sums and both, at $m=8$ and $m=2$, where $m$ is the minimum number of uses of a shared register), in the paper's arithmetic, in which each term is rounded down as it is added and the expected error is added to the bias, and again with exact accumulators. Every gate of all 304 builds was simulated on the full fold-0 test sets (17\,036 inputs). In every build the logits equal a bit-exact integer reference of that build, the inputs are restored, every temporary AND is uncomputed correctly, and every ancilla is returned clean. With exact accumulators all variants give identical logits. In the paper's arithmetic sharing and lifting change the rounding; test accuracy then fell by at most 0.34 points in any network and variant. The per-network results are in \texttt{reports/built\_rounding\_m8.csv} and the three companion files.

\paragraph{Results.} Table~\ref{tab:cse} gives the measured savings. Shared registers used at least eight times save a median $1.34\times$ Toffolis (1.18--1.43$\times$) for 43\% more logical qubits, because a hidden layer's registers are held until it is reversed, so the space-time volume does not shrink. At $m=2$ the saving rises to $1.83\times$, for 4.6 times the qubits. Lifting alone saves $1.08\times$ for 6\% more qubits and adds little to sharing: it widens the inputs and accumulators, so every remaining adder costs more. Exact accumulators give the same picture (lifting $1.11\times$; sharing at $m=8$, $1.34\times$; both, $1.37\times$). Shared sub-sums are therefore a way to trade qubits for Toffolis, worth it where Toffolis rather than qubits limit the run. Our earlier adder-count estimates of this trade-off overstated the lifting gain and understated the qubits; the built counts replace them.

\paragraph{Tight adders.} The builder's original networks, in the paper's arithmetic, need a median $2.04\times$ (1.87--2.17$\times$) fewer Toffolis and 26\% fewer logical qubits than the circuits of \texttt{ftqact} (E21), at the same accuracy (equal on 14 of 19 test sets and within 0.9 points on the rest, where the builder corrects the rounding bias). The difference lies in the linear layers, whose accumulators in \texttt{ftqact} are wider than they need to be; we did not trace it to a single rule. Tight adders halve the cost of coherent inference without any change to the network, and so double the share of the activations, to a median 3.0\% (1.4--8.0\%) of all Toffolis instead of 1.5\%. The conclusions of Secs.~\ref{sec:e2e}--\ref{sec:scale} stand: the activations remain a few percent of the cost, and the linear layers carry the rest.

\begin{table}[t]
\centering
\caption{Built and verified networks: the 19 smaller networks of Sec.~\ref{sec:e2e} built gate by gate in the paper's arithmetic and simulated on their full fold-0 test sets. Savings are against the builder's own original network; the last row compares that original with the circuits of \texttt{ftqact} (E21). Qubits: change in peak logical qubits. Volume: peak logical qubits times Toffolis, after over before ($<1$ is smaller). $\Delta$acc: change in test accuracy in percentage points, lowest to highest over the networks. Medians, with ranges in brackets.}
\label{tab:cse}
\small
\setlength{\tabcolsep}{2.5pt}
\begin{tabular}{lcccccc}
\toprule
Variant & $m$ & Toffoli saving & qubits (\%) & volume & smaller & $\Delta$acc (pp) \\
\midrule
Lifting & --- & 1.08 [1.01, 1.17] & $+6$ [5, 7] & 0.99 [0.91, 1.05] & 14 of 19 & $-0.18$ to $+1.17$ \\
Shared sub-sums & 8 & 1.34 [1.18, 1.43] & $+43$ [16, 77] & 1.06 [0.97, 1.24] & 3 of 19 & $0$ to $+0.12$ \\
Lifting + shared & 8 & 1.32 [1.17, 1.46] & $+41$ [10, 80] & 1.07 [0.91, 1.28] & 6 of 19 & $-0.10$ to $+0.15$ \\
Shared sub-sums & 2 & 1.83 [1.58, 2.09] & $+355$ [181, 630] & 2.45 [1.75, 3.50] & 0 of 19 & $-0.34$ to $+0.08$ \\
Lifting + shared & 2 & 1.79 [1.58, 2.06] & $+321$ [145, 591] & 2.33 [1.55, 3.43] & 0 of 19 & $-0.34$ to $+0.11$ \\
\midrule
Tight vs \texttt{ftqact} & --- & 2.04 [1.87, 2.17] & $-26$ [$-51$, $-17$] & 0.36 [0.24, 0.42] & 19 of 19 & $-0.88$ to $+0.20$ \\
\bottomrule
\end{tabular}
\end{table}

\subsection{Convolutional networks}\label{sec:cnn}

The networks above are multilayer perceptrons, in which every neuron has a large fan-in. A convolution reuses one small weight column at every position of its output map, so it produces many activations per weight. We trained two sigmoid CNNs on MNIST with the split of Table~\ref{tab:mnist}, three times each with different seeds (E27): CNN-S (5$\times$5 convolution with stride 2 and 8 channels, 3$\times$3 with stride 2 and 16 channels, dense 400-10; 5\,386 parameters, 1\,552 activations) and CNN-M (3$\times$3 convolutions with 16, 32 and 32 channels and strides 1, 2, 2, dense 800-10; 22\,058 parameters, 16\,224 activations). Strides replace pooling, so the networks need no comparators. Every output position of a channel is a neuron built exactly as in Sec.~\ref{sec:network}, with the weights shared across positions. The closed form matched the built neuron of every channel (34 and 90 channels), and sampled neurons of every convolution layer, built with the DPWL-SM ($K{=}2,t{=}2$) circuit, reproduced the integer reference on 400 test patches each for all measurement outcomes, with clean ancillas (fan-in 9--288).

\begin{table}[t]
\centering
\caption{Sigmoid CNNs on MNIST ($n=14$, full Bennett uncomputation, 14\,000 test images, three training seeds; E27). Fixed-point accuracy (mean $\pm$ s.d.), activation share of all Toffolis and total Toffolis (means; shares vary by at most 0.9 points across seeds). Floating-point accuracy: $97.81\pm0.04\%$ (CNN-S) and $98.20\pm0.03\%$ (CNN-M). Both table rows evaluate the same correctly rounded function.}
\label{tab:cnn}
\scriptsize
\setlength{\tabcolsep}{3pt}
\begin{adjustbox}{max width=\linewidth}\begin{tabular}{lrrrrrr}
\toprule
& \multicolumn{3}{c}{CNN-S} & \multicolumn{3}{c}{CNN-M}\\
\cmidrule(lr){2-4}\cmidrule(lr){5-7}
Activation & acc.\,\% & share & total Toffoli & acc.\,\% & share & total Toffoli\\
\midrule
LUT, unary (MBU uncompute) & $97.82\pm0.05$ & 75.3\% & $3.43\times10^7$ & $98.21\pm0.03$ & 69.1\% & $3.91\times10^8$\\
LUT, SELECT-SWAP (MBU) & $97.82\pm0.05$ & 20.3\% & $1.06\times10^7$ & $98.21\pm0.03$ & 15.7\% & $1.43\times10^8$\\
PWL-QROM & $97.82\pm0.05$ & 8.8\% & $9.28\times10^6$ & $98.22\pm0.03$ & 6.6\% & $1.29\times10^8$\\
DPWL-SM ($K{=}2,t{=}5$, abs) & $97.82\pm0.05$ & 16.3\% & $1.01\times10^7$ & $98.21\pm0.03$ & 12.4\% & $1.38\times10^8$\\
DPWL-SM ($K{=}2,t{=}2$) & $97.81\pm0.05$ & 6.0\% & $9.00\times10^6$ & $98.21\pm0.03$ & 4.5\% & $1.27\times10^8$\\
DPWL-0 & $97.83\pm0.05$ & 1.3\% & $8.57\times10^6$ & $98.23\pm0.02$ & 0.9\% & $1.22\times10^8$\\
HardSigmoid (drop-in) & $97.72\pm0.05$ & 0.4\% & $8.50\times10^6$ & $98.16\pm0.07$ & 0.3\% & $1.21\times10^8$\\
\bottomrule
\end{tabular}\end{adjustbox}
\end{table}

\begin{figure}[t]
\centering
\includegraphics[max width=\linewidth,width=\linewidth]{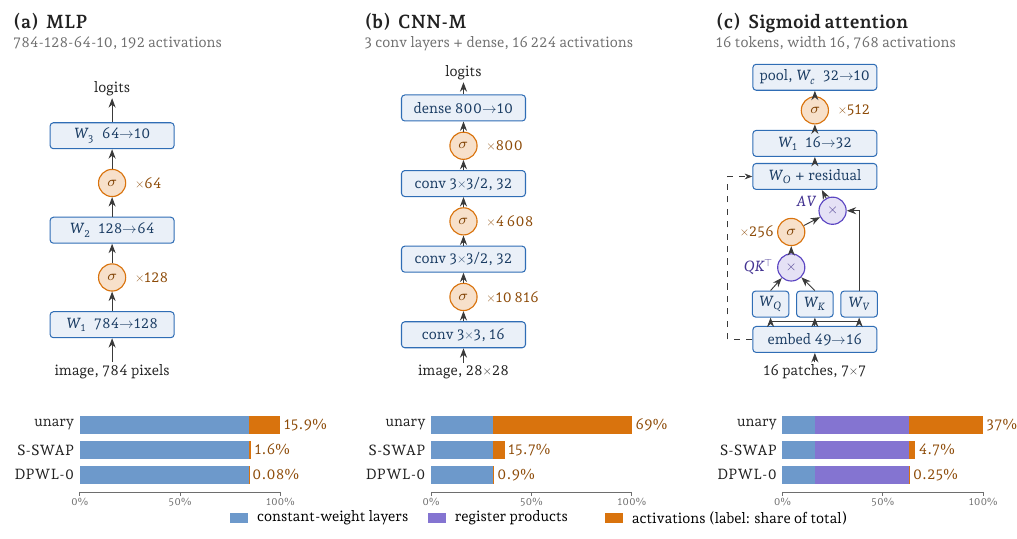}
\caption{Where the Toffolis go in three model types on MNIST. Top: the models, with constant-weight layers (blue), compiled activations ($\sigma$, orange, with their number) and products of two quantum registers ($\times$, purple, attention only). Bottom: Toffolis of the whole coherent network with unary tables, SELECT-SWAP tables (S-SWAP) and DPWL-0, as a percentage of the unary-table network; labels give the activation share. (a) The MLP of Table~\ref{tab:mnist}: large fan-in makes the linear layers dominant. (b) CNN-M (Table~\ref{tab:cnn}, mean of three seeds): shared weights make activations dominant with tables, and DPWL-0 removes them. (c) The sigmoid-attention block (Table~\ref{tab:attn}, mean of three seeds): register products dominate.}
\label{fig:models}
\end{figure}

Table~\ref{tab:cnn} gives the results, and Fig.~\ref{fig:models} compares the three model types. Every compiled smooth circuit matches floating point to within 0.02 points on average, and agrees with it on at least 99.78\% (CNN-S) and 99.82\% (CNN-M) of test images in every run. The activation share is far higher than in the MLPs. The unary table spends 75\% (CNN-S) and 69\% (CNN-M) of all Toffolis on activations, and even the SELECT-SWAP table, which is 1.6\% on the MNIST MLP, spends 20\% and 16\%. DPWL-0 brings this to 1.3\% and 0.9\%. Against the SELECT-SWAP table, the whole network is then 1.23--1.24$\times$ (CNN-S) and 1.18$\times$ (CNN-M) cheaper, against 1.015$\times$ for the MNIST MLP; against the unary table, 3.9--4.1$\times$ and 3.2$\times$. The same weight sharing also makes the CNNs cheaper overall: CNN-S needs half the Toffolis of the 784-128-64-10 MLP ($8.6\times10^6$ against $1.7\times10^7$) at higher accuracy (97.83\% against 96.60\%). Once the activations are compiled with DPWL-0, the linear layers again carry 98.7\% and 99.1\% of the cost. CNN-M stores all 16\,224 hidden activations, which puts its peak at about $2.1\times10^5$ logical qubits; uncomputing each layer before the next is computed would lower this at the price of recomputation.

\subsection{Attention}\label{sec:attn}

Attention adds a cost that neither MLPs nor CNNs have: products of two \emph{quantum} registers, $QK^{\top}$ and $AV$. We trained a one-block vision transformer on MNIST (E29): 16 patches of 7$\times$7 pixels, embedding width 16, one attention head, a residual connection, a feed-forward layer of 32 sigmoid units and mean pooling (2\,938 parameters). It uses sigmoid attention, $A=\sigma(QK^{\top}/4-\ln T)$, which replaces the softmax by an element-wise sigmoid with bias $-\ln T$ and matches softmax attention in accuracy~\cite{ramapuram2024sigmoid}, so every nonlinearity is a sigmoid: 256 in the attention map and 512 in the feed-forward layer. Each product is a multiply-accumulate neuron: for every bit of one operand, the AND-copy of the other (sign-extended) is added into the accumulator with a Gidney adder, the top row of a signed operand is subtracted, and the copies are erased by measurement. A score neuron (16 products of two 14-bit registers) costs 8\,644 Toffolis before uncomputation. The construction is proved exhaustively at small widths, and a built score neuron with the DPWL-SM ($K{=}2,t{=}2$) circuit and a built $AV$ neuron reproduce the integer reference on 300 test inputs each, for all measurement outcomes, with clean ancillas.

\begin{table}[t]
\centering
\caption{Sigmoid-attention transformer on MNIST ($n=14$, full Bennett uncomputation, 14\,000 test images, three training seeds; E29). Fixed-point accuracy (mean $\pm$ s.d.), share of all Toffolis spent on activations and on register products, and total Toffolis (mean). Floating-point accuracy: $91.91\pm0.80\%$. Both table rows evaluate the same correctly rounded function.}
\label{tab:attn}
\scriptsize
\setlength{\tabcolsep}{3pt}
\begin{adjustbox}{max width=\linewidth}\begin{tabular}{lrrrr}
\toprule
Activation & acc.\,\% & activations & products & total Toffoli\\
\midrule
LUT, unary (MBU uncompute) & $91.55\pm1.06$ & 37.0\% & 47.0\% & $3.46\times10^7$\\
LUT, SELECT-SWAP (MBU) & $91.55\pm1.06$ & 4.7\% & 71.1\% & $2.29\times10^7$\\
PWL-QROM & $91.55\pm1.04$ & 1.7\% & 74.9\% & $2.36\times10^7$\\
DPWL-SM ($K{=}2,t{=}5$, abs) & $91.54\pm1.06$ & 3.4\% & 73.6\% & $2.41\times10^7$\\
DPWL-SM ($K{=}2,t{=}2$) & $91.56\pm1.06$ & 1.2\% & 73.7\% & $2.21\times10^7$\\
DPWL-0 & $91.58\pm1.04$ & 0.25\% & 74.4\% & $2.18\times10^7$\\
HardSigmoid (drop-in) & $90.23\pm0.40$ & 0.09\% & 72.8\% & $2.04\times10^7$\\
\bottomrule
\end{tabular}\end{adjustbox}
\end{table}

Table~\ref{tab:attn} and Fig.~\ref{fig:models}c give the results. Every compiled smooth circuit matches the correctly rounded table to within 0.03 points; the fixed-point pipeline as a whole, with its 8-bit weights and saturated scores, costs 0.35 points against floating point, and a drop-in hard sigmoid costs 1.7. The register products take about three quarters of all Toffolis, the constant-weight layers a quarter, and the activations 37\% with unary tables, 4.7\% with SELECT-SWAP and 0.25\% with DPWL-0, a whole-network saving of 1.58$\times$ and 1.05$\times$. One effect is specific to attention: the width of the activation's output sets the width of the $AV$ products. The 14-bit outputs of PWL-QROM and exact-magnitude DPWL-SM make those products 9\% more expensive, so these two circuits cost more in total than the 12-bit SELECT-SWAP table although their own cost is lower. In attention the compiler should therefore count the output width, and the main remaining cost is the register products, not the nonlinearity.

\subsection{Softmax attention}\label{sec:softmax}

Sigmoid attention kept every nonlinearity a sigmoid. Standard transformers use softmax, which needs an exponential, a sum and a division over each row of scores. We built it from the same parts (E34). For a row of $T$ scores $S_j$ in the $(n,f)$ format, the circuit computes
\begin{enumerate}
\item the row maximum $m$ with a comparator tree ($T-1$ nodes, each a subtraction and a controlled selection);
\item $a_j=m-S_j\geq0$ in $n+1$ bits;
\item $e_j=\exp(-a_j)$ with $P_e=12$ fractional bits;
\item the row sum $\Sigma=\sum_j e_j$ with an adder chain;
\item $r=1/\Sigma$ with $P_r=12$ fractional bits, from $\Sigma$ truncated to 8 fractional bits;
\item the weights $p_j=\lfloor e_j r\,2^{-P_r}\rfloor$ with one register product each.
\end{enumerate}
The exponential and the reciprocal are decreasing, while DPWL circuits build increasing magnitudes. The compiler therefore fits $1-\exp(-a)$ and $1-1/\max(\Sigma,1)$, and the circuit outputs their bitwise complement $2^{P}-1-y$, which costs X gates and no Toffolis. Subtracting the maximum makes the largest $e_j$ equal to $1-2^{-P_e}$, so $\Sigma\geq1-2^{-P_e}$ and the reciprocal is needed only on $[1,T]$. Because $e_j<2^{P_e}$ and $r<2^{P_r}$, every $p_j<2^{P_e}$, so the weights need no saturation and feed the $AV$ products of Sec.~\ref{sec:attn} unchanged. Everything except the weights is uncomputed.

We use two DPWL-SM designs ($K=2$): SM-4, with at most four slope groups per term register ($\exp$: 151 Toffolis, maximum error $3.7\times10^{-3}$; $1/x$: 145 Toffolis, $7.1\times10^{-3}$), and SM-full, with no cap ($\exp$: 261 Toffolis, $2.8\times10^{-3}$; $1/x$: 290 Toffolis, $2.7\times10^{-3}$). Both are verified exhaustively ($2^{15}$ and $2^{14}$ inputs). A whole 16-score row of each design reproduces the integer reference on 300 score rows of the trained model, for all measurement outcomes, with clean ancillas. The baseline replaces the two DPWL circuits with correctly rounded tables (SELECT-SWAP with measurement-based uncomputation, or unary iteration). We give the exponential table only 12 address bits, after a clamp at $a<16$ whose cost we do not count.

\begin{table}[t]
\centering
\caption{Softmax attention (E34): the E29 transformer with softmax in place of sigmoid attention, MNIST, three seeds (mean $\pm$ s.d.). Accuracies are those of the exact integer reference. ``Ideal'' is the exact softmax of the integer scores, rounded to 12 bits, with no circuit. Range-matched training saturates the float model exactly where the circuits saturate. Toffoli counts use full Bennett uncomputation; one softmax row covers its forward pass, its Bennett uncomputation and the final reversal.}
\label{tab:softmax}
\scriptsize
\setlength{\tabcolsep}{3pt}
\begin{adjustbox}{max width=\linewidth}\begin{tabular}{lrr}
\toprule
\multicolumn{3}{l}{\emph{Test accuracy (\%), bias-corrected}}\\
 & plain training & range-matched training\\
floating point & $90.73\pm2.27$ & $91.84\pm1.08$\\
ideal softmax, LUT sigmoid & $88.09\pm5.06$ & $91.76\pm1.09$\\
table softmax, LUT sigmoid & $88.09\pm5.07$ & $91.75\pm1.08$\\
SM-full, DPWL-SM ($K{=}2,t{=}2$) & $88.10\pm5.05$ & $91.75\pm1.08$\\
SM-4, DPWL-0 & $88.10\pm5.05$ & $91.76\pm1.07$\\
\midrule
\multicolumn{3}{l}{\emph{Cost}}\\
 & per softmax row & whole model (softmax share)\\
SM-4, DPWL-0 & 43\,784 & $2.265\times10^{7}$ (3.1\%)\\
SM-full, DPWL-SM ($K{=}2,t{=}2$) & 58\,271 & $2.302\times10^{7}$ (4.0\%)\\
tables, SELECT-SWAP (MBU) & 53\,228 & $2.348\times10^{7}$ (3.6\%)\\
tables, unary (MBU) & 181\,132 & $3.333\times10^{7}$ (8.7\%)\\
sigmoid attention, DPWL-0 (E29 recipe) & -- & $2.197\times10^{7}$\\
\bottomrule
\end{tabular}\end{adjustbox}
\end{table}

Table~\ref{tab:softmax} gives the results. In every seed and both training modes, the compiled and table softmax stay within 0.06 points of the ideal softmax of the same integer scores, so the circuits cost no accuracy. With plain training, one seed lost 6--7 points in every fixed-point model, the ideal one included. That seed's float model had learned scores of up to 233, far outside the $[-32,32)$ range of the format, and 4\% of them saturate; 8-bit weights alone cost it nothing ($88.2\%$ against $88.1\%$). Softmax is invariant to a shift of the scores but not to their saturation. When the float model is trained with the same saturation as the circuits (range-matched training, a clip in the forward pass and a zero gradient beyond it), the fixed-point models come within 0.24 points of floating point on every seed (0.08 on average), and the spread across seeds falls from 5.1 to 1.1 points.

Softmax costs 3.1\% of all Toffolis with SM-4 and DPWL-0, and the model costs $1.03\times$ as much as with sigmoid attention. Most of a row's cost is not in the exponential or the reciprocal: the normalising products take 12\,480 Toffolis of its 21\,202 forward Toffolis, the maximum 1\,260 and the sum 512. Against SELECT-SWAP tables the compiled softmax saves 18\% per row and 3.5\% of the model; against unary tables, $4.1\times$ per row and $1.47\times$ on the model. Softmax attention is therefore affordable in fault-tolerant inference, and its cost is again set by register products, not by the nonlinearity.

\subsection{Larger models}\label{sec:scale}

The models above are small. To check that the cost picture holds at a larger scale, we first costed two networks on a CIFAR-sized input of 32$\times$32$\times$3 pixels with exactly the same fixed-point contract and cost model (E30), without training them:
\begin{itemize}
\item \textbf{CNN-L} has four sigmoid convolutions, 3$\times$3 with 32, 64, 64 and 128 channels and strides 1, 2, 1, 2, and a dense classifier: 161\,888 weights and 53\,760 activations.
\item \textbf{ATT-L} has 64 tokens of 4$\times$4$\times$3 pixels, width 64 and four sigmoid-attention blocks, each with a feed-forward layer $64\to128\to64$ and residual connections: 207\,872 weights and 49\,152 activations.
\end{itemize}
Toffoli counts depend on the weights only through the CSD digits of the 8-bit codes and the accumulator widths. We therefore drew the codes from the trained CNN-M and attention models, layer role by layer role, with the scale set by the fan-in. As a check, we repeated the costing with untrained Gaussian weights.

\begin{table}[t]
\centering
\caption{Costed larger networks on a 32$\times$32$\times$3 input ($n=14$, full Bennett uncomputation; E30). Weight codes are drawn from the trained CNN-M and attention models; the bracketed shares use Gaussian weights instead. Runtime and physical qubits follow the surface-code model of Sec.~\ref{sec:model}, with peak logical qubits estimated from the register sizes.}
\label{tab:scale}
\scriptsize
\setlength{\tabcolsep}{3pt}
\begin{adjustbox}{max width=\linewidth}
\begin{tabular}{llrrrr}
\toprule
Model & Activation & act.\ share & total Toffoli & $d$ & runtime\\
\midrule
CNN-L & LUT, unary (MBU) & 40.0\% [38.8\%] & $2.24\times10^{9}$ & 33 & 113\,h\\
 & LUT, SELECT-SWAP (MBU) & 5.3\% [5.0\%] & $1.42\times10^{9}$ & 33 & 71\,h\\
 & PWL-QROM & 2.1\% [2.0\%] & $1.37\times10^{9}$ & 33 & 69\,h\\
 & DPWL-SM ($K{=}2,t{=}2$) & 1.4\% [1.3\%] & $1.36\times10^{9}$ & 33 & 69\,h\\
 & DPWL-0 & 0.28\% [0.27\%] & $1.35\times10^{9}$ & 33 & 68\,h\\
\midrule
ATT-L & LUT, unary (MBU) & 12.6\% [13.2\%] & $6.49\times10^{9}$ & 35 & 347\,h\\
 & LUT, SELECT-SWAP (MBU) & 1.2\% [1.2\%] & $5.74\times10^{9}$ & 35 & 307\,h\\
 & PWL-QROM & 0.42\% [0.44\%] & $6.09\times10^{9}$ & 35 & 326\,h\\
 & DPWL-SM ($K{=}2,t{=}2$) & 0.30\% [0.32\%] & $5.69\times10^{9}$ & 35 & 304\,h\\
 & DPWL-0 & 0.061\% [0.064\%] & $5.68\times10^{9}$ & 35 & 304\,h\\
\bottomrule
\end{tabular}
\end{adjustbox}
\end{table}

Table~\ref{tab:scale} gives the results. In CNN-L the unary table still spends 40\% of all Toffolis on activations, against 0.28\% for DPWL-0. DPWL-0 needs 1.66$\times$ fewer Toffolis than the unary table and 1.05$\times$ fewer than SELECT-SWAP, which shortens the estimated runtime from 113 to 68 hours at the same code distance. The table share is lower than in CNN-M (69\%) because the deeper layers have a fan-in of up to 576, so each activation is shared by more additions. In ATT-L the register products take 77\% of all Toffolis, as in the small model. The activations take 12.6\% with unary tables and 0.06\% with DPWL-0, and once again the 14-bit output of PWL-QROM makes the $AV$ products dearer than with the 12-bit table. Gaussian weights change every share by at most 1.2 points. At this scale too, an adder-free activation removes the nonlinearity from the cost: what remains is the linear layers and, in attention, the register products.

\paragraph{CNN-L trained on CIFAR-10.} We then trained CNN-L on CIFAR-10 (E32): three seeds, 40 epochs each, on one laptop GPU. Batch normalisation was used during training only and then folded exactly into the convolutions, so the network the circuits run is plain convolution, bias and sigmoid. In floating point it reaches $78.64\pm0.28\%$. Table~\ref{tab:cifar} gives the exact fixed-point accuracy of the integer reference, which the circuits reproduce bit for bit, and the cost of the trained network.

\begin{table}[t]
\centering
\caption{CNN-L trained on CIFAR-10 (E32; three seeds, mean $\pm$ s.d.). Accuracies are those of the exact integer reference ($n=14$, $f=8$, 8-bit CSD weights with one scale per layer); ``8-bit weights only'' quantises the weights and keeps everything else in floating point. The bias correction changes one classical constant per neuron and no gate. Costs use full Bennett uncomputation and the surface-code model of Sec.~\ref{sec:model} ($d=33$ for every design).}
\label{tab:cifar}
\scriptsize
\setlength{\tabcolsep}{4pt}
\begin{adjustbox}{max width=\linewidth}
\begin{tabular}{lrr}
\toprule
\multicolumn{3}{l}{\emph{Test accuracy (\%)}}\\
floating point & \multicolumn{2}{r}{$78.64\pm0.28$}\\
8-bit weights only (floating point) & \multicolumn{2}{r}{$77.89\pm0.14$}\\
 & no correction & bias-corrected\\
exact, correctly rounded table & $75.55\pm1.58$ & $77.85\pm0.17$\\
exact, DPWL-0 & $75.42\pm1.50$ & $77.46\pm0.40$\\
agreement with floating point, DPWL-0 & $87.3\pm3.7$ & $92.8\pm1.0$\\
\midrule
\multicolumn{3}{l}{\emph{Cost of the trained network}}\\
 & activation share & total Toffoli (runtime)\\
LUT, unary (MBU) & 42.2\% & $2.12\times10^{9}$ (107\,h)\\
LUT, SELECT-SWAP (MBU) & 5.7\% & $1.30\times10^{9}$ (66\,h)\\
DPWL-0 & 0.31\% & $1.23\times10^{9}$ (62\,h)\\
\bottomrule
\end{tabular}
\end{adjustbox}
\end{table}

Without a correction, every activation design, the correctly rounded table included, loses about 3 points, and the four designs we evaluated (DPWL-0, DPWL-SM, PWL-QROM and the table) agree to within 0.13 points. The loss is therefore not in the activation. It comes from the right shifts of the CSD terms: each nonzero digit adds $\pm\lfloor x\,2^{k}\rfloor$ with $k<0$, which discards low bits. With a fan-in of up to 576 and about three digits per weight, a neuron sums some 1\,700 such terms, and their mean error of about half a unit adds up to a systematic bias. Its expectation is known in advance, $\sum \pm(1-2^{k})/2$ over the terms of each neuron, so we add it to the neuron's bias constant. The circuits are unchanged except for that classical constant: no extra qubits and no extra Toffolis. With the correction, the correctly rounded table reaches $77.85\pm0.17\%$, the accuracy of 8-bit weights alone ($77.89\pm0.14\%$), and DPWL-0 reaches $77.46\pm0.40\%$, 1.2 points below floating point and 0.4 points below the table. On the MNIST networks of Secs.~\ref{sec:e2e}--\ref{sec:attn}, retrained with their original seeds, the correction changes the accuracy of DPWL-0 by at most 0.24 points on any seed (Appendix~\ref{app:bias}), so it is safe to apply always.

The trained network costs what Table~\ref{tab:scale} estimated. Activations take 0.31\% of all Toffolis with DPWL-0, against 42.2\% with unary tables and 5.7\% with SELECT-SWAP. The total falls from $2.12\times10^{9}$ to $1.23\times10^{9}$ Toffolis (1.72$\times$), and the estimated runtime from 107 to 62 hours at the same code distance.

\paragraph{Quantisation-aware fine-tuning.} All models above are trained in floating point and quantised afterwards. Fine-tuning the MNIST MLP and the attention model through the fixed-point model, with DPWL-0 in the loop, gains nothing over equally long training in floating point (Appendix~\ref{sec:qat}), so post-training quantisation is not the limiting step.

\subsection{Applications: a network as a quantum oracle}\label{sec:apps}

A compiled network can serve as a phase oracle. We compiled a 2-2-1 network with two 4-bit inputs and a DPWL-0 hidden layer into an oracle and ran Grover search on it in Qiskit Aer; the measured success probabilities follow theory (Fig.~\ref{fig:grover}, Appendix~\ref{app:supp}). For amplitude estimation we report Toffolis per oracle call only: data loading, the controlled oracle and the cost of a quantum call against a classical sample are not included, so the query counts show an asymptotic, not a practical, advantage (Appendix~\ref{app:supp}).

%%%%%%%%%%%%%%%%%%%%%%%%%%%%%%%%%%%%%%%%%%%%%%%%%%%%%%%%%%%%%%%%%%%%%%%%%%
\FloatBarrier
\section{Discussion and limitations}\label{sec:discussion}

\paragraph{Strong baselines and the place of DPWL.} Every baseline was given the same tools as our own circuits: tables use measurement-based clean-up and input truncation, and the multiplier-based alternative is built rather than estimated. This lowers the measured advantage over tables (a SELECT-SWAP table costs 1\,134 Toffolis at $n=14$, against 1\,764 when uncomputed by reversal), and it exposes a regime in which DPWL is not the best choice. At errors below $\sim10^{-3}$, a coefficient table with one multiplier (PWL-QROM) is cheaper than DPWL-SM, and it scales better with precision (Corollary~\ref{cor:scaling}, Fig.~\ref{fig:matched}). We therefore present DPWL as the method of choice for low and moderate precision, and the compiler, with its verification, as the contribution that selects among all families. The ingredients have precedents: DPWL-0 is the reversible analogue of PLAN~\cite{amin1997piecewise}, and PWL-QROM is the QROM-based interpolation of Sanders \emph{et al.}~\cite{sanders2020compilation}, a degree-1 piecewise polynomial~\cite{haner2018optimizing}, with the measured table clean-up of Berry et al.~\cite{berry2019qubitization}. Slope multiplexing (DPWL-SM) is the one new circuit family, and with palette-capped slopes it is the cheapest choice at moderate tolerances ($10^{-2}$ to $2.5\times10^{-3}$ for sigmoid, $2\times10^{-2}$ to $5\times10^{-3}$ for tanh). The headline holds either way: the cheapest circuit that preserves accuracy is DPWL-0 (19--35 Toffolis), and every family the compiler selects keeps activations a small share of the network cost: at most a few percent in the MLPs, and 1--16\% in the CNNs, where tables take 16--75\%.

\paragraph{Newer table constructions.} Our tables use SELECT-SWAP lookup. Recent constructions lower its leading Toffoli cost by about $2\times$, and by up to about $4\times$ when combined~\cite{motlagh2026halving,motlagh2026dense}; we did not build them. They would make every table baseline here cheaper by at most about these factors, and PWL-QROM, whose coefficient lookup is a table, somewhat cheaper too. At $n=14$ the measurement-cleaned SELECT-SWAP table (1\,134 Toffolis) would still cost several times more than DPWL-0 (35), but the whole-network savings against the strongest table, already modest, would shrink further.

\paragraph{Hard activations, and when smooth ones are needed.} Natively trained HardSigmoid and HardTanh (12 Toffolis) were as accurate as smooth activations on all 20 feed-forward benchmarks and on the GRU. A model built for coherent deployment would normally be trained for its target arithmetic, and then a hard activation is the cheapest sound choice; the compiler includes it. Smooth circuits are needed in three situations:
\begin{itemize}
\item the model is already trained with sigmoid or tanh and is not retrained; in a GRU, swapping in hard gates cost up to 8.4 pp, whereas DPWL-0 cost at most 0.12 pp;
\item the output is a probability whose calibration matters;
\item the function itself is the object of interest, as in the many quantum algorithms that evaluate sigmoid-like or exponential functions coherently.
\end{itemize}
We regard the first as the weakest motivation for coherent inference specifically.

\paragraph{Significance.} The results answer the title's question in a narrow sense. With naive tables, activations do dominate small networks (78\% median). With the strongest table they are already a minority (23\%; 1.6\% on MNIST), and the compiler reduces them to 1.5\%. The total saving against that table is modest (1.28$\times$ median), because the linear layers dominate. Convolutional networks change the balance (Sec.~\ref{sec:cnn}): weight sharing makes their linear layers cheap per activation, so even the strongest table takes 16--20\% of all Toffolis, and compiling the activations saves 1.18--1.24$\times$ on the whole network (3.2--4.1$\times$ against unary tables). The more a model shares its weights, the more the activation circuits matter. Attention moves the bottleneck again (Sec.~\ref{sec:attn}): products of two quantum registers take about three quarters of the cost, and compiled activations 0.25--1.2\%. That is where the cost of coherent inference now lies. Built gate by gate (Sec.~\ref{sec:cse}), tight adders halve the cost of the small networks, which doubles the activations' share to a median 3\%; shared sub-sums save a further $1.34\times$ but need 43\% more qubits, and in-place lifting adds little. We did not optimise the linear layers further through CSD-aware training or windowed arithmetic~\cite{gidney2019windowed}.

\paragraph{Register against amplitude encoding.} A polynomial nonlinearity applied by QSVT to a block-encoded vector~\cite{rattew2026accelerating} pays $d$ calls to the block encoding per application, for all $N$ entries at once. Chebyshev interpolation needs degree $d=9$--17 for sigmoid on $[-8,8]$ and 41--65 on $[-32,32)$ at $\varepsilon=2\times10^{-2}$--$10^{-3}$ (tanh: 23--39 and 95--145; E24). If the block encoding loads classical data by a table each call ($\approx N$ Toffolis), that is $\approx d$ Toffolis per entry, comparable to our 27--252, and fewer in most settings; with a QRAM of polylogarithmic cost per call it is far fewer. These counts ignore rotation synthesis, normalisation of the vector and amplitude amplification, all of which favour QSVT, and the input range itself must cover the rescaled amplitudes. Register encoding is the choice when the activation feeds exact arithmetic, as in the networks here, and when the result must be deterministic; amplitude encoding is the choice for wide layers when cheap data access is available. A cost comparison of complete networks under both encodings is open.

\paragraph{Depth and qubits.} DPWL-0 and hard activations have Toffoli depth 3--6 and need 29--38 qubits. DPWL-SM reaches depth 94 with exact magnitude, and up to 451 qubits after reuse. PWL-QROM has fewer qubits (132--187) but a sequential multiplier (depth 86--140). The unary table has the fewest qubits but a depth equal to its size. Carry-lookahead adders and parallel multipliers would trade qubits for depth. Constant-depth sigmoid circuits, analogous to the constant-depth ReLU of~\cite{zi2024efficient}, remain open.

\paragraph{Models and estimates.} All activation and table costs come from built, verified circuits. Network Toffoli counts come from closed forms that match every built neuron, and complete networks are simulated on their test sets. They use \texttt{ftqact}'s accumulator widths; an independent build with tight adders needs about half as many Toffolis (Sec.~\ref{sec:cse}), so the activation shares reported for the networks would be about twice as large, still a few percent. The PPE numbers are estimates that favour PPE. Read-out is not part of the network cost: in the oracle of Sec.~\ref{sec:apps} the decision is the sign bit of a logit (no extra Toffolis), and a $C$-way argmax by pairwise comparison would add roughly $4(C-1)w$ Toffolis for $w$-bit logits, about $10^3$ for MNIST, which is below $0.01\%$ of the total. The surface-code figures assume Gidney--Fowler $|CCZ\rangle$ factories, a fixed cycle time and a $2\times$ routing overhead; E25 varies the error rate, the number of factories and the degree of parallelism, but layout and scheduling are not modelled, so the figures are order-of-magnitude only. The compiler fits parameters by local search; for DPWL-SM palettes the greedy search matched an exhaustive one in 10 of 12 test instances.

\paragraph{Validation scope.} The benchmarks are tabular and image classification with small MLPs, two small CNNs and one small transformer on MNIST (three seeds each), and one GRU (one task, three seeds). The accuracy study uses the fixed 14-bit designs of Table~\ref{tab:single}; the 16-bit sweep winners are characterised by their exact maximum error, which bounds their deviation from the ideal function, but were not run through the benchmark networks. The attention model is a single small block (91.9\% floating-point accuracy) with sigmoid attention, and a softmax variant built from the same compiler (Sec.~\ref{sec:softmax}). Of the larger models in Sec.~\ref{sec:scale}, CNN-L was trained on CIFAR-10 and ATT-L was only costed. At CIFAR scale the fixed-point arithmetic needed a bias correction (Sec.~\ref{sec:scale}); on the smaller networks it changes the accuracy of DPWL-0 by at most 0.24 points on any seed (Table~\ref{tab:bias}), and their results in Secs.~\ref{sec:e2e}--\ref{sec:attn} are given without it. The softmax model also showed that a trained network must stay inside the range of the fixed-point format, which training with the circuits' saturation ensures. Quantisation-aware fine-tuning gave no gain over equally long training in floating point (Appendix~\ref{sec:qat}); whether it would make designs cheaper than DPWL-0 usable was not tested. Coherent inference is only useful as a subroutine (Sec.~\ref{sec:apps}). We show that it works and what it costs, but we do not claim that it beats classical inference for the tasks above.

\paragraph{Extensions.} $x\cdot\phi(x)$ activations (SiLU, GELU) need one multiplication on top of a compiled $\phi$, and fit the compiler as the softmax of Sec.~\ref{sec:softmax} does. Uncomputing DPWL-0 outputs by measurement would need only a recomputation of the selection stage, and would lower the network cost further.

%%%%%%%%%%%%%%%%%%%%%%%%%%%%%%%%%%%%%%%%%%%%%%%%%%%%%%%%%%%%%%%%%%%%%%%%%%
\section{Conclusion}

Sigmoid and tanh need neither exponentially large lookup tables nor general polynomial evaluation on fault-tolerant hardware. A compiler over hard, DPWL, table-plus-multiplier and table circuits returns the cheapest verified circuit in its search space for any target error. DPWL-0 is cheapest at the accuracy that inference needs (19--35 Toffolis), DPWL-SM is cheapest at moderate precision, and PWL-QROM at high precision. Every family's winner costs a small fraction of the strongest table and polynomial baselines. On 20 benchmarks, with cross-validation, model selection and Holm-corrected equivalence tests, every smooth-activation circuit is statistically equivalent to floating point. In coherent networks built gate by gate and verified on their test sets, activations become a few percent of the cost, and the remaining cost sits in the linear layers. There, built and verified circuits show that tight adders halve the cost of the small networks, and that sharing sub-sums across neurons trades qubits for a further $1.34\times$ fewer Toffolis; a two-digit weight budget adds a further, nearly free saving. In convolutional networks, where table activations would take up to three quarters of all Toffolis, compiled circuits keep them near 1\%; in attention, where the cost moves to products of quantum registers, they stay at 0.25--1.2\%. Against the table circuits of Zi \emph{et al.} at equal input width, the compiled sigmoid reaches the same $T$-depth with about 880$\times$ fewer qubits. Proposition~\ref{prop:smcost} explains where slope multiplexing wins: while few pieces and small slope palettes suffice. Against polynomial nonlinearities on amplitude-encoded vectors, register circuits are the choice when the activation feeds exact arithmetic; a full comparison of the two encodings is open.

\paragraph{Funding.} This research received no specific grant from any funding agency in the public, commercial or not-for-profit sectors.

\paragraph{Competing interests.} The authors declare no competing interests.

\paragraph{Author contributions.} M.\,A.: conceptualisation, methodology, software (\texttt{ftqact}), formal analysis, investigation, data curation, visualisation, writing -- original draft. T.\,I.: investigation, validation, software, data curation, visualisation, writing -- review and editing. M.\,S.\,U.\,M.: supervision, methodology, validation, resources, project administration, writing -- review and editing. M.\,M.\,R.: supervision, formal analysis, validation, writing -- review and editing. All authors reviewed and approved the final manuscript.

\paragraph{Use of AI tools.} In preparing the original manuscript, the authors used AI tools only to check grammar. No AI tool was used to design the activation circuits, write \texttt{ftqact}, or run experiments E1--E34. The authors reviewed all changes and take full responsibility for the content.

\paragraph{Code availability.} Open tools that check every released circuit on all inputs, recompute the headline numbers of this paper and build and verify the networks of Sec.~\ref{sec:cse} gate by gate (the \texttt{ftqnn\_tools} package and its scripts) are available at \url{https://github.com/ahammadmejbah/The-Cost-of-Nonlinearity-in-Fault-Tolerant-Quantum-Neural-Networks} under the MIT licence; they share no code with \texttt{ftqact}. The source code of \texttt{ftqact}, which builds and verifies the circuits and runs the experiments, is available from the corresponding author on reasonable request. The data, trained models, raw results and released circuits, with a snapshot of these tools (v2.0.0), are on Zenodo (\url{https://doi.org/10.5281/zenodo.25251487}; see Data availability).

\paragraph{Data availability.} The benchmark datasets as used, the trained network weights, the raw results of experiments E1--E26, the verified circuits exported as OpenQASM~2 and~3, and the results of the gate-level builds of Sec.~\ref{sec:cse} are openly available on Zenodo at \url{https://doi.org/10.5281/zenodo.25251487}~\cite{ahammad2026data} under the CC BY 4.0 licence; the datasets keep the licences of their original sources. This is version~3 of the record; version~1 (\url{https://doi.org/10.5281/zenodo.24948805}), which accompanies the first arXiv version of this paper, holds the same files without the gate-level builds. The results of E27--E34 are given in full in Tables~\ref{tab:zi}, \ref{tab:cnn}, \ref{tab:attn}, \ref{tab:softmax}, \ref{tab:scale}, \ref{tab:cifar}, \ref{tab:bias} and~\ref{tab:qat}.

%%%%%%%%%% References %%%%%%%%%%
% bibliography embedded from main_quantum.bbl (unsrtnat), so no .bib/.bbl file is needed

\clearpage
\appendix
\section{Circuit gallery}\label{app:gallery}

\begin{figure}[!b]
\centering
\includegraphics[max width=\linewidth,width=\linewidth]{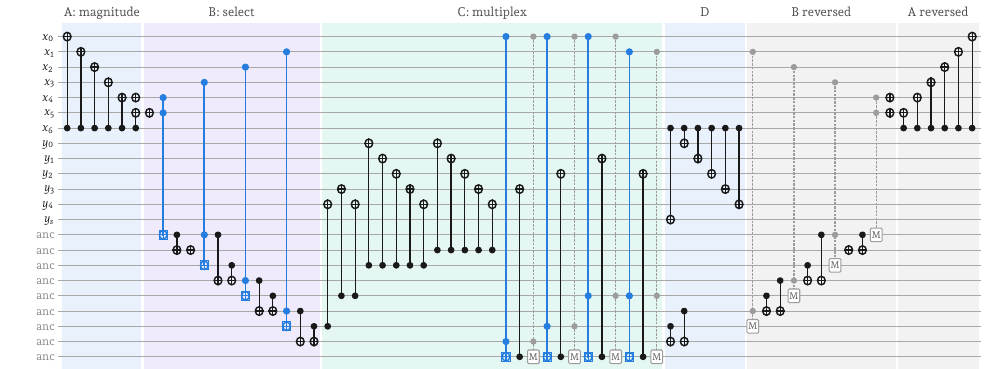}\\[-0.5mm]
{\small (a) DPWL-0 tanh, $n=7$, $f=2$, $P=5$: 8 Toffolis, 22 peak qubits.}\\[4mm]
\includegraphics[max width=\linewidth,width=\linewidth]{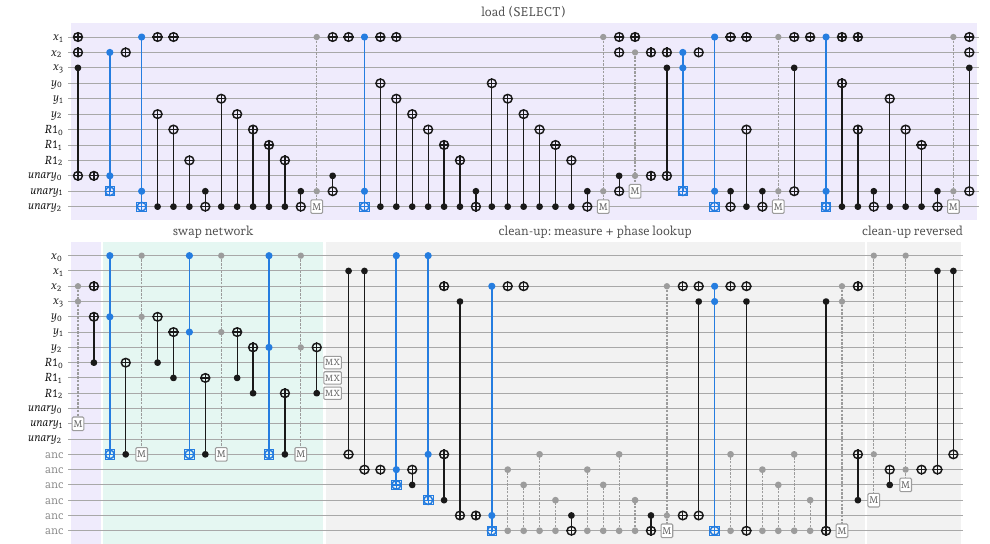}\\[-0.5mm]
{\small (b) SELECT-SWAP table with measurement-based clean-up, $n=4$, $w=3$, $\lambda=2$: 13 Toffolis, 19 peak qubits. Load, swap network, $X$-basis measurement (MX) of the garbage register, and phase lookup with classically controlled fix-ups.}
\caption{Gate-level circuits (I). Rows continue left to right; each row shows only the wires its gates touch, and ``anc'' wires are reused ancillas.}
\label{fig:gallery1}
\end{figure}

\begin{figure}[p]
\centering
\includegraphics[max width=\linewidth,width=\linewidth]{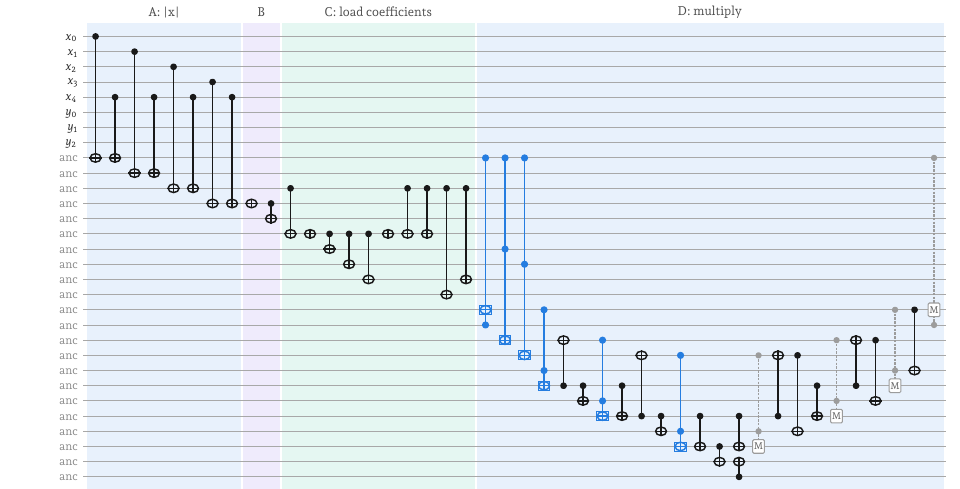}\\[2mm]
\includegraphics[max width=\linewidth,width=\linewidth]{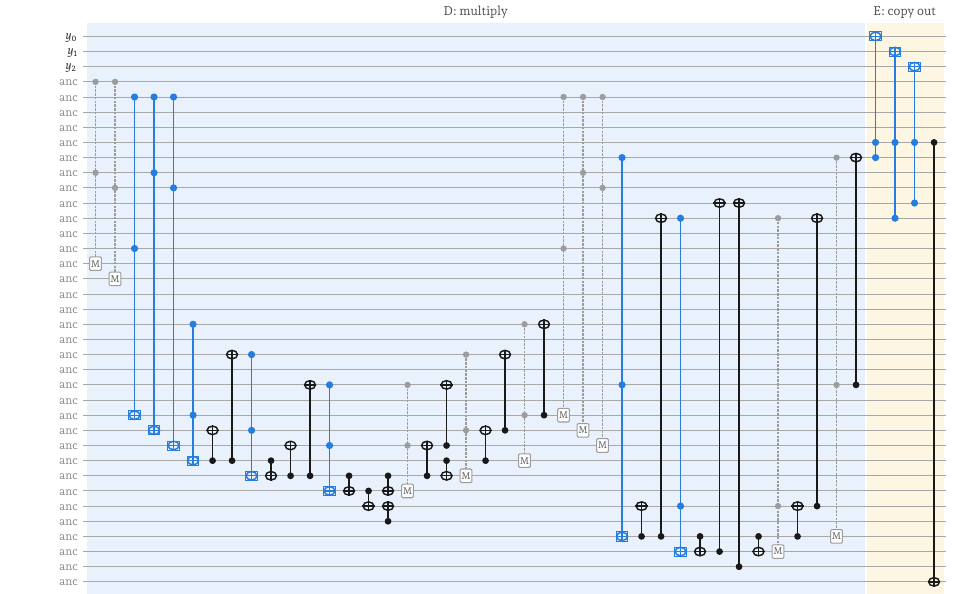}
\caption{Gate-level circuit (II): PWL-QROM sigmoid, $n=5$, 31 Toffolis, 42 peak qubits. A: magnitude; B: saturation flag; C: load the slope and intercept of the piece; D: schoolbook multiplier with temporary ANDs; E: masked copy of the result into $y$. Continued in the next figure. Rows continue left to right; each row shows only the wires its gates touch, and ``anc'' wires are reused ancillas.}
\label{fig:gallery_pwl}
\end{figure}

\begin{figure}[p]
\centering
\includegraphics[max width=\linewidth,width=\linewidth]{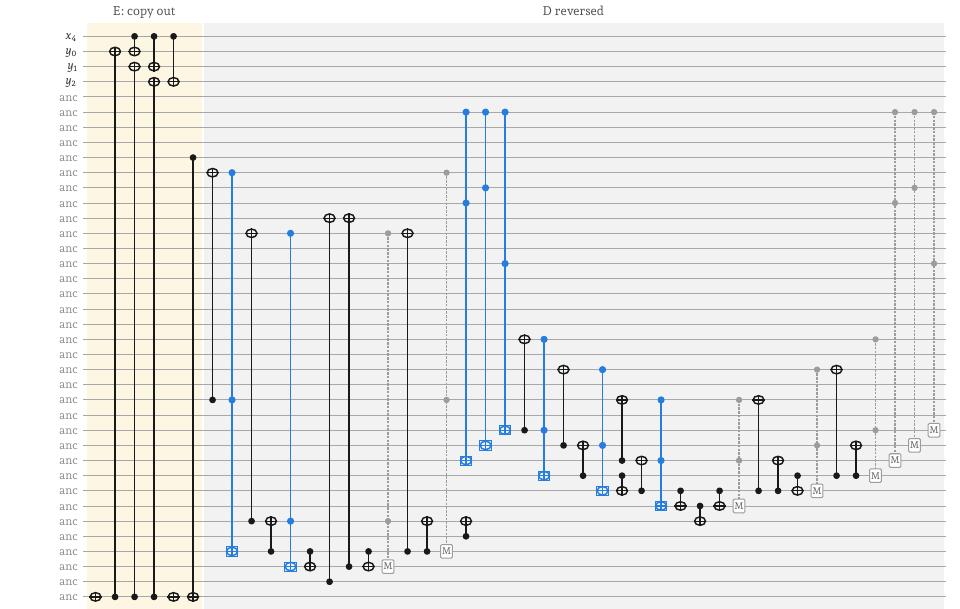}\\[2mm]
\includegraphics[max width=\linewidth,width=\linewidth]{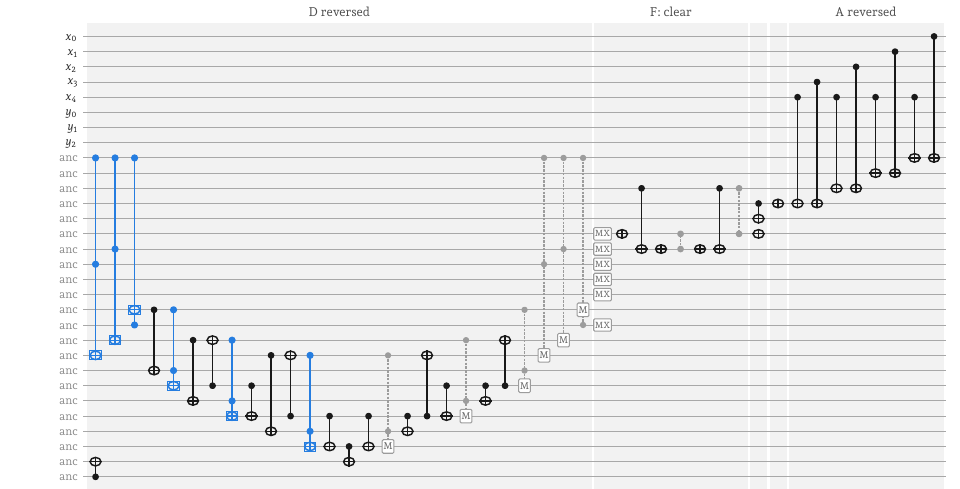}
\caption{Gate-level circuit (II, continued): end of the masked copy (E), the multiplier run in reverse (D reversed), the coefficient registers cleared by $X$-basis measurement with phase fix-ups (F), and the saturation flag and magnitude undone (B, A reversed).}
\label{fig:gallery_pwl2}
\end{figure}

\begin{figure}[p]
\centering
\includegraphics[max width=\linewidth,width=\linewidth]{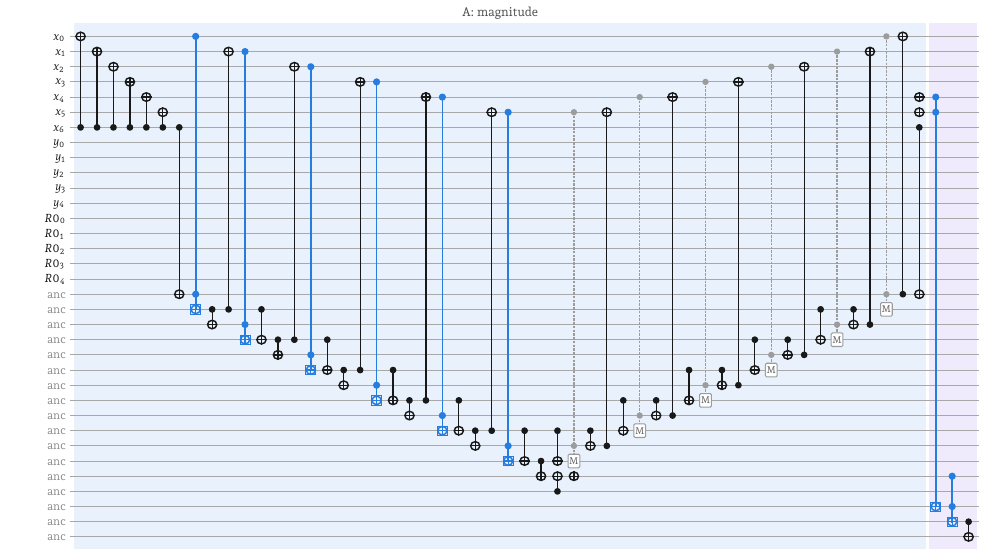}\\[2mm]
\includegraphics[max width=\linewidth,width=\linewidth]{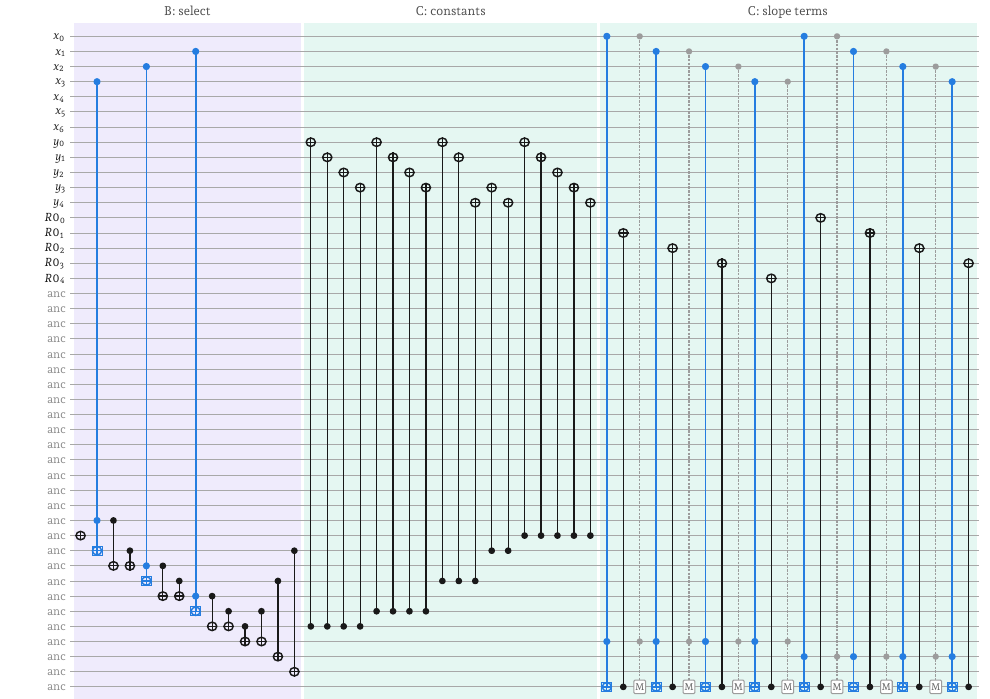}
\caption{Gate-level circuit (III): DPWL-SM sigmoid with exact $\lvert x\rvert$, $n=7$, $f=2$, $P=5$, $K=1$: 32 Toffolis, 47 peak qubits. A: exact magnitude (one adder); B: piece selection; C: constants and the slope-term multiplexer. Continued in the next figure. Rows continue left to right; each row shows only the wires its gates touch, and ``anc'' wires are reused ancillas.}
\label{fig:gallery2}
\end{figure}

\begin{figure}[p]
\centering
\includegraphics[max width=\linewidth,width=\linewidth]{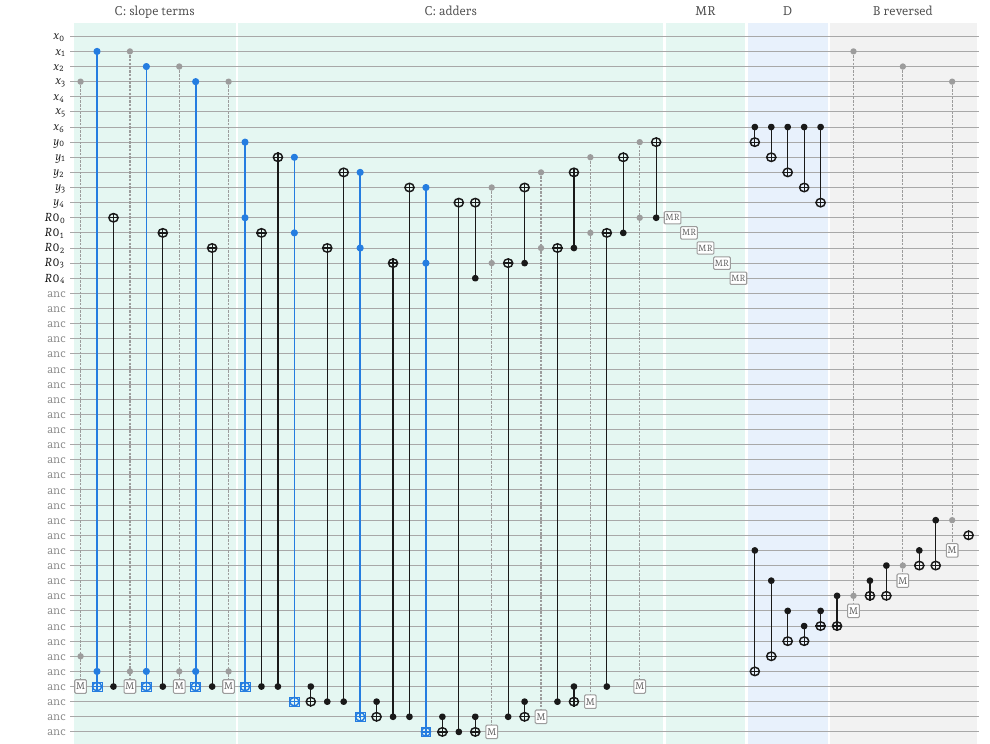}\\[2mm]
\includegraphics[max width=\linewidth,width=\linewidth]{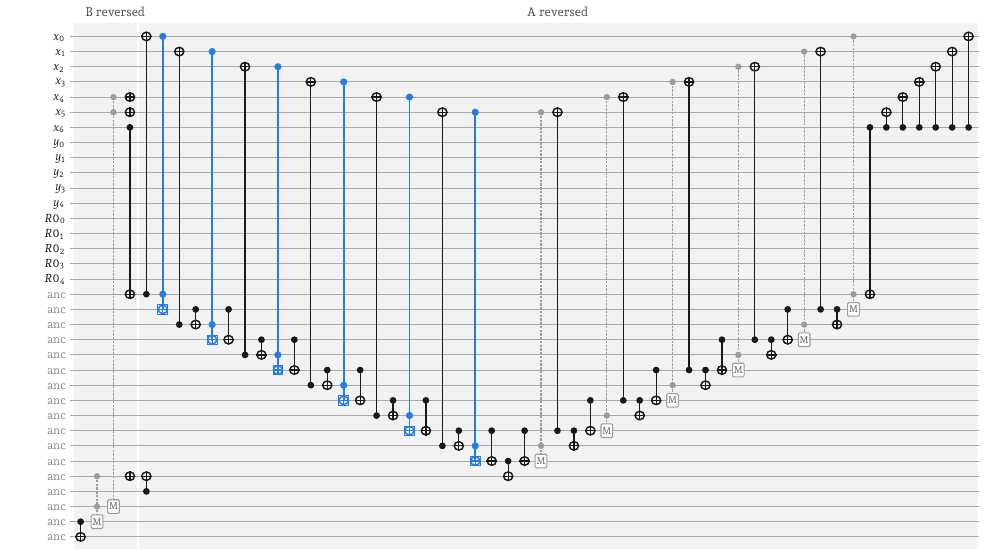}
\caption{Gate-level circuit (III, continued): end of the slope-term multiplexer, the adder, measurement-based reset of the slope-term register (MR), symmetry (D), and reversal of B and A.}
\label{fig:gallery2b}
\end{figure}

\begin{figure}[p]
\centering
\includegraphics[max width=\linewidth,width=\linewidth]{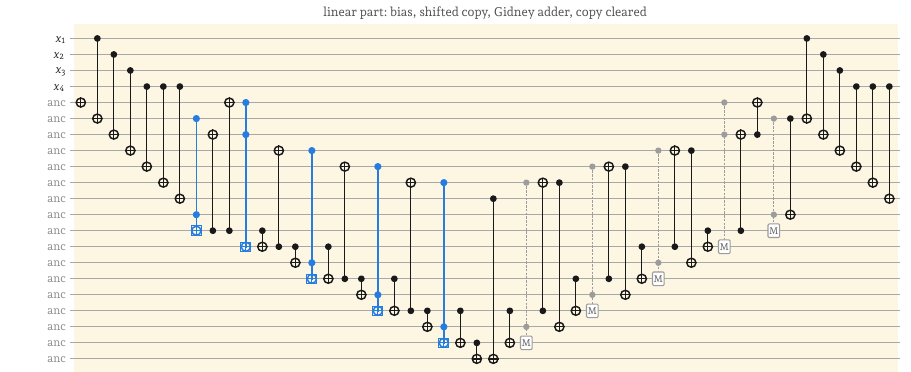}\\[-0.5mm]
{\small (a) linear part: bias, shifted copy of $x$, Gidney adder (5 Toffolis), copy cleared}\\[3mm]
\includegraphics[max width=\linewidth,scale=1.2]{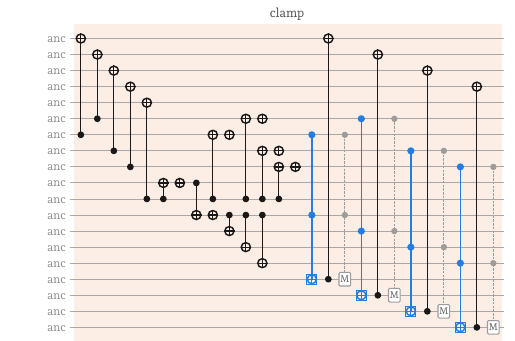}\\[-0.5mm]
{\small (b) clamp to the 5-bit activation input (4 Toffolis)}\\[3mm]
\includegraphics[max width=\linewidth,scale=1.2]{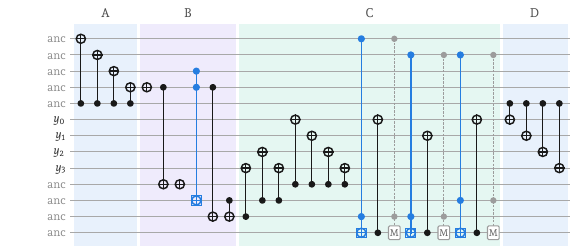}\\[-0.5mm]
{\small (c) DPWL-0 activation, stages A--D (4 Toffolis)}
\caption{Gate-level circuit (IV): a complete coherent neuron, $y=\text{DPWL-0}(\mathrm{clamp}(0.5x+0.5))$ with $n=5$, $f=2$ and a 4-bit output, drawn after verified wire reuse. Each panel shows only the wires its gates touch; ``anc'' wires are reused ancillas. Blue: temporary ANDs ($4T$); grey ``M'': measurement-based uncomputation ($0T$). The circuit has 22 Toffolis (88 $T$), Toffoli depth 15 and 43 peak qubits, and it is verified on all $2^5$ inputs and, symbolically, all measurement outcomes. The Bennett uncomputation is in Fig.~\ref{fig:gallery4}.}
\label{fig:gallery3}
\end{figure}

\begin{figure}[p]
\centering
\includegraphics[max width=\linewidth,width=\linewidth]{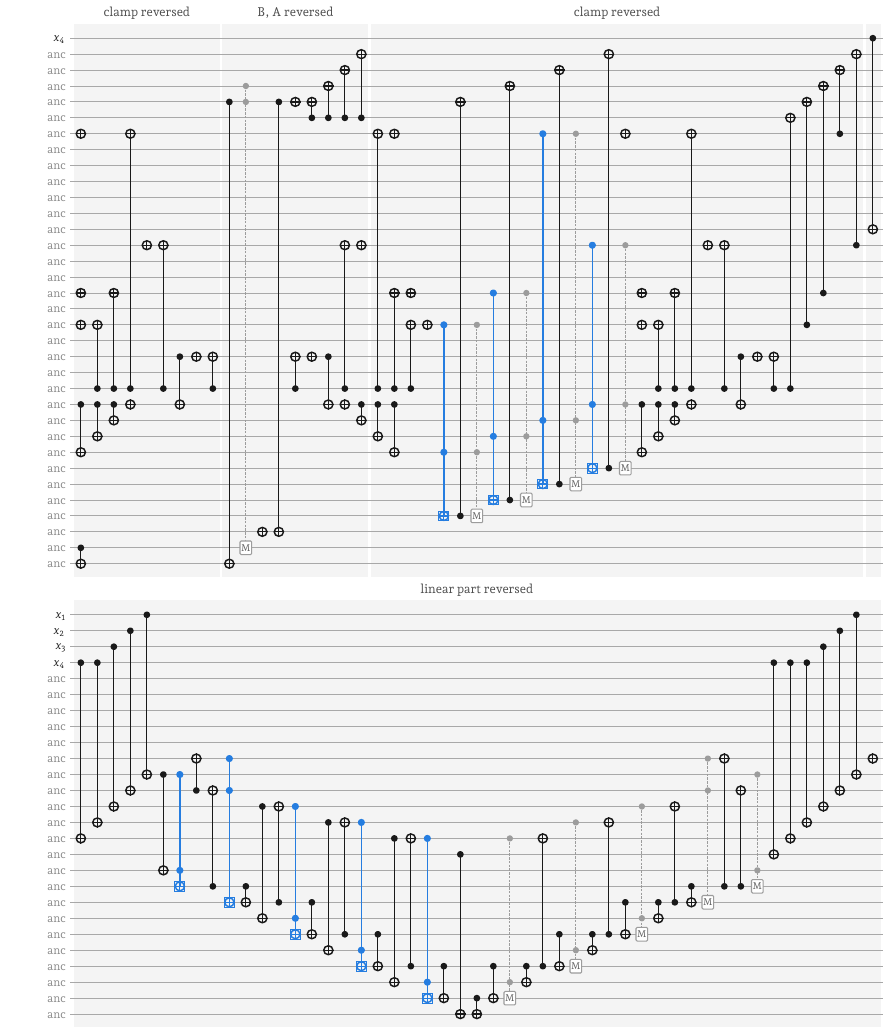}
\caption{Gate-level circuit (IV, continued): Bennett uncomputation of the neuron of Fig.~\ref{fig:gallery3}. The activation ancillas of stages B and A are cleared by measurement, and the clamp and the linear part are run in reverse (9 Toffolis), leaving only $x$ and $y$. Bands follow the gate tags of the built circuit.}
\label{fig:gallery4}
\end{figure}

The circuits in this appendix were generated by \texttt{ftqact}, verified on every basis input and, symbolically, every measurement-outcome sequence, and drawn after verified qubit reuse: the tanh DPWL-0 and the SELECT-SWAP table (Fig.~\ref{fig:gallery1}), PWL-QROM (Figs.~\ref{fig:gallery_pwl}--\ref{fig:gallery_pwl2}), DPWL-SM with exact magnitude (Figs.~\ref{fig:gallery2}--\ref{fig:gallery2b}) and a complete coherent neuron (Figs.~\ref{fig:gallery3}--\ref{fig:gallery4}). Blue targets are temporary ANDs ($4T$). Grey ``M'' boxes are measurement-based uncomputations ($0T$), ``MR'' boxes are measurement-based resets of XOR-of-AND registers, ``MX'' boxes are $X$-basis measurements, and grey $CZ$/$Z$ gates are classically controlled fix-ups.

\FloatBarrier
\clearpage

\FloatBarrier
\clearpage
\section{Supplementary results}\label{app:supp}

\subsection{Slope multiplexing in the 16-bit sweep}
Table~\ref{tab:smcheck} splits every DPWL-SM design of the sweep (Fig.~\ref{fig:sweep}) into the stages of Proposition~\ref{prop:smcost} and sets it against the PWL-QROM design at the same target. The multiplexer meets its bound and the adders cost exactly $K(P-1)$ in all 18 designs.

\begin{table}[h]
\centering
\caption{DPWL-SM designs of the 16-bit sweep by stage (Toffolis; E26). $\lvert G\rvert$: palette sizes; bound: $\sum_k\lvert G_k\rvert\min(P,J)$. Last columns: PWL-QROM total and its multiplier $4w_ku_b$ at the same target, and the family that wins.}
\label{tab:smcheck}
\scriptsize
\begin{tabular}{llrrrrrrrrl}
\toprule
& $\varepsilon$ & total & $T_B$ & $T_{\text{mux}}$ & bound & adders & $\lvert G\rvert$ & PWL-QROM & mult. & winner\\
\midrule
sigmoid & $5\times10^{-2}$ & 31 & 10 & 14 & 14 & 7 & 2 & 48 & 16 & DPWL-0\\
sigmoid & $2\times10^{-2}$ & 34 & 10 & 16 & 16 & 8 & 2 & 58 & 16 & DPWL-0\\
sigmoid & $1\times10^{-2}$ & 47 & 20 & 18 & 18 & 9 & 2 & 80 & 32 & DPWL-SM\\
sigmoid & $5\times10^{-3}$ & 70 & 40 & 20 & 20 & 10 & 2 & 130 & 80 & DPWL-SM\\
sigmoid & $2.5\times10^{-3}$ & 113 & 80 & 22 & 22 & 11 & 2 & 165 & 64 & DPWL-SM\\
sigmoid & $1\times10^{-3}$ & 212 & 95 & 93 & 104 & 24 & 4,4 & 206 & 100 & PWL-QROM\\
sigmoid & $5\times10^{-4}$ & 308 & 191 & 93 & 104 & 24 & 4,4 & 251 & 144 & PWL-QROM\\
sigmoid & $2.5\times10^{-4}$ & 514 & 161 & 293 & 351 & 30 & 10,17 & 307 & 144 & PWL-QROM\\
sigmoid & $1.25\times10^{-4}$ & 1014 & 768 & 190 & 224 & 26 & 8,8 & 420 & 168 & PWL-QROM\\
tanh & $5\times10^{-2}$ & 30 & 12 & 11 & 14 & 7 & 2 & 59 & 16 & DPWL-0\\
tanh & $2\times10^{-2}$ & 48 & 24 & 15 & 18 & 9 & 2 & 78 & 32 & DPWL-SM\\
tanh & $1\times10^{-2}$ & 78 & 48 & 19 & 22 & 11 & 2 & 128 & 80 & DPWL-SM\\
tanh & $5\times10^{-3}$ & 120 & 27 & 71 & 84 & 22 & 4,3 & 159 & 60 & DPWL-SM\\
tanh & $2.5\times10^{-3}$ & 216 & 111 & 83 & 96 & 22 & 4,4 & 191 & 120 & PWL-QROM\\
tanh & $1\times10^{-3}$ & 348 & 223 & 99 & 112 & 26 & 4,4 & 252 & 144 & PWL-QROM\\
tanh & $5\times10^{-4}$ & 577 & 193 & 326 & 390 & 28 & 12,18 & 291 & 144 & PWL-QROM\\
tanh & $2.5\times10^{-4}$ & 747 & 385 & 304 & 351 & 28 & 11,16 & 382 & 120 & PWL-QROM\\
tanh & $1.25\times10^{-4}$ & 1147 & 769 & 318 & 351 & 30 & 11,16 & 422 & 160 & PWL-QROM\\
\bottomrule
\end{tabular}
\end{table}

\subsection{Scaling at matched error}
\begin{figure}[t]
\centering
\includegraphics[max width=\linewidth,width=\linewidth]{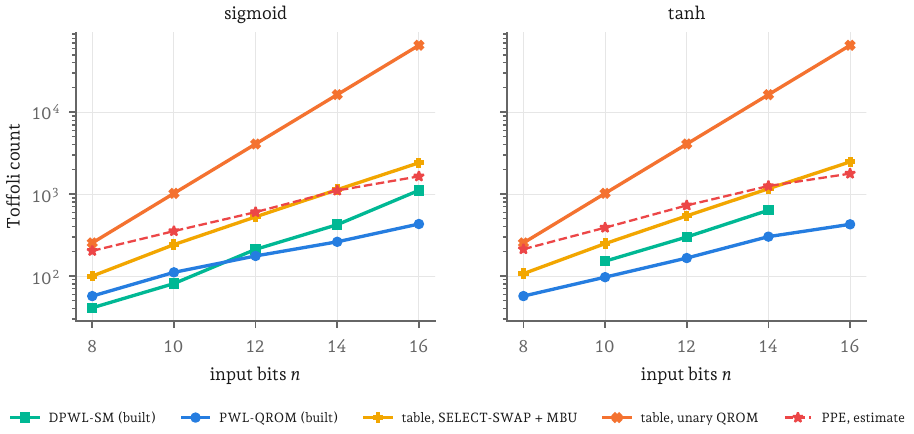}
\caption{Scaling at matched error: for each $n$ ($f=n-6$, $P=n-2$) the target is $1.25\times$ the error of the correctly rounded table. All families grow exponentially; PWL-QROM grows slowest. DPWL-SM points are missing where no DPWL-SM design in the search grid meets the target.}
\label{fig:matched}
\end{figure}

When the target error tracks the correctly rounded table ($\approx1.25\times2^{-(P+1)}$, Fig.~\ref{fig:matched}), \emph{every} method grows exponentially in the precision, as Corollary~\ref{cor:scaling} predicts. From $n=8$ to $n=16$:

\begin{center}
\small
\begin{tabular}{lrrr}
\toprule
Method & $n=8$ & $n=16$ & growth\\
\midrule
unary table & 254 & 65\,534 & $258\times$\\
SELECT-SWAP table & 100 & 2\,412 & $24\times$\\
DPWL-SM & 41 & 1\,112 & $27\times$\\
PPE estimate & 203 & 1\,648 & $8\times$\\
PWL-QROM & 57 & 432 & $7.6\times$\\
\bottomrule
\end{tabular}
\end{center}

The table is for sigmoid. There DPWL-SM is cheapest at $n=8$ and $n=10$ (41 and 81 Toffolis); at $n\ge12$, and for tanh at every $n$, PWL-QROM is cheapest, 1.2--2.6$\times$ below DPWL-SM. DPWL-SM is searched with the same palette-capped slope sets as in Fig.~\ref{fig:sweep}; the caps lower it at $n=8$ and $n=10$ and change nothing at higher precision. The intuition that DPWL grows linearly while tables grow exponentially holds only at a \emph{fixed} error. At fixed error, however, every method may ignore surplus input bits, so the cost is set by $\varepsilon$, not by $n$. Fig.~\ref{fig:sweep} is the relevant comparison.

\subsection{Gated recurrent network}

Sigmoid and tanh remain necessary where a gate or a probability is part of the model. We trained a GRU~\cite{cho2014learning} with 32 hidden units on sequential MNIST (28 rows of 28 pixels~\cite{le2015simple}), three seeds, test accuracy 97.5\% in floating point. In fixed-point inference with bit-exact gate activations and exact gate products:
\begin{itemize}
\item every DPWL design and PWL-QROM stays within 0.12 pp of floating point, with $\ge99.25\%$ prediction agreement;
\item swapping in HardSigmoid/HardTanh gates loses 3.2, 2.6 and 8.4 pp (agreement down to 90.3\%);
\item a GRU trained natively with hard gates reaches the same float accuracy (97.4--97.8\%) and keeps it in fixed point ($-0.11$ to $-0.01$ pp).
\end{itemize}
This is one task with three seeds, so the losses above show that swapped hard gates \emph{can} fail in a recurrent model; they are not an estimate of the typical loss.
A rough \emph{estimate} of the cost per GRU step is: unary tables 76\% of all Toffolis, SELECT-SWAP tables 21\%, DPWL-0 1.3\% and DPWL-SM ($K{=}2,t{=}2$) 4.5\%. It assumes a fixed 22-bit accumulator, CSD shift-and-add for the gate pre-activations and schoolbook multipliers for the two gate products, all with Bennett uncomputation; the GRU was not built as a circuit. Its fixed-point linear parts also use exact accumulation with a single truncation, not the digit-by-digit truncation of the built networks. Only the activations are bit-exact circuit models. Calibration of the class probability $\sigma(z_1-z_0)$~\cite{guo2017calibration} on the nine binary datasets is in Appendix~\ref{app:calib}.

\subsection{Applications and calibration}\label{app:calib}

\paragraph{Grover search with a network oracle.} We compiled the 2-2-1 network above, with two 4-bit inputs and a DPWL-0 hidden layer, into a phase oracle. The oracle computes the score, applies $Z$ when the score is at least the threshold (a sign bit, no extra Toffolis), and uncomputes the network. It marks 22 of the 256 inputs, costs 256 Toffolis, and was verified with the branch-sign simulator on all inputs: the sign of every branch equals the marking.

\begin{figure}[t]
\centering
\includegraphics[max width=\linewidth,width=0.5\linewidth]{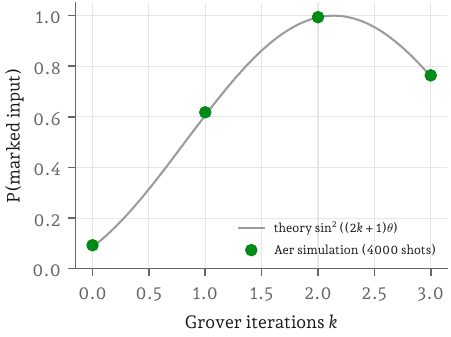}
\caption{Grover search whose oracle is a coherent neural network with DPWL-0 activations (22 marked inputs of 256), simulated in Qiskit Aer at 4\,000 shots, compared with theory.}
\label{fig:grover}
\end{figure}

Grover's algorithm with this oracle and an AND-tree reflection was run in Qiskit Aer at 4\,000 shots per iteration count (Fig.~\ref{fig:grover}). The measured probability of a marked input is $0.093, 0.618, 0.994, 0.764$ for $k=0,1,2,3$, against $0.086, 0.606, 0.993, 0.760$ from $\sin^2((2k+1)\theta)$ with $\sin^2\theta=22/256$. The compiled network thus behaves as an exact oracle inside a quantum algorithm, with interference across all 256 inputs. To sample many shots from one simulation, this run replaces each measurement-based uncomputation by its unitary equivalent (a Toffoli). The measurement-based version of the same network passes the erasure test of Sec.~\ref{sec:verify} with fidelity 1.

\paragraph{Amplitude estimation.} Estimating a bounded mean, such as an expected accuracy over a data distribution available as a quantum state, to error $\varepsilon$ takes about $\pi/(2\varepsilon)$ oracle calls, against $1/\varepsilon^2$ classical samples~\cite{brassard2002amplitude,montanaro2015quantum}. Each call evaluates and uncomputes the network. For the MNIST network at $\varepsilon=10^{-3}$ this is 1\,571 calls and $5.3\times10^{10}$ Toffolis with DPWL-0, against $6.3\times10^{10}$ with unary tables. The activation choice therefore changes the total by the same factor as one inference (Table~\ref{tab:mnist}), and the linear layers dominate. This count leaves out three things that a real application must add:
\begin{itemize}
\item preparing the data distribution as a quantum state (for MNIST, 10\,976 input qubits);
\item the controlled versions of the oracle that amplitude estimation needs;
\item the very different cost of one quantum call (minutes) and one classical sample (microseconds).
\end{itemize}
The query counts show the asymptotic advantage, not a practical one.

\paragraph{Calibration.} For the nine binary datasets we computed the class probability $\sigma(z_1-z_0)$ with each sigmoid circuit, from the fixed-point logits of the fold-0 networks. Relative to floating point, the median expected calibration error (15 bins) changes by $-0.0004$ to $+0.0007$ for the DPWL designs and PWL-QROM, and by $+0.0007$ for the correctly rounded table. HardSigmoid increases it by $0.026$ (median ECE 0.134 vs.\ 0.081) and the Brier score by 0.015. DPWL therefore preserves calibrated probabilities where a hard sigmoid does not. Two caveats apply:
\begin{itemize}
\item The analysis uses one fold (20\% of each dataset, as few as 42 test samples), so ECE values are noisy.
\item Individual probabilities can still differ. The largest change, 0.83 on spambase, occurs for every circuit including the correctly rounded table, and is caused by input saturation (Sec.~\ref{sec:nnacc}), not by the activation.
\end{itemize}

\subsection{Cross-check against Qualtran}
\begin{table}[h]
\centering
\caption{Toffolis (temporary ANDs) of our built circuits against Qualtran bloqs of the same function (E23). For SELECT-SWAP, Qualtran's bloq makes two passes (load, swap, copy out, unswap, unload); ours makes one and clears garbage by measurement.}
\label{tab:qualtran}
\small
\begin{adjustbox}{max width=\linewidth}\begin{tabular}{lll}
\toprule
Primitive & ours & Qualtran\\
\midrule
In-place adder, $n=4,8,12,16$ & 3, 7, 11, 15 & 3, 7, 11, 15\\
Unary table, $n=4,6,8,10$ & 14, 62, 254, 1\,022 & 14, 62, 254, 1\,022\\
SELECT-SWAP load, $n=14$, $\lambda=8,16,32$ & 2\,046, 1\,022, 510 & 4\,092, 2\,044, 1\,020\\
SELECT-SWAP swaps, $n=14$, $w=12$, $\lambda=8,16,32$ & 84, 180, 372 & $2\times$ (in $T$: 1\,344, 2\,880, 5\,952)\\
\bottomrule
\end{tabular}\end{adjustbox}
\end{table}

\subsection{Runtime sensitivity}
\begin{table}[H]
\centering
\caption{Surface-code runtime of the MNIST network with DPWL-0 ($1.69\times10^7$ Toffolis, $1.76\times10^4$ logical qubits; E25). ``Sequential'': every Toffoli in turn, one per $d$ cycles; ``parallel'': neurons of a layer in parallel (Toffoli depth $7.8\times10^4$).}
\label{tab:runtime}
\small
\begin{tabular}{rrrrrr}
\toprule
$p$ & $d$ & factories & sequential & parallel & physical qubits\\
\midrule
$10^{-3}$ & 27 & 1 & 2516\,s & 2516\,s & $5.12\times10^7$\\
$10^{-3}$ & 27 & 6 & 458\,s & 419\,s & $5.15\times10^7$\\
$10^{-3}$ & 27 & 24 & 458\,s & 105\,s & $5.25\times10^7$\\
$10^{-3}$ & 27 & 96 & 458\,s & 26\,s & $5.62\times10^7$\\
$10^{-4}$ & 13 & 1 & 1212\,s & 1212\,s & $1.19\times10^7$\\
$10^{-4}$ & 13 & 6 & 220\,s & 202\,s & $1.19\times10^7$\\
$10^{-4}$ & 13 & 24 & 220\,s & 50\,s & $1.22\times10^7$\\
$10^{-4}$ & 13 & 96 & 220\,s & 13\,s & $1.30\times10^7$\\
\bottomrule
\end{tabular}
\end{table}

\FloatBarrier
\clearpage
\section{Accuracy study: further results}\label{app:acc}

This appendix gives the per-dataset results of Sec.~\ref{sec:nnacc}, the robustness checks of its equivalence tests, the precision ablation, the effect of the input format, the shift-bias correction on the MNIST networks and quantisation-aware fine-tuning.

\subsection{Per-dataset results and robustness}\label{app:accdetail}

\begin{table}[t]
\centering
\caption{The 20 benchmark datasets and per-dataset results for sigmoid networks (5-fold cross-validation, pooled over all $N$ samples). SD is the fold-to-fold standard deviation of the floating-point accuracy. $\Delta$ is the fixed-point circuit accuracy minus the floating-point accuracy (pp). ``Hard'' is HardSigmoid swapped into the sigmoid network; ``Hard trained'' is a network trained with HardSigmoid. Agreement is the share of test predictions of the DPWL-0 network that equal those of the floating-point network.}
\label{tab:bench}
\scriptsize
\setlength{\tabcolsep}{2.4pt}
\begin{tabular}{lrrr rr rrrrr r r}
\toprule
& & & & float & SD & \multicolumn{5}{c}{$\Delta$ accuracy (pp), sigmoid network} & Hard & DPWL-0\\
\cmidrule(lr){7-11}
Dataset & $N$ & $d$ & $C$ & acc.\,\% & (pp) & Hard & DPWL-0 & SM(2,2) & PWL-QROM & LUT & trained & agree\,\%\\
\midrule
iris & 150 & 4 & 3 & 92.67 & 9.25 & $-1.33$ & $-0.67$ & $-0.67$ & $-0.67$ & $-0.67$ & $+0.00$ & 99.33\\
wine & 178 & 13 & 3 & 97.19 & 3.40 & $-1.12$ & $+0.00$ & $+0.00$ & $+0.00$ & $+0.00$ & $+0.00$ & 100.00\\
breast\_cancer & 569 & 30 & 2 & 97.54 & 2.43 & $+0.18$ & $+0.18$ & $+0.00$ & $+0.00$ & $+0.00$ & $+0.00$ & 99.82\\
sonar & 208 & 60 & 2 & 80.77 & 6.89 & $-0.48$ & $-0.48$ & $+0.00$ & $+0.00$ & $+0.00$ & $+0.48$ & 99.52\\
ionosphere & 351 & 34 & 2 & 86.89 & 2.29 & $+0.28$ & $+0.00$ & $+0.00$ & $+0.00$ & $+0.00$ & $+0.00$ & 100.00\\
heart\_cleveland & 303 & 13 & 2 & 81.52 & 3.75 & $-0.33$ & $+0.00$ & $+0.00$ & $+0.00$ & $+0.00$ & $+0.00$ & 100.00\\
credit\_aus & 690 & 15 & 2 & 86.38 & 3.26 & $-0.43$ & $-0.14$ & $-0.29$ & $-0.29$ & $-0.29$ & $+0.00$ & 99.86\\
credit\_ger & 1000 & 20 & 2 & 75.00 & 1.27 & $-1.00$ & $-0.50$ & $+0.00$ & $+0.00$ & $-0.20$ & $+0.30$ & 98.70\\
vehicle & 846 & 18 & 4 & 84.63 & 2.01 & $-0.59$ & $+0.12$ & $+0.00$ & $+0.00$ & $+0.00$ & $+0.24$ & 98.94\\
yeast & 1479 & 8 & 9 & 58.22 & 4.15 & $-0.47$ & $+0.41$ & $+0.20$ & $+0.20$ & $+0.27$ & $-0.20$ & 97.84\\
segmentation & 2310 & 19 & 7 & 96.41 & 1.09 & $-0.26$ & $-0.04$ & $+0.00$ & $+0.00$ & $+0.00$ & $-0.30$ & 99.83\\
satimage & 6435 & 36 & 6 & 90.02 & 0.55 & $-0.54$ & $+0.05$ & $-0.05$ & $+0.00$ & $+0.03$ & $+0.08$ & 99.32\\
waveform\_40 & 5000 & 40 & 3 & 86.00 & 1.31 & $-0.40$ & $+0.00$ & $+0.16$ & $+0.10$ & $+0.10$ & $+0.08$ & 99.52\\
optdigits & 5620 & 64 & 10 & 97.97 & 0.30 & $+0.02$ & $+0.02$ & $+0.02$ & $+0.02$ & $+0.02$ & $+0.00$ & 99.88\\
pendigits & 10992 & 16 & 10 & 99.27 & 0.12 & $-0.02$ & $-0.01$ & $+0.00$ & $+0.01$ & $+0.01$ & $+0.01$ & 99.95\\
spambase & 4601 & 57 & 2 & 94.26 & 0.54 & $-1.43$ & $+0.02$ & $+0.11$ & $+0.11$ & $+0.13$ & $-0.02$ & 99.76\\
phoneme & 5404 & 5 & 2 & 85.83 & 0.82 & $-1.05$ & $+0.13$ & $+0.19$ & $+0.13$ & $+0.15$ & $+0.19$ & 98.28\\
magic & 19020 & 10 & 2 & 87.17 & 0.47 & $-0.17$ & $-0.21$ & $-0.08$ & $-0.09$ & $-0.07$ & $+0.02$ & 99.02\\
letter & 20000 & 16 & 26 & 91.51 & 0.43 & $-0.39$ & $-0.11$ & $-0.06$ & $-0.02$ & $-0.01$ & $+0.03$ & 98.90\\
mnist & 70000 & 784 & 10 & 95.52 & 0.17 & $-0.07$ & $+0.02$ & $+0.01$ & $+0.02$ & $+0.02$ & $+0.05$ & 99.61\\
\bottomrule
\end{tabular}
\end{table}

\paragraph{Robustness of the tests.} The per-dataset differences are heavy-tailed (heart, sonar), so we repeated the equivalence tests with two one-sided Wilcoxon signed-rank tests, which make no normality assumption. Every DPWL and PWL-QROM circuit remains equivalent at $\pm0.25$ pp (Holm-corrected $p\le8.0\times10^{-3}$), and so do the natively trained hard activations ($p\le5.0\times10^{-3}$). Bootstrap 90\% intervals of the mean $\Delta$ lie within $[-0.15,+0.06]$ pp for every DPWL and PWL-QROM circuit. For HardSigmoid and HardTanh swapped into smooth networks they lie within $[-0.66,-0.26]$ pp, entirely below zero. With 20 datasets the rank-based test reaches its smallest attainable $p$-value whenever (almost) all differences fall inside the margin, so its $p$-values are identical across most designs: it confirms equivalence but does not rank designs; the bootstrap intervals and Table~\ref{tab:stats} do.

\paragraph{Effect of the activation alone.} $\Delta$ also contains the effect of 8-bit weights, so we compare each circuit with the correctly rounded table under identical weights. The DPWL designs differ from the table by $-0.05$ to $+0.02$ pp on average, and they are equivalent to it at the $\pm0.25$ pp margin ($p\le1.3\times10^{-4}$, uncorrected). At least 97.9\% of their predictions coincide with the table's on every dataset (DPWL-SM: 99.4\%). Hard drop-in activations differ by $-0.46$ (sigmoid) and $-0.42$ pp (tanh).

\subsection{Precision and input format}\label{app:format}

At $n=12$ every circuit is equivalent (Fig.~\ref{fig:ablation}, Appendix~\ref{app:details}): $p_{\text{TOST}}\le5.5\times10^{-3}$, with DPWL-0 at only 27 Toffolis. At $n=10$ none is, the correctly rounded table included, so the 10-bit \emph{format} is the limit, not the approximation. The $[-32,32)$ range clips on average 0.05\% of hidden pre-activations (at most 0.80\%), all of them deep in saturation. It also clips some \emph{network inputs}. After standardisation, a few features exceed $\lvert z\rvert=32$:
\begin{itemize}
\item MNIST (pixels with near-zero training variance reach $\lvert z\rvert\approx9\times10^3$): 2.15\% of images have at least one saturated pixel;
\item spambase and optdigits: 0.46\% and 0.25\% of samples.
\end{itemize}
Saturation is part of the fixed-point model, so it is included in every $\Delta$; the correctly rounded table sees it too. Its own effect is negligible: evaluating the floating-point networks with the inputs clipped to $[-32,32)$ changes 17 of 14\,000 MNIST predictions, 1 of 921 spambase and none of optdigits, and raises accuracy slightly (by 0.08, 0.11 and 0 pp; E20b). It can still move an individual output: one spambase probability changes by 0.83 (Appendix~\ref{app:supp}). A tanh-specific format, $[-8,8)$ with $f=n-4$, gives a DPWL-SM ($K{=}2,t{=}2$) of 123 Toffolis at $4.4\times10^{-3}$ (116 at $4.9\times10^{-3}$ in the default format). It is equivalent as well (Table~\ref{tab:stats}), so the shared format costs nothing measurable.

\subsection{The shift-bias correction on the MNIST networks}\label{app:bias}

Sec.~\ref{sec:scale} introduced a correction of the systematic bias of the CSD right shifts, needed at CIFAR scale. To check that the correction is safe to use everywhere, we retrained the MNIST networks of Secs.~\ref{sec:e2e}--\ref{sec:attn} with their original seeds and settings and evaluated each one with and without it (E33). Without the correction, the retrained models reproduce the published accuracies exactly. Table~\ref{tab:bias} gives the results.

\begin{table}[t]
\centering
\caption{The shift-bias correction on the MNIST networks (E33; three seeds each, retrained as in E15, E27 and E29; mean $\pm$ s.d. of the exact integer reference). $\Delta$ is the change from the correction, per seed, for DPWL-0.}
\label{tab:bias}
\scriptsize
\setlength{\tabcolsep}{3pt}
\begin{adjustbox}{max width=\linewidth}\begin{tabular}{lrrrr}
\toprule
 & MLP & CNN-S & CNN-M & attention\\
\midrule
floating point & $96.29\pm0.13$ & $97.81\pm0.04$ & $98.20\pm0.03$ & $91.91\pm0.80$\\
table, no correction & $96.33\pm0.14$ & $97.82\pm0.05$ & $98.21\pm0.03$ & $91.55\pm1.06$\\
table, corrected & $96.33\pm0.13$ & $97.83\pm0.03$ & $98.21\pm0.03$ & $91.67\pm0.90$\\
DPWL-0, no correction & $96.34\pm0.14$ & $97.83\pm0.05$ & $98.23\pm0.02$ & $91.58\pm1.04$\\
DPWL-0, corrected & $96.33\pm0.11$ & $97.83\pm0.04$ & $98.22\pm0.04$ & $91.69\pm0.91$\\
$\Delta$ DPWL-0 (points) & $-0.04$, $+0.01$, $+0.01$ & $-0.02$, $0.00$, $+0.02$ & $+0.01$, $-0.03$, $-0.01$ & $+0.16$, $+0.24$, $-0.07$\\
\bottomrule
\end{tabular}\end{adjustbox}
\end{table}

In the MLP and the two CNNs the correction changes no design by more than 0.07 points, in either direction: these networks are already within 0.05 points of floating point without it, so there is nothing to recover. In the attention model the correction gains 0.11 points on average for DPWL-0 and 0.12 for the table, closing about a third of the gap to floating point; on one of the three seeds it costs 0.07 points (0.13 for the table). DPWL-SM and PWL-QROM behave the same way. The correction therefore costs nothing where the bias is negligible and helps where fan-in is large, so we recommend applying it always.

\subsection{Quantisation-aware fine-tuning}\label{sec:qat}

All models above are trained in floating point and quantised afterwards (post-training quantisation, PTQ). To test whether this costs accuracy, we fine-tuned the MNIST MLP and the attention model through the fixed-point model itself (E31). In the forward pass, inputs, weights and pre-activations are rounded exactly as in the circuits, and every activation is the integer reference of the verified DPWL-0 circuit. The backward pass uses a straight-through estimator with the sigmoid's gradient, and fine-tuning runs 2\,000 Adam steps from the trained float model. Because this also trains the models for longer, a control fine-tunes the same models for the same 2\,000 steps in floating point and then quantises them (E31b). All accuracies are those of the exact integer reference, which the circuits reproduce bit for bit.

\begin{table}[t]
\centering
\caption{Quantisation-aware fine-tuning (QAT) with DPWL-0 in the loop against post-training quantisation (PTQ), MNIST, three seeds (mean $\pm$ s.d.; E31, E31b). The control adds the same 2\,000 fine-tuning steps in floating point before PTQ.}
\label{tab:qat}
\scriptsize
\setlength{\tabcolsep}{4pt}
\begin{adjustbox}{max width=\linewidth}
\begin{tabular}{lrr}
\toprule
 & MLP 784-128-64-10 & attention (E29)\\
\midrule
floating point & $96.29\pm0.13$ & $91.91\pm0.80$\\
PTQ, correctly rounded table & $96.33\pm0.14$ & $91.55\pm1.06$\\
PTQ, DPWL-0 & $96.34\pm0.14$ & $91.58\pm1.04$\\
\midrule
QAT, DPWL-0 & $96.79\pm0.13$ & $91.73\pm1.04$\\
control: $+$2\,000 float steps, then PTQ DPWL-0 & $96.77\pm0.08$ & $91.69\pm0.94$\\
QAT $-$ control, per seed & $+0.02$, $+0.06$, $-0.03$ & $-0.07$, $+0.08$, $+0.13$\\
\bottomrule
\end{tabular}
\end{adjustbox}
\end{table}

Table~\ref{tab:qat} gives the results. QAT raises the exact DPWL-0 accuracy by 0.45 points for the MLP and 0.15 points for attention, but the control gains as much. Per seed, QAT and the control differ by $-0.03$ to $+0.06$ points (MLP) and $-0.07$ to $+0.13$ points (attention), well inside the spread across seeds. Training through the fixed-point model therefore adds nothing measurable, and post-training quantisation with DPWL-0 is not the limiting step. The gap of about 0.4 points that remains in attention between floating point and every fixed-point model, the correctly rounded table included, comes from the 8-bit weights and saturated scores, not from the activation.

\section{Cost breakdown and training details}\label{app:details}

\begin{figure}[h]
\centering
\includegraphics[max width=\linewidth,width=0.55\linewidth]{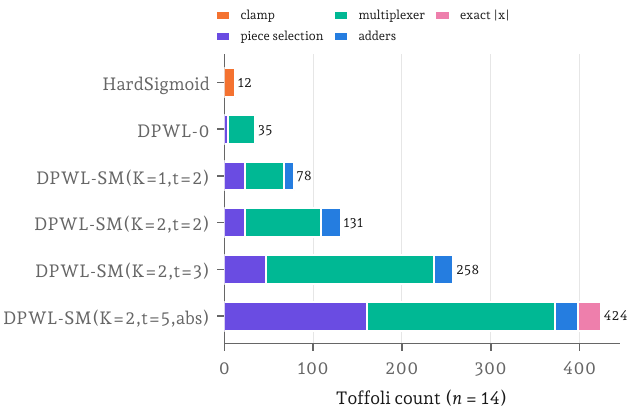}
\caption{DPWL Toffolis by stage ($n=14$, depth-optimised). Adders contribute $K(P-1)$; exact $\lvert x\rvert$ adds $2(n-1)$.}
\label{fig:breakdown}
\end{figure}

\begin{figure}[h]
\centering
\includegraphics[max width=\linewidth,width=0.55\linewidth]{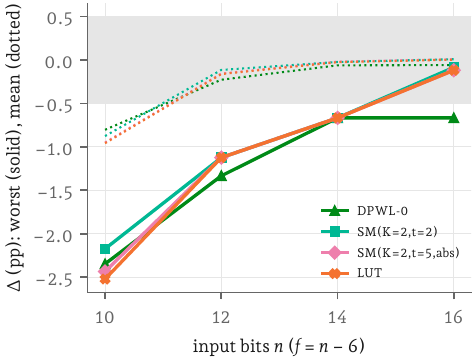}
\caption{Precision ablation (sigmoid, 20 datasets): worst-case (solid) and mean (dotted) $\Delta$.}
\label{fig:ablation}
\end{figure}

Fig.~\ref{fig:breakdown} splits the DPWL costs by stage, Fig.~\ref{fig:ablation} gives the precision ablation, and Table~\ref{tab:hyper} lists the training and evaluation settings.

\begin{table}[!htbp]
\centering
\caption{Training and evaluation settings (E12, E14).}
\label{tab:hyper}
\small
\begin{adjustbox}{max width=\linewidth}\begin{tabular}{ll}
\toprule
Splits & stratified 5-fold CV (seed 0); inner validation 15\% of the training folds\\
Pre-processing & fold-internal median imputation; standardisation fitted on training folds\\
Model & MLP, two hidden layers, softmax output, cross-entropy\\
Grid & widths $\{32\text{-}16,\,64\text{-}32\}\times$ learning rate $\{10^{-3},\,3\times10^{-3}\}$\\
Optimiser & Adam ($\beta_1=0.9$, $\beta_2=0.999$), batch 128, $\min(6000,\max(2000,300N/128))$ steps\\
Early stopping & best validation accuracy, checked every 250 steps\\
Selected configurations & 64-32/$3\times10^{-3}$: 34; 32-16/$10^{-3}$: 30; 32-16/$3\times10^{-3}$: 21; 64-32/$10^{-3}$: 15 (of 100)\\
Fixed point & 14-bit inputs ($f=8$), 8-bit CSD weights with power-of-two scale, exact accumulators\\
GRU (E14) & $H=32$, 28 steps of 28 pixels, Adam $3\times10^{-3}$, batch 128, 6 epochs, gradient clip 5\\
\bottomrule
\end{tabular}\end{adjustbox}
\end{table}

\end{document}